\documentclass[11pt]{article}
\ifdefined\pdfmapfile
\pdfmapfile{+lm.map}
\pdfmapfile{+symbols.map}
\pdfmapfile{+euler.map}
\fi
\usepackage[T1]{fontenc}
\usepackage[utf8]{inputenc}
\usepackage{lmodern,microtype,amsmath,amssymb,amsthm,mathtools}
\usepackage[letterpaper,margin=1in]{geometry}
\usepackage{booktabs,tabularx,array,enumitem,needspace,longtable}
\usepackage{xcolor,tikz}
\usetikzlibrary{arrows.meta,positioning,calc}
\usepackage[hypertexnames=false,colorlinks=true,linkcolor=blue!40!black,citecolor=blue!40!black,urlcolor=blue!45!black]{hyperref}
\usepackage{caption}
\newcounter{procedure}
\newenvironment{procedure}[1]{%
  \par\medskip\noindent\begin{minipage}{\linewidth}%
  \refstepcounter{procedure}\hrule\vspace{5pt}%
  \textbf{Algorithm \theprocedure.} #1\par\smallskip\small
}{\vspace{5pt}\hrule\end{minipage}\par\medskip}
\hypersetup{pdftitle={Graph Minor Decomposition in Almost-Linear Time},pdfauthor={MohammadTaghi Hajiaghayi and Mahdi JafariRaviz},pdfsubject={Graph minors, structural graph theory, and almost-linear-time algorithms}}
\AtBeginDocument{%
  \fontsize{10.95}{13.2}\selectfont
  \setlength{\abovedisplayskip}{8pt plus 2pt minus 2pt}%
  \setlength{\belowdisplayskip}{8pt plus 2pt minus 2pt}%
  \setlength{\abovedisplayshortskip}{3pt plus 1pt minus 1pt}%
  \setlength{\belowdisplayshortskip}{5pt plus 2pt minus 1pt}}
\renewenvironment{abstract}{%
  \par\smallskip\begin{center}\bfseries Abstract\end{center}%
  \begin{list}{}{\setlength{\leftmargin}{.05\textwidth}%
    \setlength{\rightmargin}{.05\textwidth}}\item\relax\normalsize
}{\end{list}\smallskip}
\AtBeginDocument{\lefthyphenmin=3\righthyphenmin=3}
\setlist{itemsep=2pt,topsep=4pt}
\newtheorem{theorem}{Theorem}[section]
\newtheorem{lemma}[theorem]{Lemma}

\theoremstyle{definition}
\theoremstyle{remark}
\newcommand{\tw}{\operatorname{tw}}

\title{Graph Minor Decomposition in Almost-Linear Time}
\author{MohammadTaghi Hajiaghayi\thanks{University of Maryland. Email: \texttt{hajiaghayi@gmail.com}.}
\and Mahdi JafariRaviz\thanks{University of Maryland. Email: \texttt{mahdijafariraviz@gmail.com}.}}
\date{}

\begin{document}
\maketitle
\begin{abstract}
The Robertson--Seymour structure theorem describes every graph excluding a
fixed minor as a tree of graphs that are almost embeddable in surfaces.
We give a deterministic almost-linear-time algorithm for constructing the
full decomposition, including the surface embeddings, apex sets, and
path decompositions of the vortices. For a fixed graph $H$ and an input
graph of size $N$, the algorithm either finds an $H$-minor model or returns
the decomposition in time $O_H(N^{1+o(1)})$, with linear output size.
Each surface excludes $H$, and all structural bounds are computable.
This improves the published quadratic-time construction and, on
$H$-minor-free inputs, brings the running time within a subpolynomial
factor of the size of the explicit decomposition.

The construction combines a balanced recursion with a local algorithm
around a wall. A grid rooted in a bag that balances the vertex weights makes the local
decomposition compatible with balance, while completing the attachment
sets before recursion produces the exact torsos of the final tree.
The local algorithm constructs the surface by finding handles and
crosscaps and then decomposes the remaining disk. As a second result,
we give a deterministic almost-linear-time algorithm that, in an arbitrary
society, finds a prescribed-size crooked transaction or a cylindrical
rendition whose depth is linear in that size. Its main step constructs a
vortex boundary after replacing subgraphs with bounded attachment sets,
and then lifts the rendition to the original graph.
\end{abstract}

\section{Introduction}
\label{sec:r5-overview}

The structure theorem of Robertson and Seymour~\cite{RS16} describes the
graphs that exclude a fixed graph $H$ as a minor. Each such graph has a
tree decomposition whose pieces, after bounded modifications, can be drawn
on surfaces in which $H$ cannot be embedded. The theorem is a foundation
for algorithms on minor-closed graph classes: it reduces a general input
to pieces with controlled topology. Its algorithmic uses include
approximation schemes, subexponential parameterized algorithms, and
treewidth bounds derived from grid minors
\cite{Grohe03,DFHT05,DH08,DHK05}. In these applications one needs the
decomposition itself, together with the drawings of its pieces.

We give a deterministic almost-linear-time algorithm for constructing
this full decomposition. For each fixed $H$, the algorithm either finds
an $H$-minor model or returns all bags, adhesion sets, surface embeddings,
apex sets, and vortex path decompositions. The total output size is linear
in the input size, with a constant depending only on $H$. This improves
the published quadratic-time construction and brings the running time
within a subpolynomial factor of the cost of writing the decomposition.

Here the \emph{adhesion} is the maximum size of an intersection of adjacent bags.
The \emph{torso} of a bag is its induced graph with every incident
adhesion set made into a clique. Each torso of unbounded order is
\emph{almost embeddable}: after deleting a bounded apex set, it consists
of an embedded graph and a bounded number of vortices attached along
disjoint disks. Each vortex has a path decomposition of bounded width
in the order of its boundary vertices. All bounds depend only on $H$.
Our algorithm constructs these exact torsos, including their added
clique edges, and places them on surfaces that exclude the specified $H$.
It also bounds the total size of the representations, including repeated
vertices and embedding incidences. These properties allow subsequent
algorithms to use the output directly.

The algorithmic history begins with the polynomial-time construction of
Demaine, Hajiaghayi and Kawarabayashi~\cite{DHK05}. Kawarabayashi and
Wollan~\cite{KW11} obtained a cubic-time algorithm, and Grohe,
Kawarabayashi and Reed~\cite{GKR} reduced the running time to quadratic.
Korhonen, Pilipczuk and Stamoulis~\cite{KPS} recently gave almost-linear-time
algorithms for rooted minor containment and disjoint paths. Their
rooted-minor algorithm is an ingredient of our construction. Their full
version also announces work in progress on an almost-linear construction
of the structure-theorem decomposition; our stated running-time comparison
is with the published quadratic construction.

The main issue is to make a local surface construction compatible with
a balanced recursion. We root a large grid minor in a weighted centroid
bag of a tree decomposition with a prescribed linkage property. These roots allow us to repair the
balance of the local construction by adding only boundedly many apices.
We complete the required attachment sets before recursing, so each local
representation already contains every edge of the final torso. A potential
that accounts for both the interior and the boundary then gives logarithmic
recursion depth and almost-linear total work. The surface construction
preserves path witnesses for its handles and crosscaps; these witnesses
certify that the resulting surface excludes $H$.

A second result supplies the local decomposition inside a disk. Its input
is a \emph{society}: a graph together with a cyclic order on selected
boundary vertices. The algorithm either finds a prescribed-size family
of disjoint paths with a specified endpoint order, or constructs a disk
representation with one possible vortex. In that vortex, the number of
disjoint paths between two boundary intervals is bounded linearly by the
size of the excluded path family. The contribution is almost-linear
running time for arbitrary societies. The algorithm replaces subgraphs
with bounded attachment sets, finds the vortex boundary in the resulting
graph, and then restores the original subgraphs. This local result is
useful independently of the global decomposition and is one of its
principal components.

\section{Results and related work}
\label{sec:results}

\subsection{Main results}

Let $G$ be the input graph, and let $N$ denote its number of vertices
plus its number of edges, the adjacency-list input size. All graphs in the
main decomposition theorem are finite and simple. We measure running
time on a word RAM with words of $O(\log(N+2))$ bits, and vertex and
edge identifiers occupy one word. When $N$ is below a computable
function of the fixed parameter, our algorithms find an answer by
exhaustive search, which takes time depending only on that parameter
(Section~\ref{sec:r5n-numerical}).
The notation $O_H$ allows a computable factor depending on $H$.
An $H$-minor model specifies pairwise disjoint connected branch sets and
an original joining edge for each edge of $H$.

\begin{theorem}[Almost-linear graph minor decomposition]
\label{thm:r5-general}
For every fixed finite simple graph $H$, there is a deterministic algorithm
that, given a finite simple graph $G$, returns
\begin{enumerate}[label=(\roman*),leftmargin=*]
\item an explicit $H$-minor model if $G$ contains $H$ as a minor; or
\item a tree decomposition of bounded adhesion in which every torso has
      bounded order or has a supplied almost embedding in a surface in
      which $H$ does not embed.
\end{enumerate}
Each almost embedding includes an apex set, an embedded base graph, and
vortices with path decompositions of bounded bag size. The vortex
boundaries have distinct vertices in supplied cyclic orders, and their
closed disks are pairwise disjoint. All structural bounds are computable
functions of $H$. The running time is $O_H((N+2)^{1+o(1)})$, and the output
size is $O_H(N+1)$. For every fixed positive $\varepsilon$, there is a computable constant
$C(H,\varepsilon)$ such that the same algorithm and structural parameters
give running time $O(C(H,\varepsilon)(N+2)^{1+\varepsilon})$.
\end{theorem}

The algorithm tests for an $H$-minor in the original graph before forming
torsos. This distinction is necessary: making adhesion sets cliques can
create an $H$-minor that was absent from the input. If $H$ is planar and
is excluded, the input has bounded treewidth; this case is handled by a
linear-time treewidth algorithm with a fixed parameter. The main
construction concerns nonplanar $H$.

The output-size bound gives the relevant lower-bound comparison. An
explicit tree decomposition of a graph must list every vertex
at least once. Let $n$ denote the number of vertices; writing the
decomposition therefore takes $\Omega(n)$ time. For fixed nonplanar $H$,
minor-free sparsity gives $N=O_H(n)$, because the number of edges is at most
a constant depending on $H$ times the number of vertices. Thus the upper bound
is within a subpolynomial factor of this unavoidable output cost. We do
not claim a matching superlinear lower bound or polynomial dependence of
the structural constants on $|V(H)|$.

Our second result concerns the local objects used to construct the
surfaces. A \emph{society} $(G,\Omega)$ consists of a graph and a cyclic
order $\Omega$ on a subset of its vertices. An \emph{$\Omega$-path} has
distinct ends in $\Omega$ and no internal vertex there. A
\emph{transaction} is a family of disjoint $\Omega$-paths between two
disjoint intervals of $\Omega$. Its order is its number of paths. It is
\emph{crooked} if no path has consecutive ends in the cyclic order of all
transaction ends.
A \emph{rendition} describes the graph in a surface
using cell disks, with all crossings confined to cells and distinct cells
meeting only at boundary vertices. A cell incident with at least four
boundary vertices is a vortex. A \emph{cylindrical rendition} is a disk
rendition with one distinguished cell and no other vortex. Its depth is the maximum transaction order in its vortex, with respect
to that cell's boundary order, and is zero if it has no vortex. A
\emph{cross} consists of two vertex-disjoint $\Omega$-paths whose four
ends alternate in the cyclic order.
A society is \emph{rural} if it has a vortex-free disk rendition
\cite{KTW,GSW}.

\begin{theorem}[Almost-linear algorithm for societies]
\label{thm:r10-society-intro}\label{thm:r5s-main}
For every fixed integer $q$ at least four, there is a deterministic algorithm that,
given an arbitrary society $(G,\Omega)$, returns a crooked transaction of
order $q$ or an explicit cylindrical rendition of depth at most $36q-32$.
Its running time is $O_q((N+2)^{1+o(1)})$. For every fixed positive $\varepsilon$, there is a computable constant
$C(q,\varepsilon)$ such that the same algorithm and structural bounds give
running time $O(C(q,\varepsilon)(N+2)^{1+\varepsilon})$.
\end{theorem}

The structural alternative for arbitrary societies is already known:
Kawarabayashi, Thomas and Wollan~\cite[Lemma~3.6, v2]{KTW} prove that a
society with no crooked transaction of order $q$ has a cylindrical
rendition of depth at most $6q$. Our contribution is an almost-linear
construction, with the explicit depth bound in
Theorem~\ref{thm:r5s-main}. The algorithm reduces to a society satisfying
the internal connectivity condition in Robertson and Seymour's
theorem~\cite{RS9}, constructs a vortex boundary, and restores the
original subgraphs while controlling the depth. The input society itself
need not satisfy a connectivity assumption.

For the next comparison, let $n$ and $m$ denote the numbers of vertices
and edges, respectively. The direct algorithmic predecessor is Gorsky,
Seweryn and Wiederrecht~\cite[Lemma~9.18]{GSW}: their algorithm returns a crooked
transaction of order $q$ or a cylindrical rendition of depth at most
$12q+4$ in time $O(qmn^2)$.
For each fixed $q$, our algorithm improves the dependence on graph size
to almost linear, while retaining a depth bound linear in $q$ with a
larger constant. Our running-time factor is computable in $q$; we do not
claim that it is polynomial.

Gorsky, Seweryn and Wiederrecht~\cite[Conjecture~18.6]{GSW} ask for a
linear-time algorithm with polynomial dependence on the transaction
order and polynomial depth. Theorem~\ref{thm:r5s-main} gives almost-linear
dependence on the input size for each fixed order and linear depth.
It does not establish the polynomial parameter dependence or the
strictly linear running time required by that conjecture.

\subsection{Related work}

\paragraph{Constructive structure theorems.}
The original theorem~\cite{RS16}, the algorithm of
Demaine, Hajiaghayi and Kawarabayashi~\cite{DHK05}, and the subsequent
constructions of Kawarabayashi and Wollan~\cite{KW11} and
Grohe, Kawarabayashi and Reed~\cite{GKR} form the direct line of work
on which our main result builds. Kawarabayashi, Thomas and
Wollan~\cite{KTW} developed a detailed constructive treatment using
societies, transactions, and renditions. Gorsky, Seweryn and
Wiederrecht~\cite{GSW} proved polynomial bounds for the structural
parameters. Their improvement concerns the dependence on the excluded
minor, whereas our goal is almost-linear dependence on the input size
for fixed $H$. Thilikos and Wiederrecht~\cite{TWsurface} give quantitative
bounds that retain surfaces excluding the particular graph $H$.
These distinctions are relevant because a bounded-genus conclusion alone
does not imply the surface condition in Theorem~\ref{thm:r5-general}.

\paragraph{Algorithmic ingredients.}
We use the full rooted-minor algorithm of Korhonen, Pilipczuk and
Stamoulis~\cite{KPS}; we do not need to reconstruct its irrelevant-vertex
argument. Its dynamic implementation builds on the dynamic treewidth
algorithm of Korhonen, Majewski, Nadara, Pilipczuk and
Soko{\l}owski~\cite{Dyn2023}. Our vortex-boundary search uses the same
method of exposing a graph while maintaining bounded treewidth, with a
different deletion criterion that preserves the requested rendition.
Korhonen's linear-time construction of tree decompositions with a
prescribed linkage property~\cite{Lean} supplies the balanced central bag.
The rooted-grid theorem of Hodor, La, Micek and Rambaud~\cite{HLMR}
connects that bag to a wall in the original graph. This is related to
the rooted-grid perspective of Marx, Seymour and Wollan~\cite{MSW}.

Cavallaro, Gorsky, Kreutzer, Thilikos and Wiederrecht~\cite{CGKTW26}
recently obtained substantially improved parameter bounds for irrelevant
vertices, disjoint paths, and rooted-minor computations. Their results
concern the parameter dependence; our running-time comparison fixes the
excluded graph and concerns construction of the full decomposition.

\paragraph{Surfaces and vortices.}
We use the terminology of almost embeddings in
Demaine, Fomin, Hajiaghayi and Thilikos~\cite{DFHT05} and the definitions
of surface decompositions, societies, and renditions in
Thilikos and Wiederrecht~\cite{TW24}. The latter paper also illustrates
the algorithmic importance of controlling vortices. For transactions,
nests, and changes of prescribed path ends, we use
Kawarabayashi, Thomas and Wollan~\cite{KTW}. The linear-time strip
algorithm of Gorsky, Seweryn and Wiederrecht~\cite{GSW} is the main
local drawing subroutine. Classical treewidth, grid-minor, and
planarity tools are used in their standard forms
\cite{Bodlaender96,CC16,DH08,HT,BoyerMyrvold}.

\section{Our Approach and Techniques}
\label{sec:approach}

\subsection{Constructing the full decomposition}

The proof must address three requirements simultaneously. The recursion
must make balanced progress. Every recursive attachment must be represented
by the clique edges of the final torso. Finally, the local construction
must produce a surface on which the specified excluded minor cannot be
embedded. A separator algorithm alone does not provide the last two
properties, and a local structural theorem alone does not ensure balance.
We describe how these requirements fit together.

\paragraph{Start with the torso that the recursion will need.}
For a graph $F$ and a set $S$ of its vertices, write $F[S]$ for the
induced subgraph and $N_F(S)$ for the vertices outside $S$ with a neighbour
in $S$. Adding $K_S$ means making $S$ a clique. Consider a recursive
subproblem in $G$ with a connected nonempty interior $U$ and boundary $X$
consisting of its neighbours outside $U$.
Its graph $J$ has vertex set $U\cup X$ and contains the original edges
incident with $U$. We will find a central set $K$. Define the root bag by
$P=K\cup X$, retaining both the central set and the incoming boundary.
For each component $C$ of $J-P$, the child attaches at $N_J(C)$.
Consequently the graph that must be represented at the root is known
before any child is solved: take $J[P]$, make each $N_J(C)$ a clique,
and also make $X$ a clique. We denote this graph by
$J\langle P\rangle+K_X$.

This choice removes a common difficulty in recursive constructions.
The root is not given a drawing that might later require additional
adhesion edges. It is given a representation of its completed torso.
Each child root contains its entire attachment set, so joining the
children preserves both the tree-decomposition axioms and the exact
torso at the parent. Section~\ref{sec:weighted-driver} proves this
directly, including the case of original edges with both ends in $X$.

\paragraph{Balance the interior and the boundary together.}
Let $R$ be a positive integer constant, depending only on $H$, that bounds the attachment
of every component outside the central set. A recursive call must control
both its interior size, denoted by $m$, and its boundary size, denoted
by $b$.
Balancing only $m$ need not prevent boundary vertices from accumulating.
We instead give each vertex in $U$ weight $4R$ and each vertex in $X$
weight $m$, and ask the local algorithm to halve the total weight.

For a child with $m'$ interior vertices and $b'$ boundary vertices,
let $t=m'/m$, the fraction of the parent interior retained by this child.
The central-set construction bounds the child's newly exposed boundary by
$R$. Dividing the halved-weight bound by the positive parent size $m$
therefore gives
\[
  4Rt+b'\le 3R+\frac b2.
\]
Halving the parent weight bounds the sum of the normalized interior
weight and the inherited boundary size by $2R+b/2$; the at most $R$
new boundary vertices account for the remaining $R$ on the right.
This inequality has two consequences. It keeps every boundary size at
most $6R$, starting from the empty boundary. It also reduces the positive
potential $m(3R+b)$ by a factor of at least $4/3$ at every step, as the
calculation in Lemma~\ref{lem:r5g-recursion} shows. Thus the recursion
has logarithmic depth even when the number of interior vertices alone
does not fall by a fixed factor. At each depth, the interior vertex sets
are disjoint and every original edge is assigned to at most one call.
The total work is therefore almost linear once the local construction is.

\paragraph{Make a wall follow a balanced bag.}
Fix a sufficiently large integer $h$, depending only on $H$, as the
connectivity parameter for the following step. Compute a tree
decomposition satisfying the linkage condition in
Section~\ref{sec:lean-order}. We use the following consequence: two equally sized
sets of fewer than $h$ vertices in one bag can be joined by disjoint paths.
Assign each vertex's weight to one bag containing it, and choose a
weighted centroid bag $B$. Each component outside $B$ then has at most
half the total weight. If $B$ has bounded size, it is already a suitable
central set.

Suppose $B$ is large. Choose $3h$ vertices of $B$ as roots. The
rooted-grid theorem~\cite{HLMR} and this linkage condition imply that a sufficiently
large grid minor can be found with a distinct root in every branch set
on its top row. We extract a wall, a subdivision of a brick grid, from
this model. Its columns give disjoint connected subgraphs leading back
to distinct roots in $B$.

The roots supply the needed connection between topology and balance.
The local surface algorithm returns a central set $K_0$ that meets many
full rows of this wall, and every component of $J-K_0$ has a bounded
attachment set. If a component $C$ has more than half the weight, choose
a retained wall row avoiding its attachment set. Enough columns avoid
that set as well, so many roots of $B$ lie outside $C$. The linkage condition then
forces $B\cap C$ to have bounded size. Adding precisely these vertices
to the apex set makes every component left inside $C$ lie in a component of
$J-B$, where balance is already known. The other components were already
balanced. There can be only one heavy
component. We therefore repair balance with a bounded number of new
apices and without changing the surface.

\begin{figure}[htbp]
\small
In this figure, $J$ is the current graph, $B$ is the bag at a weighted
centroid of the decomposition tree, $K_0$ is the central set supplied by
the local surface construction, and $C$ is a component outside $K_0$.
The set $N_J(C)$ is its attachment to $K_0$.
\par\smallskip
\centering
\begin{tikzpicture}[x=1cm,y=1cm,>=Stealth,
  every node/.style={font=\small},root/.style={circle,fill=blue!65!black,inner sep=1.8pt}]
\node[draw,rounded corners,minimum width=4.8cm,minimum height=.7cm] (bag) at (2.4,2.65)
  {bag $B$: distinct roots};
\foreach \x in {.45,1.25,2.05,2.85,3.65,4.45} {
  \node[root] at (\x,2.1) {};
  \draw[blue!55!black,line width=.65pt] (\x,2.1)--(\x,-.3);
}
\foreach \y in {-.3,.2,.7,1.2,1.7} {\draw[black!40] (.45,\y)--(4.45,\y);}
\draw[blue!65!black,line width=1.5pt] (.45,.7)--(4.45,.7);
\node[anchor=north] at (2.45,-.55) {one wall row meeting $K_0$};
\draw[->,thick] (5.1,1.0)--(6.0,1.0);
\draw[fill=black!3,rounded corners] (6.20,-.3) rectangle (10.40,1.8);
\node at (8.3,1.2) {component $C$};
\node[align=center] at (8.3,.55) {few vertices of $B$ inside\\by the linkage condition};
\node[anchor=north,align=center] at (8.3,-.55)
  {add $B\cap C$ as apices\\if $C$ is too heavy};
\foreach \x in {7.1,8.3,9.5} {\fill[orange!75!black] (\x,1.8) circle (2.5pt);}
\node[anchor=south] at (8.3,2.05) {bounded attachment $N_J(C)$};
\end{tikzpicture}
\caption{Rooting the grid in the centroid bag makes a local rendition
compatible with balance. A retained wall row and sufficiently many columns
avoid the attachment of a heavy component. The linkage condition bounds the number of
centroid-bag vertices inside that component. The picture is schematic;
grid columns stand for disjoint connected branch sets.}
\label{fig:balance-wall}
\end{figure}
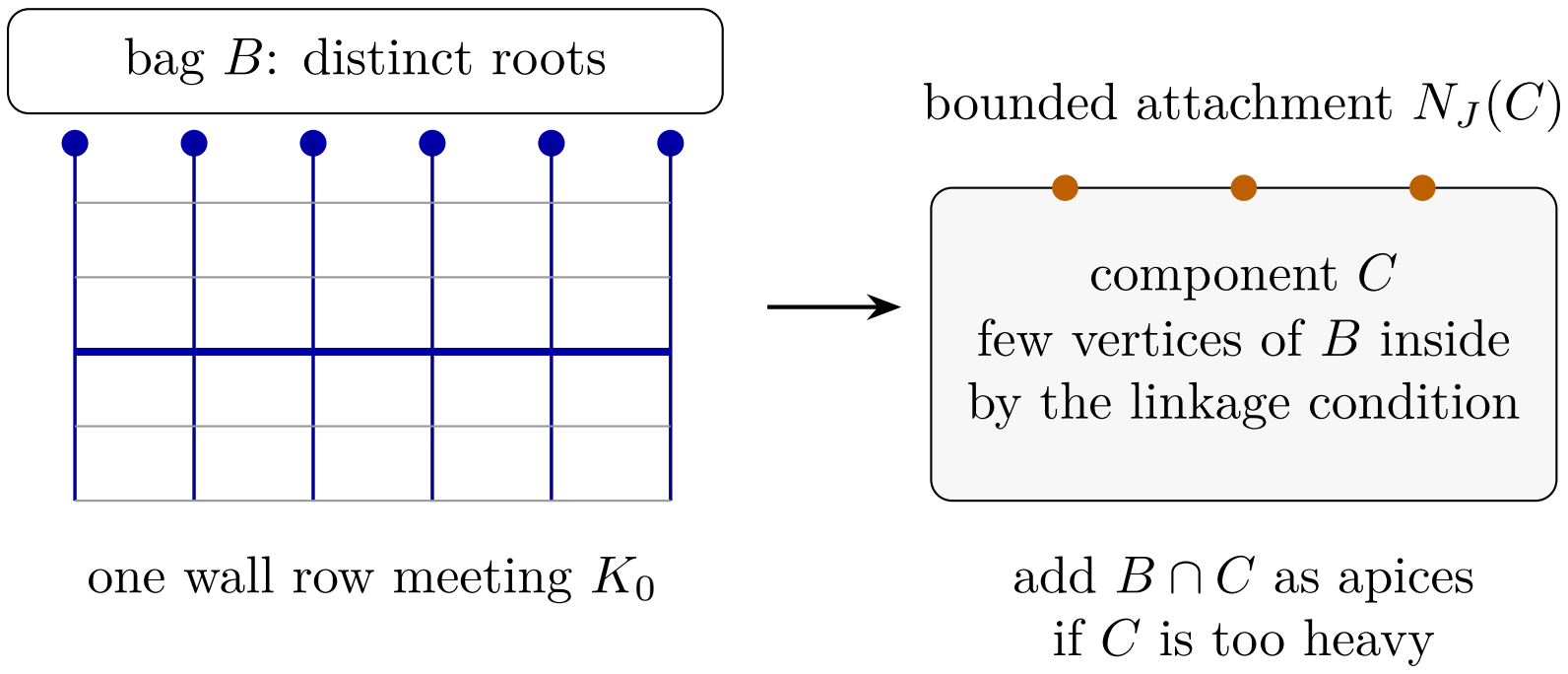

\paragraph{Represent every required clique edge.}
Inside a vortex, a depth bound gives a path decomposition with bounded
intersections between consecutive bags. Retain its boundary vertices
and these intersections. Every omitted component then has all its
neighbours in one retained bag of bounded size. Making each retained
bag a clique represents all edges that this component can contribute to
the torso. For a cell with at most three boundary vertices, the analogous
clique can be embedded along the cell boundary. Applying these operations
to every cell produces an almost embedded supergraph of the required
torso on $K_0$.

Adding the incoming boundary and the vertices needed for balance only
shrinks omitted components. After those added vertices are made apices,
every required nonapex edge already has a location in the supergraph.
The exact torso is obtained by retaining only the required edges.
This is why the proof completes the attachment sets before recursing.
The construction also gives linear total output size: repeated vertices
are charged to bounded adhesions, and repeated edges are charged to
their endpoint pairs in those adhesions.

\paragraph{Construct the surface and certify that it excludes $H$.}
The local construction starts with a flat subwall and a cylindrical
rendition whose nested cycles and disjoint radial paths remain explicitly
represented. Each radial path runs from the outer boundary towards the
distinguished cell and meets each nested cycle in a connected subpath. It searches for a thick crosscap or handle: a prescribed
pairing of many radial ends that forces the corresponding surface
attachment. These are fixed rooted-minor queries, so the algorithm
of~\cite{KPS} finds the required paths in almost-linear time.
The strip theorem of~\cite{GSW} then isolates a rural strip along each
path family, allowing that attachment to be drawn after boundedly many
vertex deletions.

Each new attachment leaves one disk in which to continue. We preserve
several complete paths from every earlier attachment and keep their
connections to the original wall. If the accumulated surface admitted
$H$, these preserved paths and the unused wall layers would contain an
$H$-minor. The proof therefore controls the actual surface type, including
orientability, rather than only counting its Euler genus.

When neither attachment can be found, sufficiently many disjoint crossing
pairs are impossible. The remaining disk is divided along crooked
transactions. Each division either leaves a crossing pair outside the
chosen child or supplies a connected subgraph with many disjoint paths
to the opposite boundary interval. Along a long recursion branch these
objects would produce too many disjoint crossing pairs. Hence only
boundedly many divisions are possible. The terminal disks are handled
by the society algorithm below, and their closed vortex disks remain
pairwise disjoint. All searches involve fixed-size patterns; the
dependence on the input size comes from almost-linear rooted-minor
queries and linear scans of the returned paths and drawings.

\subsection{Constructing a cylinder in an arbitrary society}

The main obstruction is the unknown boundary of the vortex. Simply
putting all unresolved vertices in one cell does not control its depth.
We first replace subgraphs with bounded attachment sets, find a boundary
in the resulting graph, and then restore the original subgraphs.

\paragraph{Reduce to a graph in which a boundary can be found.}
Let $u$ be an integer at least four, and suppose no crooked transaction
of order $u$ exists, even one whose paths may have internal vertices in $\Omega$. Set $d=3u+7$, the depth parameter used in the
Robertson--Seymour cylinder theorem after the connectivity reduction.
A decomposition with the required linkage condition gives a set $R$ containing the society boundary
such that every omitted component has fewer than $2d+2$ attachment
vertices and every set of at most $2d+2$ vertices of $R$ has disjoint
paths to the society boundary. Replace each omitted component by a
bounded graph preserving all disjoint connections between its attachment
vertices. The required connections are specified by a partition of
attachment vertices: different blocks use disjoint connected subgraphs,
and singleton blocks reserve vertices that another block may not use.
Such a graph is obtained from the rooted-minor folio, the
finite collection of rooted minor patterns realized by the component.

Next apply the Two Paths Theorem through a planarity test. Either the
society already has a vortex-free disk rendition, or completing the
attachment sets of components with at most three attachment vertices gives
a society in which every nonempty set disjoint from the outer boundary
has at least four neighbours. The theorem of Robertson and
Seymour~\cite{RS9} then guarantees a cylindrical rendition of depth at
most $d$. We use this existence statement to find the rendition; we do
not assume its drawing is supplied.

\paragraph{Find the boundary without repeated scans of the graph.}
In the reduced graph, a solution can be specified by a simple cycle,
the subgraph inside that cycle, and a planar exterior with a hub on
each boundary. If the current graph has large treewidth, it contains
a planar grid region whose centre and its neighbours avoid the inside
of every solution considered by the boundary search. These solutions have
the required depth and retain the original cycle and its inside.
The centre can be deleted without changing any such solution
on its original vertex and edge identifiers. The key argument is that
an inside of bounded depth cannot meet too many nested grid perimeters:
otherwise grouping marked rows would give a large grid rooted in the
inside, contradicting its bounded-width decomposition.

We implement these deletions by keeping an unexposed connected set
contracted to one vertex. On an unsuccessful deletion query the quotient
has bounded treewidth; exposing the next vertex increases its treewidth
by at most one. The dynamic treewidth machinery of~\cite{KPS,Dyn2023}
therefore processes the whole sequence in almost-linear time. At the
end, one fixed logical query on a bounded-width decomposition extracts
the cycle and its inside, including their original edges.

\paragraph{Restore the original graph and bound the depth.}
Both reductions are undone by the same lifting lemma. Replacements that
lie entirely outside the vortex can be restored using a vortex-free
disk rendition. The remaining replacements are enclosed with the old
vortex in one larger disk. For any interval of its new boundary, two
paths to the old boundary identify the only additional attachment sets
that can be crossed. If each replacement has at most $s$ attachment
vertices, the depth increases by at most $2\lfloor s/2\rfloor+6$.
The first reduction has attachment size at most $2d+1$, and the second
has attachment size at most three. The two increases sum to $2d+14$, so
the final depth is at most $3d+14$. Substituting the chosen value of $d$ gives
\[
  3d+14=9u+35\le18u+4.
\]
The equality substitutes the depth parameter and collects terms. The
inequality holds because $u$ is at least four, so nine times $u$ exceeds
the difference of the two constant terms.
For the requested order $q$, the initial search either returns a crooked
transaction of that order or excludes order $u=2q-2$, even one whose paths may have internal vertices in $\Omega$.
This larger order is needed by the selection lemma. Substitution in $18u+4$ gives the stated
depth bound $36q-32$.

\begin{figure}[t]
\centering
\begin{tikzpicture}[x=1cm,y=1cm,>=Stealth,every node/.style={font=\small}]
\foreach \x/\lab in {0/{original society},4/{bounded replacements},8/{chosen boundary}} {
  \draw[thick] (\x,0) ellipse (1.55 and 1.0);
  \node[anchor=north] at (\x,-1.18) {\lab};
}
\draw[fill=blue!10,draw=blue!65!black] (-.5,.05) ellipse (.62 and .48);
\draw[fill=blue!10,draw=blue!65!black] (.72,-.12) ellipse (.37 and .35);
\foreach \x/\y in {-.85/.35,-.1/.32,.5/.12,.95/-.05} {\fill (\x,\y) circle (2pt);}
\draw (3.48,.35)--(3.85,-.28)--(4.2,.3)--cycle;
\foreach \x/\y in {3.48/.35,3.85/-.28,4.2/.3,4.65/-.1} {\fill (\x,\y) circle (2pt);}
\draw[fill=orange!10,draw=orange!80!black,thick] (8,0) ellipse (.9 and .6);
\node at (8,0) {vortex};
\draw[->,thick] (1.75,0)--(2.25,0);
\draw[->,thick] (5.75,0)--(6.25,0);
\draw[->,blue!65!black,thick] (8,-1.85)--(0,-1.85);
\node[fill=white,inner sep=3pt] at (4,-1.85) {lift through both reductions};
\end{tikzpicture}
\caption{Construct the cylindrical rendition after replacing subgraphs
with bounded attachment sets, and then lift it to the original society.
The lifting argument bounds the depth at the enlarged vortex boundary;
it does not require a boundary in the original graph to be guessed.}
\label{fig:society-reductions}
\end{figure}
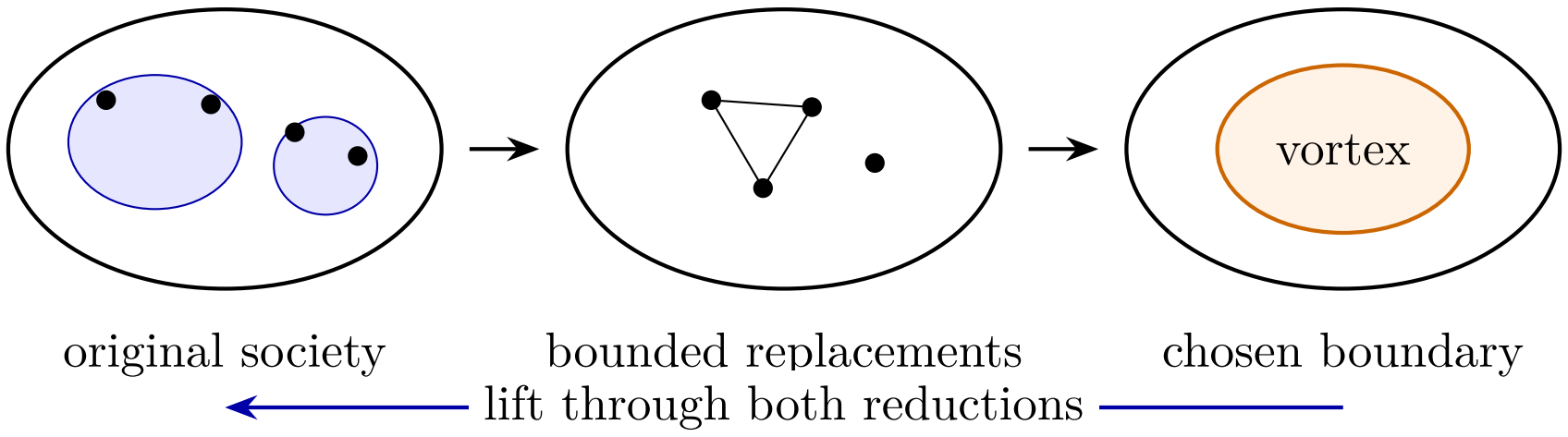

\paragraph{Organization.}
Section~\ref{sec:r10-preliminaries} fixes the representation of graphs and
renditions. Sections~\ref{sec:centroid-recursion}--\ref{sec:disk-normalization}
prove the global reduction to the local surface algorithm.
Sections~\ref{sec:r5s-society}--\ref{sec:r5-clean-logic} construct and lift
cylindrical renditions. Section~\ref{sec:r5g-global} gives the surface
construction. The remaining sections give the shared cut and path
algorithms, the arbitrary-society transaction search, the initial wall
rendition, and the rooted-minor subroutine.
Section~\ref{sec:r5n-numerical} fixes the parameters and verifies the
required inequalities.

\section{Definitions and data representation}\label{sec:r10-preliminaries}
An $H$-model gives disjoint connected vertex sets for the vertices of $H$
and an original joining edge for each edge of $H$. A torso drawing
must also identify every edge added at an adhesion. We give the conventions
for both outputs here. We follow the surface-decomposition conventions of~\cite{TW24} and the
almost-embedding conventions of~\cite{DFHT05}. The algorithms return
vertex, edge, and incidence lists, and all size bounds include these lists.
\phantomsection\label{sec:modules}

\paragraph{Graphs and their identifiers.}
Graphs are finite and undirected. For a graph $G$, let $\|G\|$ denote
its number of vertices plus its number of edges.
The decomposition input is simple. Path searches and the tree-decomposition subroutines
use the \emph{underlying simple graph}, obtained by deleting loops and
retaining one copy of each edge, as in \cite[Section~2.3]{CHK03}.
These operations preserve
simple paths, vertex separators and valid bags. Keep original identifiers through contractions
and restoration. Parallel copies not distinguished by a query can be drawn beside their
chosen edge. When testing or restoring a specified edge use its
specified copy, even when another copy has the same ends. A loop
cannot occur on a simple path. Restore it in its vertex's cell or an
incident exterior sector. Number vertices, edges and incidences in
input order. Use this order in scans and augmentations and lexicographic
order for finite lists, including ties.

For a vertex set $X$ of $G$, write $G[X]$ for the subgraph induced by $X$, and $N_G(X)$ for its
neighbours outside $X$. A separation $(A,B)$ covers $V(G)$ and has no
edge between $A-B$ and $B-A$. Its order is $|A\cap B|$. A linkage is a
family of pairwise vertex-disjoint paths.

For a subgraph attached along a set $S$, its \emph{interior vertices}
are its vertices outside $S$. A family of disjoint terminal connections
on $S$ is specified by a partition of a subset of $S$: each block must
be contained in a connected subgraph, and the subgraphs for distinct
blocks must be vertex-disjoint. Terminals that must remain unused are
included as singleton blocks. This convention will be used when
subgraphs are replaced by bounded graphs.

\paragraph{Bags and torsos.}
A tree decomposition consists of a tree $T$ and a vertex set $B_t$,
called a bag, for each node $t$ of $T$. The bags cover all vertices. Some bag contains both ends of each
edge. For each vertex, the bags containing it induce a connected subtree.
For the empty graph use a single empty bag.
The width is $\max_t |B_t|-1$, and the minimum possible width is
$\tw(G)$. For an edge $tt'$ of $T$, the adhesion set is $B_t\cap B_{t'}$.
The largest adhesion-set size is the adhesion of the tree, zero for a
single bag. The torso at $t$ is $G[B_t]$ with each incident adhesion set
made into a clique. It includes the added clique edges even if these are
absent from the input graph.

\paragraph{Cells and renditions.}
For a nonnegative integer $h$, a surface has Euler genus $2h$ for $h$ handles and $h$ for $h$ crosscaps.
We use closed surfaces and surfaces obtained from them by removing open
disks. A surface decomposition consists of a drawing, possibly with
crossings, and cell disks as in \cite[Definition~12]{TW24}. Their
boundaries meet the drawing only at vertices, called nodes. Distinct
disks meet only at common nodes. Each edge interior belongs to one disk.
Each node denotes a different graph vertex. A cell keeps its own vertex
and edge lists, so even a cell with three nodes can contain a nonplanar
graph. Its attachment vertices are its boundary nodes, in their cyclic order.

On a surface with one boundary component, the drawing is a rendition
of a society $(G,\Omega)$ if the nodes on that component are precisely
the vertices of $\Omega$ in their given order. The society of each vortex uses its attachment vertices in cyclic order.
A society's depth is its largest transaction order, or zero if there
is none. The breadth is the number of vortices. The depth of a rendition is the
maximum depth of its vortex societies, and is zero when there are no
vortices.

\paragraph{Almost embeddings.}
For a graph $J$, let $b$ denote the number of vortices in an almost
embedding. The almost embedding supplies an apex set $A$, a surface
$\Sigma$, and subgraphs $J_0,\ldots,J_b$ covering $J-A$.
The base $J_0$ is embedded
without crossings. For each vortex index $i$, a closed disk meets the embedded base exactly in the
vertices of $V(J_0)\cap V(J_i)$. Write $\Omega_i$ for their supplied
cyclic order on its boundary. The closed disks are pairwise
disjoint, and so are the vortex graphs $J_i$. A path decomposition
of each $J_i$ has one bag per vertex in a linearization of $\Omega_i$.
The bag of a vertex contains it. All vertices satisfy the usual
connected-occurrence condition. The bounds concern $|A|$, Euler genus,
$b$, and maximum bag size \cite[Definition~5.2]{DFHT05}.

Store each surface embedding and rendition as a closed cellular map,
given by a signed rotation system of a connected graph~\cite[p.~542]{Mohar95}.
Every face of such a map is a disk, so Euler's formula gives the
surface, and orientability is read from the edge signs. Map vertices may
carry labels, which are distinct vertices of the graph, and in an almost
embedding each map edge is marked when it belongs to the base graph
$J_0$. Unlabelled vertices and unmarked edges keep the map connected and
cellular. Each vortex disk, each rendition cell, and the outer boundary
of a disk rendition is its own face, whose boundary walk visits its
attachment vertices in the required cyclic order.

\paragraph{Deleting edges and vertices from a surface map.}\phantomsection\label{par:centre-face-update}
To delete vertices and edges, remove their labels and marks and keep the
map. This changes neither the surface nor any face, so the surviving
attachment vertices keep their cyclic order around each vortex face.
To keep the map linear in size, compress the unmarked edges in two
linear-time passes. First contract a breadth-first spanning forest of
unmarked edges rooted at the labelled vertices. Then delete a spanning
forest of unmarked edges in the dual map, rooted at the vortex faces
and the faces next to marked edges. Neither step changes the surface or
the vortex faces. Afterwards at most one vertex is unlabelled and at most
one face is outside the roots, so Euler's formula bounds the number of
edges linearly in the numbers of labelled vertices, marked edges and
vortices and in the Euler genus. To paste a disk rendition into a face
with the same boundary, glue the two maps along the matching boundary
walks.

\paragraph{Walls.}
For a positive integer $Q$, the elementary wall $E_Q$ starts with $Q$
grid rows and $2Q$ columns. Keep
alternate vertical edges between consecutive rows, switching parity
between strips, and trim degree-one corners. A labelled wall is a
specified subdivision of this graph, with its rows, columns, corners
and perimeter identified. Its representation in a rendition includes
the separating vertices, boundary nodes and the correspondence of its
paths with graph edges. Induced subgraphs always use all original edges
on the specified vertices, including those assigned to cells elsewhere.

\section{Recursion on a completed torso}\label{sec:centroid-recursion}
In a recursive call only the interior vertices have edges leading deeper
into the graph. We complete the incoming boundary and the boundaries of the
new components in one bag. Its torso can be drawn before any child call.
Attaching one child root per component completes the tree.

For a graph $J$ and a set $P$ of its vertices, consider the components
$C$ of $J-P$. Define $J\langle P\rangle$ as $J[P]$ with $N_J(C)$
completed to a clique for every such component $C$. For a specified
vertex set $X$, write $+K_X$ for completing $X$.

\begin{lemma}[Balanced split]\label{lem:balanced-core}
Fix a nonplanar simple graph $H$. Let $R$ be the positive integer boundary
bound chosen from $H$ in Section~\ref{sec:r5n-numerical}.
Given an $H$-minor-free simple graph $J$, nonnegative integer vertex weights whose sum fits in one machine word, and a set $X$ of at most $6R$ vertices,
find a vertex set $K$ such that every component of $J-K$ has at most
$R$ neighbours and at most half the total weight. Let $P$ be the union
of $K$ and $X$. Return the graph $J\langle P\rangle+K_X$, either of bounded order or with
an almost embedding as in Theorem~\ref{thm:r5-general}.
The constants $R$ and all drawing bounds are computable from $H$.
The running time is $O_H((\|J\|+2)^{1+o(1)})$.
\end{lemma}
\subsection{Joining the trees}
\label{sec:weighted-driver}
One weight rule controls both the remaining interior vertices and the
next boundary. We attach the component trees directly to the centre.
Let $U$ be the connected interior set and let $X$ be its neighbourhood
in the original graph $G$. Let $J$ consist
of the vertices $U\cup X$ and the original edges incident with $U$.
The root bag of each call contains its entire incoming boundary.

\begin{procedure}{Graph minor decomposition}
\label{sec:algorithms}\label{page:drivers}\label{alg:decomposition}
\textbf{Input:} a simple graph $G$ and a fixed simple graph $H$.
\textbf{Output:} an $H$-minor model or the decomposition of
Theorem~\ref{thm:r5-general}.
\begin{enumerate}[label=\arabic*.,leftmargin=1.8em,itemsep=2pt]
\item If $H$ has no vertices, return the empty model. If $N$ is below the
      threshold $\theta(H)$ of Section~\ref{sec:r5n-numerical}, search
      exhaustively for an $H$-minor model, and return it or the single
      bag $V(G)$.
\item Use \textsc{RootedMinor} with no roots to test for $H$ in $G$.
      If a model is found, return it.
\item If $H$ is planar, run \textsc{WidthTest} at the planar forcing
      bound of Section~\ref{sec:r5n-numerical} and return its tree decomposition.
\item For every component $C$ of $G$, call $\textsc{Grow}(C,\varnothing)$.
      Join the returned trees by empty adhesions; for an empty graph
      return one empty bag.
\end{enumerate}
\textbf{Recursive procedure} $\textsc{Grow}(U,X)$:
$U$ is connected, $X$ is its neighbourhood in $G$, and $X$ has at most
$6R$ vertices. These are the recursive input conditions maintained below.
\begin{enumerate}[label=\arabic*.,leftmargin=1.8em,itemsep=2pt]
\item Form $J$ on $U\cup X$ from all original edges incident with $U$.
      Give vertices in $U$ weight $4R$ and vertices in $X$ weight $|U|$.
\item Apply Lemma~\ref{lem:balanced-core} to obtain $K$ and the exact
      represented torso $J\langle K\cup X\rangle+K_X$.
      Make the union of $K$ and $X$ the root bag $P$.
\item Find the components $C$ of $J-P$ by breadth-first search.
      For each, compute its neighbourhood $Y$ in $J$, call $\textsc{Grow}(C,Y)$,
      and attach its root to $P$.
\item Return the rooted tree and the representation at each torso.
\end{enumerate}
\end{procedure}

\begin{lemma}[Recursion on interior components]\label{lem:r5g-recursion}
The procedure \textnormal{\textsc{Grow}} on page~\pageref{page:drivers} terminates
at logarithmic depth. It constructs at most $|V(G)|$ nonempty calls,
of linear total input size at each depth for fixed $H$. Each returned
local torso and its supplied drawing are also exact in the joined tree.
\end{lemma}
\begin{proof}
One weight rule bounds the boundary and contracts a positive potential
at every step. Let $m$ be the positive number of interior vertices and
let $b$ be the number of boundary vertices.
Give each interior vertex weight $4R$ and each boundary vertex weight $m$.
For a child $C$, let $t$ be the fraction of the parent's interior
vertices that lie in $C$, and let $b'$ be the order of its neighbourhood
in $G$. Thus $t=|C|/m$, by the definition of that fraction, and
$0<t\le1$: positivity follows because child components are nonempty,
and the upper bound follows because a child uses only parent interior
vertices. Its component
of $J-K$ contains $C$ and every neighbour of $C$ except for at most
$R$ vertices in $K$. The neighbours in that component are in $X$,
since $C$ is a component of $J-(K\cup X)$. Half the parent weight gives
\[
   4Rt+b'\le R+(4R+b)/2=3R+b/2 .
\]
The inequality divides the half-weight bound by the positive number
$m$ and then allows the at most $R$ neighbours in $K$.
The equality collects the two contributions involving $R$.
Consequently $b'\le6R$, because the parent boundary has at most $6R$
vertices and the nonnegative term involving $t$ can be discarded.
The initial call has an empty boundary, so this proves the boundary
bound inductively.
The product $m(3R+b)$ drops by a factor of at least $4/3$ in every step.
Indeed,
\[
 t(6-4t)=9/4-4(t-3/4)^2\le9/4.
\]
The equality completes the square; the inequality discards its
nonpositive square term. Therefore
\[
  t(3R+b')\le R\,t(6-4t)+tb/2
       \le 9R/4+b/2\le(3/4)(3R+b).
\]
The first inequality substitutes the preceding half-weight bound and
multiplies by the positive child fraction. The second uses the
completed-square bound and the fact that the fraction is at most one.
The last uses nonnegativity of the boundary order. Multiplying by $m$
gives the required decrease from parent to child.
This proves the depth bound. If the centre missed $U$, connectedness
would give the same child $(U,X)$ and the product would stay fixed.
Charge each call to one new interior vertex. At one depth the interior sets and edge lists are disjoint. Bucket a parent edge by its remaining interior endpoint when forming children, so a shared boundary vertex never triggers a rescan of its original adjacency. At most $6R$ boundary vertices per call suffice.

\emph{Why each bag has exactly the advertised torso.}
The root bag $P$ is the union of $K$ and $X$. A call finishes when all
its interior vertices belong to this bag, since then it has no children.
For a child with interior component $C$, let $Y$ be its neighbourhood
in $G$. The child uses only $C\cup Y$, and $Y\subseteq P$ because
distinct components of $J-P$ have no edge between them.
Its own root contains $Y$. Thus the
two root bags intersect exactly in $Y$. A vertex of $P$ occurs
below this child only if it belongs to $Y$. Other vertices below
it lie in $C$. Induction gives connected occurrence subtrees. Every
edge incident with $U$ has both ends in $P$ or belongs to one child,
so all original edges are covered.

The adhesions at this node are precisely its outgoing sets $Y$ and
its incoming $X$ (empty at the top). The graph $J[P]$ has all
original edges of $G[P]$ except possibly edges inside $X$, which
are supplied by $K_X$. Completing the sets $Y$ therefore gives
exactly $J\langle P\rangle+K_X$, both locally and in the final tree.
\end{proof}
\subsection{A linkage condition on the bags}\label{sec:lean-order}

A small bag at a weighted centroid is already a separator. A large
one supplies many linked vertices, which we use as targets for the
columns of a grid in the original graph.

For a positive integer $h$, Korhonen's main Theorem~1.2 (arXiv:2411.02658v1)
constructs a tree decomposition in $O_h(|V(G)|+1)+O(|E(G)|+1)$
time, with a computable factor depending on $h$ \cite{Lean}. Its adhesions have order below $h$, and its bags
satisfy the following linkage condition.
Choose two bags, denoted by $B_{t_1}$ and $B_{t_2}$, and respective
vertex subsets $P_1$ and $P_2$. If a $P_1$--$P_2$ separator has
order below $h$ and below the size of each selected set, a minimum
such separator occurs as an adhesion on the path between the two bags.
In particular, let $B$ be one bag and let $(X,Y)$ be a separation
whose order $s$ is below $h$. Then
\begin{equation}
       \min(|B\cap X|,|B\cap Y|)\le s.                    \label{eq:lean-side}
\end{equation}
The inequality follows because a larger intersection with each side
would, by the linkage condition at $B$, give $s+1$ disjoint paths through the
separator $X\cap Y$, which has only $s$ vertices.

Assign each vertex's weight to one bag containing it. From any tree node
move into a branch carrying more than half the total weight while one
exists. Such a move cannot reverse. At the resulting centroid, every
graph component outside its bag occurs in one tree branch and has at
most half the total weight. Subtree sums find a centroid in linear time.

\paragraph{Balancing marked vertices.}
Let $Z$ lie in one bag of a decomposition of $J$ satisfying this
condition with parameter $h$. Consider a tree decomposition of an
induced subgraph containing $Z$. Require each
omitted component to have all its neighbours in a bag. Mark $Z$
and take the bag $S$ at a centroid of this decomposition, weighting
each marked vertex by one. Let $s$ be the order of $S$.
For each omitted component $C$, completing $N_J(C)$ in its bag preserves the decomposition.
A path in $J-S$ between marks can shortcut its excursions through
omitted components using these cliques. Thus each component of $J-S$
has at most $|Z|/2$ marks. If $|Z|>3s$, the case in which the chosen
bag has room for fewer than a third of the marks, choose one component with
more than $s$ marks, or collect components until first exceeding $s$.
The chosen union has at most $\max\{|Z|/2,2s\}$ marks: a single
component obeys the centroid bound, whereas a collection first
exceeding $s$ contains at most twice that many marks. Moreover,
\[
 \max\{|Z|/2,2s\}<|Z|-s.
\]
The strict inequality holds for each term because the total number
of marks exceeds three times the separator order. Thus both inclusive
sides of the resulting separation contain more than $s$ marks.
It follows that $s\ge h$, since a smaller separator would contradict
\eqref{eq:lean-side}. In particular, the
bag at this centroid has order at least $\min\{h,\lceil |Z|/3\rceil\}$.

\begin{lemma}[Width test]\label{par:ordinary-wall}\label{lem:shrink-wall}
For a fixed nonnegative integer $w$ and a graph $G$, in linear time
return a tree decomposition with bags of order at most $3(w+1)$ or
certify $\tw(G)>w$; the certificate follows from the centroid bound
for a larger bag, as proved below. Denote the returned bag-order
bound by $B_0(w)$.
\end{lemma}
\begin{proof}
Apply the preceding decomposition theorem with parameter $w+2$, and
return its tree if every bag obeys the bound.
Otherwise mark a larger bag. The centroid bound above forces a bag
of order at least $w+2$ in every tree decomposition of $G$.
\end{proof}

\paragraph{Forcing roots on the grid boundary.}
For a positive integer $v$, let $b_{\rm pl}(v)$ be the computable
treewidth bound for graphs excluding a fixed planar graph on $v$
vertices, specified in Section~\ref{sec:r5n-numerical}. Let $g$ be an
integer of at least two, and set $a=6144g^4$. Hodor, La, Micek and
Rambaud \cite[Lemmas~18 and~28, arXiv v2]{HLMR} give the following
consequence for every graph $J$ and vertex set $Z$. If $J$ has no
$g$-square grid model with a vertex of $Z$ in every top-row branch,
some induced subgraph containing $Z$ has a tree decomposition of width
at most $30b_{\rm pl}(a^2)+1$ in which each omitted component's
neighbours belong to one bag. Indeed, apply their Lemma~18 with its
auxiliary set empty and order parameter $k=3b_{\rm pl}(a^2)+1$. One
outcome is the tree decomposition, of width at most $10k-12$, which is
below the bound stated here. The other outcome is a $Z$-focused tangle
of order $k$. Since $k$ is at least $b_{\rm pl}(a^2)$, the grid theorem
of Leaf and Seymour \cite[Theorem~1.2]{LeafSeymour15}, in its tangle
form, gives an $(8g^4)$-square grid model in which no separation of
order below $4g^4$ with $Z$ on its first side puts a whole row on its
second side. Lemma~28 of \cite{HLMR} applies because $2g^2\le4g^4$,
and it turns this model into a $g$-square grid model with a vertex of
$Z$ in every top-row branch.

The split algorithm uses the following constants, all depending only
on the excluded graph. Let $\sigma$ and $Q$ be the rendition bound
and wall order of Lemma~\ref{lem:r5g-local}. Let $\rho$ be the bound
on the neighbourhoods of omitted components, $g$ the grid order,
$a$ the grid order in the focused-treewidth theorem, and $h$ the
parameter of the linkage condition. Choose
\[
 \rho=3\sigma+3,\qquad g=2Q,\qquad a=6144g^4,\qquad
 h=\max\{\rho+1,30b_{\rm pl}(a^2)+3\},\qquad R=3h.
\]
The first equality sets the neighbourhood bound of
Lemma~\ref{lem:r5g-core}. The second provides twice as many grid
columns as wall rows. The third sets the square-grid order required by the
focused-treewidth bound. The fourth makes this parameter exceed both the
neighbourhood bound and the bag order allowed by a failed grid
search. The fifth reserves three times that parameter for the
centroid test.
In the algorithm below, let $\omega$ denote the given vertex-weight
function on $J$.

\begin{procedure}{Balanced central set: $\textsc{Split}(J,X,\omega)$}
\label{alg:balanced-split}
\textbf{Input:} the graph, boundary, and weights in
Lemma~\ref{lem:balanced-core}. Use the constants of
Section~\ref{sec:r5n-numerical}.
\begin{enumerate}[label=\arabic*.,leftmargin=1.8em,itemsep=2pt]
\item Compute a decomposition satisfying the linkage condition with
      parameter $h$, and choose its weighted centroid bag $B$.
\item If $|B|\le R$, this is the case in which the chosen bag
      itself meets the boundary bound; use this bag as $K$ and return the exact graph
      $J\langle K\cup X\rangle+K_X$.
\item Otherwise choose $3h$ roots in $B$. Use \textsc{RootedMinor} to
      find a $g$-square grid model with at least one chosen root in each
      top-row branch set.
      Extract the prescribed wall from the grid model.
\item Apply \textsc{Surface} to the wall. Use Lemma~\ref{lem:r5g-core}
      to obtain $K_0$ and an almost embedded supergraph of its torso.
\item If a component $C$ of $J-K_0$ has more than half the total weight,
      let $Y$ consist of the vertices of $B$ in $C$; otherwise let $Y$ be empty.
      Use the union of $K_0$ and $Y$ as $K$.
\item Apply Lemma~\ref{lem:r5g-linear-output} with added set $D$ consisting of $X\cup Y$ to return
      the exact torso on $K\cup X$ and its almost embedding.
\end{enumerate}
\end{procedure}

\begin{proof}[Algorithm and proof of Lemma~\ref{lem:balanced-core}]
Root the top row of a grid at a few vertices of the bag at a weighted centroid.
The columns then connect every wall row back to that bag, even after a small cut.

Use the constants specified before Algorithm~\ref{alg:balanced-split}.
Take the bag $B$ at a weighted centroid of a decomposition of $J$
satisfying the linkage condition with parameter $h$.
If the bag has at most $R$ vertices, use it as $K$ and return the
exact graph $J\langle B\cup X\rangle+K_X$.
Deleting $B$ half-balances the weight and leaves at most $R$ neighbours per component.

Otherwise choose a set $Z$ of $3h$ vertices in $B$ and label them.
The centroid bound forces a bag of order at least $h$ in every
decomposition of the kind in the grid theorem. The width promised
on a negative outcome would give bag size at most $30b_{\rm pl}(a^2)+2$.
This bound is smaller than $h$, because $h$ is at least
$30b_{\rm pl}(a^2)+3$.
Ask \textsc{RootedMinor} for a $g$-square grid with a root in every
top-row branch set. Allow all assignments of the other roots, including no
assignment. The theorem guarantees a positive outcome. The root set and grid size depend
only on $H$.

In the top $Q$ rows of the model retain the edges of $E_Q$. In each branch
choose a spanning tree. For three incident joins, take the median of their
three contacts and the tree paths to them. Their interiors are disjoint;
coincident contacts give zero-length arms. For two joins use their tree path.
This reads a wall subdivision in $J$. Every full wall row meets each of the
$g-2$ interior grid columns, since trimming the corners loses at most the
two end vertices. Each column is a connected union of original branches and
joins, contains a distinct root at its top, and is disjoint from the other columns.

Call \textsc{Surface} on this wall. Read $K_0$ and its drawn supergraph by
Lemma~\ref{lem:r5g-core}. If a component $C$ of $J-K_0$ contains
more than half the weight, let $Y$ consist of the vertices of $B$ in
that component; otherwise let $Y$ be empty.
In the former case let $T$ be the neighbourhood of $C$ in $J$, and
let $s$ be its order. Then $s\le\rho$, by the neighbourhood guarantee
of Lemma~\ref{lem:r5g-core}. Among the more than
$\rho$ disjoint wall rows meeting $K_0$, one avoids $T$ and hence misses
$C$. The wall order satisfies $Q\ge\rho+2$, by the choice in
Section~\ref{sec:r5n-numerical}. There are at least $g-2-s$ interior
columns missing $T$, because the disjoint columns lose at most one
column per vertex of $T$. Moreover $g-2-s>s$, because the grid
order is twice the wall order, that wall order is at least
$\rho+2$, and the separator order is at most $\rho$.
Each of these columns meets that
row and so has its root outside $C$. Inequality~\eqref{eq:lean-side} for
$(C\cup T,V(J)-C)$ gives $|Y|\le s$, because the other side
contains more than $s$ distinct roots of $B$ and the separator order
is below the parameter of the linkage condition.
Use the union of $K_0$ and $Y$ as $K$. Removing $Y$ from the one heavy component leaves
subsets of components of $J-B$, each of at most half the total
weight and with all new
neighbours in $T\cup Y$. This union has at most $2\rho$ vertices,
by the two bounds on $T$ and $Y$, and $2\rho<R$, because $h$
exceeds $\rho$ and $R$ is three times $h$.
Every other component already obeys the bounds.
Finally apply Lemma~\ref{lem:r5g-linear-output} with added set $D$
consisting of $X\cup Y$.
The one rooted-minor search, surface call and scans take the stated time.
\end{proof}
\section{From a rendition to an almost embedded torso}\label{sec:torso-output}
We now turn the rendition into a graph with embedded edges and vortex bags.
Make the boundary of every non-vortex cell and every retained vortex bag
a clique before learning
which additional vertices the recursion will ask to keep. All edges the
centre can need off the apices already have a place in this graph.

\begin{lemma}[An almost embedded supergraph of the torso]\label{lem:r5g-core}\label{sec:located-bag}
Let $\sigma$ be a nonnegative integer, let $J$ be a graph, and let
$A$ be a vertex set of $J$. Given a rendition of $J-A$ with
$|A|$, depth and breadth at most $\sigma$ and
pairwise disjoint closed vortex disks, find a vertex set $K_0$
containing $A$ and every node.
Define the neighbourhood bound $\rho=3\sigma+3$; this choice
allows the apices together with either three cell contacts or two
consecutive vortex overlaps and one boundary vertex.
Each component of $J-K_0$ has at most $\rho$ neighbours.
Return a graph $L$ on $K_0-A$ containing $J\langle K_0\rangle-A$ as a subgraph,
with an almost embedding on the supplied surface using no apices,
the same vortex disks and path bags of order at most $2\sigma+1$.
Denote this bag-order bound by $w$.
Let $s$ denote two plus the represented input size. The time is
$O_\sigma(s\log s)$.
\end{lemma}
\begin{proof}
Keep the nodes and consecutive overlaps of the vortex bags.
By Lemma~\ref{lem:ordered-cuts}, on deleting all other vortex vertices,
the bag at a vortex boundary vertex consists of that vertex and its two adjacent overlaps.
Each such bag has at most $w$ vertices. Make it a clique in that vortex.
Draw every pair of boundary nodes of non-vortex cells along a boundary arc of its own cell.
For two attachment vertices choose either arc, and for three choose the arc avoiding
the third attachment vertex. Distinct such arcs have disjoint interiors. Insert all chords as unmarked edges of the map, and
mark one copy of each pair, found by bucketing the endpoints. Keep all
nodes in the base and all retained vortex vertices in their bags.

Cells meet only at retained nodes. Every omitted vortex vertex belongs to
a single original bag, so an omitted component there has all its nonapex
neighbours in one retained bag. An omitted component in a non-vortex cell has all
its nonapex neighbours among its cell's attachment vertices. The neighbourhood thus has
order at most $|A|+\max(3,w)$. This bound satisfies
\[
 |A|+\max(3,w)\le\rho.
\]
The inequality uses the apex bound, the chosen bag-order bound, and
nonnegativity of $\sigma$: their sum is at most $3\sigma+3$.
Every pair of nonapex neighbours is an edge of $L$.
Each original edge between retained nonapices
also belongs to a cell or a common bag. This proves the inclusion.
\end{proof}
\section{Constructing the exact torso}\label{sec:disk-normalization}
Adding vertices to the centre can only shrink its old components.
Consequently the final torso off its added apices is a subgraph of the graph
already drawn. A scan of the original input selects precisely its edges.

\begin{lemma}[Adding vertices to an almost embedded torso]\label{lem:r5g-linear-output}\label{sec:exact-local}
Let $J$ be a graph, let $K_0$ be a vertex set of $J$, and let $A$
be a subset of $K_0$. Let $\rho$, $b$, $w$ and $g$ be nonnegative integer
bounds. Every component off $K_0$ has at most
$\rho$ neighbours. Supply an apex-free almost embedding of a supergraph
of $J\langle K_0\rangle-A$ on those same vertices, with $b$ disjoint
vortex disks or fewer, bag size $w$ and Euler genus $g$ or less. Given a
vertex set $D$ of $J$ and a subset $X$ of $D$, let $P$ be the union of
$K_0$ and $D$, and let $a$ be the number of vertices in $A\cup D$. In
linear represented time for fixed $a,\rho,b,w$, return
$F=J\langle P\rangle+K_X$ and draw it on the same surface, with at most
$a+(a+3b)w$ apices, $b$ disjoint disks or fewer, bag size at most
$(a+1)w$, and represented size $O_{a,b,w,g}(|P|+|E(F)|+1)$.
\end{lemma}
\begin{proof}
Let $Z$ be the union of $A$ and $D$, and set these vertices aside.
Each component off $P$ lies in one component
off $K_0$. Its neighbours outside $Z$ are therefore old neighbours
already joined in the supplied graph. Also $X\subseteq Z$, because
$X$ was required to lie in $D$. Therefore every
required edge off $Z$ has a drawing location.

Find the exact graph by listing $J[P]$, the pairs in $X$ and all
neighbour pairs of each component off $P$. There are at most
$\rho+|D|$ neighbours per component. Form the simple graph of these pairs in
linear time by bucketing the endpoints. This gives exactly
$F=J\langle P\rangle+K_X$. Keep the base and vortex edges off $Z$ that
lie in $F$. Distinct vortices are disjoint, so at most $|E(F)|$ vortex
edges remain.

Delete $Z$ from the supplied bags. If a disk has fewer than four
surviving boundary vertices, promote all its remaining vertices to apices.
All discarded disks together had at most $a+3b$ positions before deletion,
each with at most $w$ vertices. In every other disk give each vacated bag
to the next surviving vertex, or to the last vertex for a vacant suffix.
Uniting each block of at most $a+1$ old bags preserves occurrence intervals
and covers every surviving edge. Remove the labels of the final apex set $A'$, which
consists of $Z$ and the vertices of discarded vortices, and unmark the
base edges outside $F-A'$. Then compress the map as in
Section~\ref{par:centre-face-update}.
\end{proof}
\begin{proof}[Proof of Theorem~\ref{thm:r5-general}]
If $H$ has no vertices, return the empty model. If $N$ is below the
threshold $\theta(H)$ of Section~\ref{sec:r5n-numerical}, search exhaustively for an $H$-minor
model, and return the single bag $V(G)$ when there is none. Otherwise
test $H$ before separating the components, since branches of a
disconnected target can lie in different components of $G$.
The unrooted request of Lemma~\ref{par:read-path-folio} returns the
model or certifies exclusion. For planar $H$ on a negative outcome,
Section~\ref{sec:r5n-numerical} bounds the treewidth, so
\textsc{WidthTest} must return bags of bounded order. Then every torso
has bounded order and needs no almost embedding. For nonplanar $H$ on a negative outcome apply
Lemma~\ref{lem:r5g-recursion} and join component trees at empty
adhesions, using one empty bag for an empty graph. The resulting exact torsos have their prescribed
surfaces by Lemma~\ref{lem:balanced-core}.

Let $n$ and $m$ denote the numbers of vertices and edges of the input
graph, and let $N$ denote their sum.
On a negative minor test for a planar target, \textsc{WidthTest} returns linearly many bounded-order
bags, so the output has linear size. Otherwise there
are at most $n$ nonempty calls by Lemma~\ref{lem:r5g-recursion},
each with one bag. Write $T$ for the decomposition tree. For each node
$t$ of $T$, write $B_t$ for its bag. Summing over the nodes of $T$ gives
\[
 \sum_t |B_t|=n+\sum_{tt'\in E(T)}|B_t\cap B_{t'}|,
\]
by counting vertices and edges in each occurrence subtree. Every
adhesion here has order at most $6R$, giving $O_H(n+1)$ bag entries.
Write $e_t$ for the number of torso edges at a node $t$. The bags
containing a vertex form a subtree, so a pair lying in two bags has both
ends in the adhesion leaving the first bag toward the second. Hence each
torso edge at $t$ is a pair inside an adhesion at $t$, or an original
edge of $G$ lying in no other bag. Each of the fewer than $n$ tree edges
has at most $(6R)^2$ adhesion pairs at its two ends, so
$\sum_te_t\le m+(6R)^2n$. By Lemma~\ref{lem:r5g-linear-output}, the
almost embedding at $t$ has size $O_H(|B_t|+e_t+1)$. Summing over all
nodes gives output size $O_H(N+1)$.

At each depth the sum of the represented input sizes is $O_H(N+1)$.
For any positive real $\varepsilon$, use the computable bound at exponent
$1+\varepsilon/2$ for each call, and bound the $O_H(\log(N+2))$ recursion
levels by $O_{H,\varepsilon}((N+2)^{\varepsilon/2})$, since the initial
potential of Lemma~\ref{lem:r5g-recursion} is at most $3Rn$. Equivalently the total is
$(N+2)^{1+o(1)}$ for fixed $H$. None of the choices uses $\varepsilon$.
\end{proof}
\section{Constructing a cylinder after excluding crooked paths}
\label{sec:r5s-society}

We first compress components attached at few vertices. The vortex-free disk
test then gives a smaller graph in which a simple cycle can specify the
vortex boundary. The same operation lifts a drawing through each replacement.

\begin{lemma}[Construct a cylinder under a path exclusion]
\label{lem:promised-cylinder}
Let $u$ be an integer of at least four. Given a society $(G,\Omega)$
with no crooked transaction of order $u$, even one whose paths may have internal vertices in $\Omega$, return a cylindrical
rendition of depth at most $18u+4$.
Use $s$ for the input size $\|G\|+2$.
The deterministic running time is $O_u(s^{1+o(1)})$, with a computable coefficient. The input may be disconnected.
\end{lemma}
\begin{procedure}{Society decomposition and cylinder construction}
\label{alg:society}
\textbf{Input:} a society $(G,\Omega)$ and an integer $q$ of at least four.
\begin{enumerate}[label=\arabic*.,leftmargin=1.8em,itemsep=2pt]
\item Apply Lemma~\ref{lem:r5s-selector}. Return a crooked transaction
      of order $q$ if one is found.
\item Otherwise set $u=2q-2$, the order whose exclusion is certified
      by Lemma~\ref{lem:r5s-selector}, also for paths with internal
      vertices in $\Omega$, and call $\textsc{Cylinder}(G,\Omega,u)$.
\end{enumerate}
\textbf{Procedure} $\textsc{Cylinder}(G,\Omega,u)$:
\begin{enumerate}[label=\arabic*.,leftmargin=1.8em,itemsep=2pt]
\item Run \textsc{Disk} on $G$. If it has a vortex-free rendition,
      distinguish one cell (adding an empty cell if necessary), and return.
\item Otherwise set $d=3u+7$, the depth supplied by Graph Minors IX
      (6.1)~\cite{RS9}, and $k=2d+2$, which makes the attachment threshold
      one larger than twice that depth plus one. Apply
      Lemma~\ref{lem:r5s-compact} to obtain the bounded replacements $J$,
      and run \textsc{Disk} on $J$ to obtain its node set.
\item Form the torso $T$ on the node set returned by \textsc{Disk},
      retaining a separate copy of each replacement clique.
      Apply \textsc{FindRim} with the width bound derived in the proof below.
\item Embed its two-hub exterior, remove the hubs, and place the selected
      inside subgraph in the distinguished cell.
\item Apply Lemma~\ref{lem:r5s-restore} first from $T$ to $J$ and then
      from $J$ to $G$. Return the resulting cylindrical rendition.
\end{enumerate}
\end{procedure}

\begin{proof}
\phantomsection\label{alg:r6-cylinder}
Run \textsc{Disk} on $G$ first. If it returns a vortex-free rendition,
return it after distinguishing a cell (add an empty one if necessary).
Otherwise $(G,\Omega)$ has a cross by Lemma~\ref{lem:r5s-rural}.
Replace the pieces before looking for the boundary cycle. Use the depth bound $d$
and attachment threshold $k$ from Algorithm~\ref{alg:society}.
Let $m(k)$ denote the bound on the order of each replacement supplied
by Lemma~\ref{lem:r5s-compact}. Construct the reduced graph $J$ of
Lemma~\ref{lem:r5s-compact} directly from $G$.
Let $R$ denote its retained set containing the society vertices.
The cross transfers to $J$ by the partition guarantee, so \textsc{Disk}
on $J$ returns a set of nodes. Let $B$ be this set. In the torso $T$ on
$B$ keep a separate clique copy for each component off $B$. Then $(T,\Omega)$ has no vortex-free disk rendition. It has the same crooked
transactions of order $u$ as $J$ and as $G$, even one whose paths may have internal vertices in $\Omega$, by the
terminal-partition guarantee of Lemma~\ref{par:folio-replacement}. Each
nonempty set off $\Omega$ has at least four neighbours in $T$. We use
Robertson and Seymour, Graph Minors IX~(6.1)~\cite{RS9}, in the
rendition terminology of KTW immediately before Lemma~3.6
\cite[v2]{KTW}: a $3$-connected, internally four-connected society with
no crooked transaction of order $u$, even one whose paths may have internal vertices in $\Omega$, for an
integer $u$ of at least four, has a cylindrical rendition of depth at
most $3u+7$. The four-neighbour condition implies both connectivity
conditions. Delete loops and retain one copy of each edge,
apply the result to the resulting simple graph, and then return
each parallel copy to its own edge group.

Let $U$ be a vertex set of $T$ disjoint from $\Omega$, and let $S$
be its neighbourhood in $T$. Suppose $|S|<k$, the range of
neighbourhood orders required by \textsc{FindRim}. Add to $U$
every component of $J-B$ touching $U$, obtaining $U'$. Its neighbours
in $J$ all lie in $S$, since each added component's attachment vertices form a clique
in $T$. The links to $\Omega$ give $|U'\cap R|\le |S|$, because
one more vertex in this intersection would have disjoint paths to
$\Omega$ through a separator of size $|S|$; the linkage guarantee
applies since the separator order is below $k$.
This argument does not require every vertex of $R$ to belong to $B$:
vertices of $R$ omitted from $B$ are included in
$U'$ when their component is added. Take a central bag $D$ consisting
of $S\cup(U'\cap R)$. For each component $K$ of $J[U'-R]$, take
one leaf $D\cup K$. Each $K$ lies in one bounded replacement.
These bags cover $J[U'\cup S]$ and the clique on $S$.
In every bag replace each vertex of an added component by all its
at most three attachment vertices. The bags meeting a connected component form a
subtree meeting each attachment vertex's old subtree, so this covers
$T[U\cup S]+K_S$ with bags of order at most $3(2k-2+m(k))$.
Let $b$ denote this bound: the central bag has at most $2k-2$
vertices, a leaf adds at most one replacement, and replacing each
vertex by at most three contacts accounts for the factor three.
Apply \textsc{FindRim} to $T$ with $d,b$.
Embed its two-hub exterior, open the hub stars and insert the selected
inside as one cell. The planar part has a thin non-vortex cell for each edge assigned to the exterior and original parallel copies may be drawn side by side.

Apply Lemma~\ref{lem:r5s-restore} first with donor $T$ and originals
in $J$, with attachment bound three, then with donor $J$ and originals
in $G$, with attachment bound $2d+1$.
The claimed bound follows from
\[
       d+8+2d+6=3d+14=9u+35\le18u+4.
\]
The first equality adds the two restoration costs. The second
substitutes the chosen depth bound. The inequality follows because
$u$ is at least four: the right-hand side minus the preceding
expression is $9u-31$, which is positive in this range.
Replacing components and finding the boundary cycle take almost-linear
time, and both lifts are linear.
\end{proof}
\subsection{Shortcuts at small boundaries}

We keep a bag containing the society and discard the components behind its small interfaces. At three attachment vertices or fewer, completing the attachment vertices preserves disjoint connections exactly.

\begin{lemma}[A bag linked to the boundary]\label{par:linked-boundary-bag}\label{lem:r5s-four}
Given a graph $K$, a vertex set $\Omega$ and a positive integer $k$, find
a vertex set $R$ containing $\Omega$ such that every component off $R$ has fewer than $k$
neighbours. Any at most $k$ vertices of $R$ have disjoint paths to distinct
vertices of $\Omega$, allowing length zero. The time is linear for fixed $k$.
For any $R$ whose omitted components each have at most three neighbours,
completing their neighbourhoods preserves the exact intersections with $R$
of families of disjoint connected sets that all meet $R$. A forest realizing
these intersections in the torso lifts to original trees in linear time.
If in addition any at most four vertices of $R$ link
disjointly to $\Omega$, every nonempty torso set off $\Omega$ has at
least four neighbours.
\end{lemma}
\begin{proof}
A fresh $k$-clique adjacent to all of $\Omega$ singles out the bag.
Apply the same decomposition theorem with parameter $k$. The fresh
clique has a unique bag because every adhesion has size below $k$. That bag contains each vertex of $\Omega$ by the clique
property. Delete the fresh vertices to get $R$. Each component off $R$
attaches within one adhesion. Link the selected vertices to as many fresh
vertices by the linkage condition and stop at the first visits to $\Omega$.

For each distinct neighbourhood record its clique and one supplying component.
Shortcut excursions to restrict a forest to $R$. To lift it, keep original edges
and assign each other edge to one supplying clique. Two trees using that
clique would need four distinct attachment vertices. Assign all interior vertices of its recorded component to that tree.
This joins the used attachment vertices without using any other
attachment vertex. Each supplying component
is scanned once. Trim each lifted connected set to a tree by breadth-first search. The disjoint links
from $R$ to $\Omega$ survive shortcutting. If a nonempty torso set
$U$ off $\Omega$ had at most three neighbours, link them and one vertex of
$U$ to $\Omega$. The neighbours already occupy every exit of $U$.
\end{proof}
\subsection{Test for a vortex-free disk}
\label{sec:r5s-rural}

A vortex-free disk can be recognized by drawing a plane graph with the boundary in its prescribed order. We retain enough vertices for a crossing-pair obstruction to survive the conversion.

\paragraph{Drawing small pieces as stars.}\label{par:clique-disks}
Group pieces on at most three attachment vertices by radix sorting their attachment sets.
Form the simple graph obtained from the exterior edges and the attachment cliques
by deleting loops and retaining one copy of each edge, together with a separate
cycle and hub spokes for each prescribed boundary. Embed this simple
graph once \cite[Theorem~1 and Corollary~2]{BoyerMyrvold}.
Remove each hub to open its wheel face.
By the existence test below, each three-attachment group bounds a distinct
triangular face, which becomes its cell. Insert a parallel digon cell along
the corresponding edge for each two-attachment group and each non-loop exterior
adjacency, keeping parallel copies together. Insert a loop cell in a vertex
sector for each one-attachment group, each loop, and each empty-attachment
group. Keep isolated society vertices as nodes. The scans are linear.

We use the following existence test for adding these stars. Suppose the
exterior of $J$ is drawn with the outer wheel, and possibly a second
wheel replacing a vortex on at least four vertices. Suppose every nonempty
set of $J-\Omega$ has at least four neighbours. If each requested attachment vertex
set is a clique of exterior edges, all its grouped stars fit.
For a triple, consider its triangle in the simple graph obtained by
deleting loops and retaining one copy of each edge. After deleting
its vertices, every surviving original exterior vertex reaches a surviving
vertex of $\Omega$ by the neighbourhood bound. Replace vortex excursions
by inner spokes and finish at the outer hub. The inner hub also reaches
it through a surviving vortex boundary vertex. Thus the side away from the outer
hub contains no vertex and is a triangular face. Distinct triples use
distinct faces. Taper their stars inside those faces, leaving a thin
edge strip for each pair and a sector for each singleton. The algorithm
embeds the simple torso with its wheels once.

\paragraph{The disk criterion.}\label{par:r6-ktw-disk}
The Two Paths Theorem \cite[Theorem~2.1, v2]{KTW} says an internally
four-connected society is cross-free exactly when it embeds in a disk
in its specified order. It requires at least four boundary vertices.
Its connectivity hypothesis excludes a separation $(A,D)$ of order
at most three in which $A$ contains the society, $D$ has a vertex
outside $A$, and, if the separation has order three, the subgraph
induced by $D$ has at least four edges.

\begin{lemma}[A vortex-free disk test]\label{lem:r5s-rural}
Let $(G,\Omega)$ be a society. It has a vortex-free disk rendition exactly when it has no
cross. In linear time always return a vertex set $B$ containing $\Omega$ with the
following guarantees, and either a vortex-free rendition or a certificate
that none exists. Every component off $B$ has at most three neighbours.
Every nonempty set off $\Omega$ in the torso on $B$ has at least four
neighbours. Any at most four vertices of $B$ link disjointly to $\Omega$,
allowing trivial paths. If the society has at least four vertices,
the same drawing can use any supplied set $B$ containing $\Omega$
and satisfying the three-neighbour and linkage conditions, provided
the input is cross-free. It has separate cells for distinct
component-neighbour sets and original adjacencies on $B$, with parallel
original copies allowed together.
\end{lemma}
\begin{proof}
We test the simple torso on the node set together with a wheel fixing
the society order. In a vortex-free disk a cross would give disjoint
arcs with alternating ends, since two disjoint passages in one cell need
four attachment vertices. For at most three boundary vertices use
the society itself as the node set $B$, and use one cell.
Otherwise use the supplied $B$ or obtain it from
Lemma~\ref{par:linked-boundary-bag}. In its clique torso $T$ the
shortcut and expansion through attachment sets of size at most three preserve crosses by the same lemma.
Its four-neighbour bound excludes every forbidden shore of the disk criterion. Thus on a cross-free
input $T$ embeds with the outer wheel. Its grouped stars fit by
Section~\ref{par:clique-disks}.

Apply this construction to the simple torso $T$ on $B$, the outer wheel
and the component groups. On a negative planarity outcome return $B$. On
a positive outcome, removing the hub and inserting the cells of the
groups gives the required vortex-free rendition.
\end{proof}
\subsection{Replace components attached to a linked bag}
\label{sec:r5s-compact}

Each component keeps its own representative. Marking one neighbour of every
attachment vertex ensures that a single interior component can still join all its attachment vertices.
For a fixed attachment set, a terminal partition specifies the exact
intersections of that set with a family of pairwise disjoint connected
subgraphs. Singleton blocks reserve attachment vertices unused by
the other subgraphs. Preserving these partitions therefore preserves
the disjoint connections needed by a transaction.

\begin{lemma}[Replacing components by bounded graphs]\label{lem:r5s-compact}
Let $(G,\Omega)$ be a society and let $k$ be an integer of at least
four. Use $s$ for the input size $\|G\|+2$.
In $O_k(s^{1+o(1)})$ time, compute a graph
$J$ by replacing each component off a vertex set $R$ containing
$\Omega$. For each component, let $S$ be its attachment set in $R$.
The replacement uses these same attachment vertices, and $|S|<k$
by the linked-bag construction in Lemma~\ref{par:linked-boundary-bag}.
The replacement has computably bounded order $m(k)$ and preserves
all disjoint terminal partitions on $S$. It is a clique on the attachment set or a
connected graph with an interior component adjacent to every attachment vertex.
Any at most $k$ vertices of $R$ link disjointly to $\Omega$ in $J$.
\end{lemma}
\begin{proof}
Protect an interior neighbour at each attachment vertex, so a replacement still has
one interior component touching them all.
Take $R$ from Lemma~\ref{par:linked-boundary-bag}. For each component
keep its edges with an interior end as one piece. When the attachment
set has at most three vertices, use one
separately recorded clique on the attachment set: every partition has at most one nonsingleton
block, which can be joined through the component avoiding all other attachment vertices.

Otherwise label the attachment vertices. For each attachment vertex
$v$ in $S$, choose and label one interior neighbour $x_v$, identifying
repeated labels. Ask \textsc{RootedMinor} for a
bounded graph preserving adjacencies between roots and terminal partitions.
With all attachment vertices blocked, the vertices $x_v$ can be joined in one tree.
Hence they lie in one interior component of the returned graph, adjacent
to every attachment vertex by the preserved edges $vx_v$. Discard any other
interior component with no neighbour in the attachment set and forget the additional root labels.
All terminal partitions are preserved, since such components serve no block
meeting an attachment vertex. Exchange at the attachment vertices
(Lemma~\ref{par:folio-replacement}) preserves the links from $R$
to $\Omega$. At most $k-1$ attachment vertices are repeated per input component,
so the graph requests have the asserted total time.
\end{proof}
\subsection{Interval cuts across a plane annulus}
\label{sec:r5s-cycle-annotation}

Minimum vertex cuts measure the depth at a boundary. They also bound how much depth an inner disk can add to a planar annulus.

\begin{lemma}[Depth by interval separators]
\label{lem:r9s-depth-separators}
Let $(G,\Omega)$ be a society.
For a partition of $\Omega$ into two nonempty segments $A$ and $B$,
let $\lambda_G(A,B)$ be the minimum size of a vertex set
$S$ such that no component of $G-S$ meets both
$A-S$ and $B-S$.  In particular, $S$ is allowed to contain boundary
vertices.  Then
\[
 \operatorname{depth}(G,\Omega)
     =\max_{(A,B)}\lambda_G(A,B).
\]
The equality is the vertex version of Menger's theorem applied to
each interval partition: shortening the resulting paths at society
visits produces a transaction, as proved below. The maximum
ranges over the interval partitions just described, and is taken
to be zero when the society has fewer than two vertices.
\end{lemma}
\begin{proof}
Paths between two boundary intervals can be shortened to consecutive
boundary visits. By Menger's theorem the minimum cut, allowing endpoints, equals
the maximum number of disjoint $A$--$B$ paths. Direct each path
from $A$ and keep the segment from its last society visit before
its first $B$ vertex to that vertex. The preceding visit lies in
$A$, so these segments give a transaction of the same size.
Conversely enlarge the two endpoint intervals of any transaction
to a partition of the whole order. Its paths certify the same
lower bound for that interval cut.
\end{proof}

\begin{lemma}[Adding a society across a plane annulus]
\label{lem:annular-cut-addition}
Let $P$ be a plane graph between an outer cyclic list $O$ and an
inner cyclic list $I$ on their respective boundary circles, whose
open outside and inside disks are disjoint. The circles may touch
at vertices. Attach a society $(H,I)$ of depth $d$ in
the inner disk, meeting $P$ only on $I$. For any interval
partition $A,B$ of $O$ and any $A$--$B$ cut $S$ in $P$, there
is a vertex set $T$ of $H$ of size at most $d$ such that $S\cup T$
separates $A,B$ in $P\cup H$. In particular,
\[
      \lambda_{P\cup H}(A,B)\le\lambda_P(A,B)+d .
\]
The inequality applies the asserted extension to a minimum cut in
$P$; the proof constructs its at most $d$ additional vertices by
separating two intervals on the inner circle.
\end{lemma}
\begin{proof}
On the inner circle the components have nonalternating contacts.
Indeed work in the closed disk complementary to the open inner disk.
In $P-S$ join the surviving $A$ vertices by an arc just outside their
outer interval, and do the same for $B$. The arcs are disjoint.
Their components $K_A,K_B$ are distinct because $S$ was a cut.
The contacts of any two components cannot alternate on $I$, since
disjoint paths joining alternating points cannot lie in this disk.

If either side has no surviving vertex or its component misses $I$, the
old cut suffices. Otherwise all contacts of $K_B$ lie in one open gap
between successive contacts of $K_A$. With one $K_A$ contact its gap
is the rest of $I$. Every other component with a contact in the gap
has all its contacts there, by the same nonalternation.
Cut the gap from its complementary interval in $H$ using at most $d$
vertices (Lemma~\ref{lem:r9s-depth-separators}). Every component on either
side of the gluing now meets at most one of the two surviving intervals.
\end{proof}
\subsection{Lifting a cylindrical rendition}
\label{sec:r5s-restoration}

An exterior piece can be exchanged before we draw the non-vortex cells.
Pieces touching the old vortex will all go into one larger disk.
Their attachment sizes control the extra depth at the two ends of any interval.

\begin{lemma}[Lifting through terminal partitions]\label{lem:r5s-restore}
Let $s$ and $d$ be nonnegative integer bounds on attachment order
and depth, respectively. Let $R$ be a vertex set, and let $\Omega$
be a cyclic order on a subset of $R$. Suppose $G$ and $J$ are formed
from the same graph on $R$
and corresponding lists of pieces. Each edge is assigned to one piece.
Distinct pieces meet only in their listed attachment vertices in $R$,
and each piece has at most $s$ attachment vertices.
Corresponding pieces realize the same disjoint terminal partitions.
Each piece of $J$ is a clique on the attachment set or is connected and has an
interior component adjacent to every attachment vertex. Given a depth-$d$
cylindrical rendition of a society $(J,\Omega)$ that has no vortex-free
disk rendition, find a
cylindrical rendition of $(G,\Omega)$ of depth at most
$d+2\lfloor s/2\rfloor+6$, in linear represented time for fixed $s$.
\end{lemma}
\begin{proof}
An auxiliary graph keeps the old vortex boundary among the nodes
returned by the disk test. We then follow the face of a block around
all pieces that still need to be exchanged.

Let $H$ be the distinguished cell graph and $C$ its cyclic contact list.
The contact list satisfies $|C|\ge4$, because a distinguished cell with
at most three contacts could instead be treated as a non-vortex
cell. Call a piece exterior if it is assigned no edge
of $H$ and meets $V(H)$ only at its attachment vertices on $C$. Keep separate auxiliary
copies of the steps of $C$ and $\Omega$. Remove the interior vertices
and edges of $H$. Let $m$ be the number of contacts, and list them
as $c_1,\ldots,c_m$ in the order of $C$. Inside $C$ draw a second cycle on
$c'_1,\ldots,c'_m$ and, for each cyclic index $i$, join $c'_i$ to
$c_i,c_{i+1}$.
This auxiliary graph remains connected after three deletions: two gaps of length
at least two would be needed to disconnect the square of its alternating
$2m$-cycle.

Exchange all exterior pieces for their originals and run \textsc{Disk}
on the society with this auxiliary graph. It is cross-free: a cross
transfers through the attachment vertices to the drawing with the
auxiliary graph before the exchanges, which is vortex-free.
Every vertex of the auxiliary graph belongs to the returned node set. To see this, fix a
cross in $J$. Each path uses an edge of $H$: a path avoiding $H$
tracks a disk arc separating the other path's alternating ends. The
open vortex lies on one side of that arc. Four disjoint end segments
therefore link $C$ to $\Omega$ outside $H$ and transfer through the
exchanges. After three deletions the surviving auxiliary graph can reach $\Omega$
by one of these segments. No omitted component on at most three attachment vertices
can contain a vertex of that graph.

In the plane incidence drawing returned by \textsc{Disk}, the auxiliary graph's
vertices are nodes and its edges are original edges. If an auxiliary copy shares a cell with two boundary nodes with parallel real edges, separate the copies as parallel arcs, preserving their assigned cells.
Contract the inner cycle to a hub and keep one spoke per vertex of $C$.
Open its hub stars, restore
$H$ in the inner disk and erase the auxiliary edges, retaining their
boundary arcs in the face map. This is a cylinder of the mixed graph $M$
in which only the remaining pieces are still represented by their bounded replacements.

Use triangles or digons on the actual contacts of non-vortex cells,
keeping subgraphs with one attachment vertex at their vertices and subgraphs with no attachment vertices separately.
Together with both boundary curves this gives a $2$-connected plane
frame. Indeed, after any one deletion the surviving node set in the
torso returned by \textsc{Disk} reaches the outer cycle by its four-neighbour
conclusion. Shortcut excursions through the auxiliary graph on the
surviving old boundary cycle.
All shortcuts through non-vortex cells use their contact edges.

Mark $C$, every exterior node of a remaining piece, and all contacts
of any non-vortex cell containing an edge or an interior vertex of such a
piece, or one of its attachment vertices as an interior vertex of the cell.
The marks connect to $C$ in the frame. From a vertex in a remaining
piece follow it to its first vertex on the old vortex boundary and shortcut cell runs.
For a contact marked on account of a vertex hidden in its cell, begin
across that cell to the first exit of this route. All these visited
frame vertices are marked.

Delete the marks, keeping a marked outer vertex only with its two outer
arcs. In the block containing the outer cycle take the face containing
the old open disk. The connected marks lie in this face, using the
free inward sector at a marked outer vertex. Its boundary $D$ is a simple
cycle. A block scan and the rotation locate it by following a path
from a mark to its first block vertex, or using that inward sector.
Every inside face along an edge of $D$ in the original frame meets a
mark. Otherwise its boundary survives, shares that edge with the block,
and bounds the chosen face away from the old disk. All cells incident
to a mark lie on the inside. Assign each cell to the side of its open
face, separating coincident contact arcs if necessary. This encloses
every remaining piece, and no interior vertex of one lies on $D$.
If $D$ had at most three contacts the drawing would be vortex-free,
contrary to the cross that transfers from $J$ to $M$.

For an interval partition of $D$ take its two last vertices as breaks.
From each break go across an inward face to a mark, stopping at once
on $C$. A mark in a remaining piece reaches $C$ using at most two
of that piece's attachment vertices. A piece with no attachment vertices uses an internal route;
no transaction with ends on the new boundary cycle can meet it. In a piece that is not a clique with attachment vertices, each interior component has a neighbour in the attachment set.
Approach an attachment vertex from each end within its own
component when needed, then join the attachment vertices through the interior component
adjacent to them all. A clique on the attachment set supplies the direct edge.
Stop upon first reaching $H$, at a vertex of $C$. If the mark is
only a contact of a cell containing a hidden piece vertex, cross
that cell first to the first exit on the route from the hidden
vertex. Shortcut all subsequent cell runs. Apart from the break and
this possible extra contact the route visits only actual vertices
of one remaining piece. A route going directly to $C$ has just its
one end there.

The two routes and old hub spokes form a connected set meeting both
breaks. Disk separation therefore makes their frame vertices a cut
between the two open intervals in the annulus on $D,C$.
Lemma~\ref{lem:annular-cut-addition} adds at most $d$ vertices for $H$.
Each transaction projects through non-vortex cells using only actual
contact vertices of its paths. At one break count its break and the
possible extra contact. Distinct paths hitting the interior part of
its route each use two distinct attachment vertices of the piece, since neither
end is interior. A path hitting only route attachment vertices uses at least one,
and there are at most two such paths. Let $z$ be the number of
paths charged to the piece. They use at least $2z-2$ attachment
vertices. Hence
$z\le\lfloor s/2\rfloor+1$, because the piece has at most $s$
attachment vertices and $z$ is an integer.
A route ending directly on $C$ costs no more. Adding the two charges
and the $d$ vertices gives the asserted bound.

Replace the enclosed pieces by their originals in the new disk.
Any transaction in it transfers to $M$ by one disjoint terminal
partition per piece, since the new boundary cycle has no interior vertex of a
replaced piece. Unused vertices of that cycle stay blocked. The scans,
the disk test and the embedding take linear represented time.
\end{proof}
\section{Finding a vortex boundary in the reduced society}\label{sec:r5-clean-logic}

We seek a cycle and the subgraph to place inside it.
A large planar grid lets the search discard a vertex far from every possible
boundary cycle. Once the remaining graph has bags of bounded order, one set query reads
the cycle and the inside edges. Section~\ref{sec:r5s-restoration} uses them
on the full graph.

\begin{theorem}[Finding a vortex boundary]\label{thm:r5c-dynamic}
Let $d$ be a nonnegative integer, and let $(J,\Omega)$ be a society
with at least four boundary vertices admitting a cylindrical
rendition of depth at most $d$. Add a separate auxiliary cycle through $\Omega$ and an
outer hub adjacent to all its vertices, obtaining a nonplanar graph $F_0$.
Assume every nonempty set off $\Omega$ in $J$ has at least four neighbours.
Let $b$ be a nonnegative integer with the following property. For each
vertex set $U$ of $J$ disjoint from $\Omega$, let $S$ be its
neighbourhood. Whenever $S$ has at most $2d+1$ vertices, suppose
$J[U\cup S]+K_S$ has bags of order at most $b$.
Supply this bound and define the excluded rooted-grid order by
$p=1+\max\{3(2d+1),b\}$; this choice exceeds both the expanded
exterior bag order and the assumed bag order for every omitted part.

In $O_{d,p}((\|J\|+2)^{1+o(1)})$ time return a simple cycle $C$
of at least four vertices in $J$ plus its auxiliary cycle, and a subgraph
$H$ of $J$ with the following properties. The vertices of $C$ belong to $H$.
All other vertices of $H$ avoid $\Omega$ and have all their original edges
in $H$. No copy on $C$ belongs to $H$. The society $(H,C)$ has depth
at most $d$ in the order of $C$. Erasing the edges of $H$ and its
off-cycle vertices from $F_0$, then adding a fresh hub on $C$, gives
a planar graph. Return the identifiers of the actual copies on $C$ and in $H$.
\end{theorem}

\paragraph{Finding the two sets.}\label{alg:r10-cylinder}
In a vertex-induced residual $F$ of $F_0$, call a pair $C,H$ satisfying
the same conditions \emph{permitted} if every vertex of $H$ retains
all its neighbours in $F_0$. Denote the vertex set of $H$ by $W$.
In the exterior planarity test use the surviving
graph $F$ in place of $F_0$. Call Lemma~\ref{par:suffix-quotient} with no
roots on $F_0$ and the square-grid query of Section~\ref{sec:centre-query}.
Every component of $J$ meets $\Omega$ by the four-neighbour condition,
so $F_0$ is connected. A positive outcome deletes one vertex without changing any
permitted pair (Lemma~\ref{lem:r5c-clearing}). A negative outcome gives bounded width
as proved in Section~\ref{sec:collar-wall}. On the final bags read a
permitted pair and return its original identifiers.
\subsection{Why a boundary cycle exists and what its inside excludes}
\label{sec:r6c-rim-bound}

We first show that a suitable boundary cycle exists. Its inside cannot meet every
branch of a sufficiently large grid; this will force the planar region
used by the deletion search.

\paragraph{Grid blocks and bag size.}\phantomsection\label{par:grid-blocks}
Say that a vertex set roots a minor model if it meets every branch set.
In a grid model, a rectangular array of disjoint blocks is itself a grid
model: unite each block's branches using their grid joins and retain one
join across each shared side. If each block meets a set $W$, the resulting
grid is rooted in $W$. Any host of a $p$-by-$p$ grid minor needs a bag of order at least $p$.
In the host, the union of the branch sets of a row and a column is connected
because adjacent branches are joined, and every two such crosses meet in
their shared branch. Their bag subtrees in any tree decomposition of the
host are connected and meet pairwise, so they have a common node by subtree
Helly. Its bag meets every row or every column, since a row and a column
both missed by the bag would give a cross missed by the bag. Because
distinct branch sets are disjoint, this bag has at least $p$ vertices.

\begin{lemma}[A boundary cycle and a bound on rooted grids]\label{lem:r5s-cycle}\label{lem:r5c-annotation}
Under the hypotheses of Theorem~\ref{thm:r5c-dynamic}, the original graph
$F_0$ has a permitted pair. In any induced residual $F$, the vertex set $W$
of a permitted inside graph (a solution in $F$ with all original neighbours
of its inside vertices intact) is connected in $F$ and cannot root a
$p$-by-$p$ grid minor.
\end{lemma}
\begin{proof}
Tighten an enclosing cycle in a witness rendition. Then a decomposition
along this cycle bounds every grid whose branches all reach the inside.
The interior vertices of a non-vortex cell avoid $\Omega$ and have
at most three neighbours, so the four-neighbour condition makes every such cell drawable
on its corners. Denote the auxiliary cycle through the society vertices by $C_\Omega$.
The rendition has a vortex, since otherwise adding $C_\Omega$ and its hub
outside the disk would draw $F_0$ in the plane, although $F_0$ is
nonplanar. Draw $C_\Omega$ and its hub outside the original disk, and
retain the vortex boundary vertices in the plane exterior.

In this plane exterior allow a digon of distinct edge copies as a cycle. Choose a simple cycle $C$ whose closed disk
$D$ is inclusion-minimal among those enclosing the old open vortex
inside $C_\Omega$. The auxiliary cycle itself is a candidate.
A path in $D$ using plane edges outside $E(C)$ between distinct $C$-vertices
would contain a crosscut between consecutive visits to $C$. Its
two subdisks have cycle boundaries, possibly digons. The connected
open vortex misses the crosscut, so one smaller disk still encloses it.

Take $W$ to be the vertices of $J$ in $D$ and $E_H$ the original
edges there except the chosen copies of $C$. No society vertex
lies strictly inside $D$, and all edges at interior vertices are
included. Let $H$ be the graph on $W$ with edge set $E_H$.
A fresh hub fits inside the cleared disk. The cycle $C$ has at least four
vertices. Otherwise $W-V(C)$ avoids $\Omega$ and has all its neighbours on
$C$, so the four-neighbour condition forces $W\subseteq V(C)$, while $W$
contains the at least four boundary vertices of the old vortex. The
absorbed plane edges have an empty cut for every interval partition of
$C$ by minimality, so Lemma~\ref{lem:annular-cut-addition} with the old
vortex and Lemma~\ref{lem:r9s-depth-separators} give depth at most $d$
on $C$. Now consider a permitted pair in a residual graph.
Each component of $H$ missing $C$ avoids $\Omega$ and
contains every incident original edge, contrary to the four-neighbour condition in $J$. Thus $H\cup C$
connects $W$.

Suppose a grid model has a root in $W$ in each branch. Keep the
model and $W$ and discard unused exterior vertices. Within each branch
contract its vertices outside $W$ toward $W$ along a forest, keeping
distinct vertices of $W$ separate. Only vertices of $C$ have exterior
neighbours, so all such contractions take place in the plane exterior
of the certificate and preserve the model. The remaining exterior vertices lie on the retained cycle $C$.
Two crossing chords on $C$, together with the inner hub and the four
arcs of $C$ between their ends, would form a $K_5$ minor in the planar
exterior. So after ignoring loops and duplicate edges the chords do not
cross. Then $C$ with its chords has a tree decomposition with bags of
order at most three, by induction on the length of $C$: split along a
chord, or along the two neighbours of a vertex when there is no chord,
and join the two decompositions at bags containing the split pair.

Apply Lemma~\ref{lem:ordered-cuts} to the vortex, indexing its path
bags by the vertices of $C$ in cyclic order. For an index $i$, denote
its boundary vertex by $c_i$ and its path bag by $B_i$. Retain the
boundary vertices and every vertex in a consecutive bag intersection.
Let $D_i$ be the retained vertices in $B_i$, and let $P_i$ be its
other vertices. Replace each boundary vertex $c_i$ in the exterior
bags by $D_i$. Occurrences are intervals and
each vortex edge between retained vertices lies at one index, so
Lemma~\ref{lem:r6g-fibre-expansion} covers the retained graph.

For each omitted set $P_i$, let $T_i$ be its neighbourhood in the
original graph $J$. The set avoids $\Omega$, and
$T_i\subseteq D_i$, because the inside vertices retain all their
original incident edges and the ordered cuts put every neighbour
of an omitted set in its retained bag. By hypothesis $J[P_i\cup T_i]+K_{T_i}$
has bags of order at most $b$. One contains the clique $T_i$.
Join it to an expanded exterior bag containing $D_i$. This covers
every edge at $P_i$ and maintains connected occurrences.
All new and expanded bags have order below $p$.
The grid bag bound above rules out a $W$-rooted $p$-grid.
\end{proof}
\subsection{A grid from marked rows}

A prospective vortex cannot meet too many perimeters of a large
planar grid. We prove this by turning one marked vertex per row
into the branches of a smaller square grid.

\paragraph{Nested intervals on a grid side.}\phantomsection\label{par:nested-grid-spans}
On one side of a rectangular grid specify $k$ distinct pairs of vertices.
Suppose their intervals are disjoint, touch at an end, or are nested.
In $k$ spare layers draw one span between the columns of each pair,
placing longer intervals on higher layers and breaking ties by input
order. Extend each endpoint column from the side to its highest span.
A column strictly inside another interval stops below its span, since
every pair ending there lies in that interval. Thus each span meets
only its own two column segments. Contracting the segments realizes
the specified edges. For a matching the legs and spans are disjoint
paths. Disjoint column ranges can reuse the layers.

\begin{lemma}[Marked rows of a rectangle]
\label{lem:guard-strip}
Let $p$ be a positive integer. Suppose $p^2$ distinct rows of a grid each contain a mark in a common
interval of columns, with $p$ further columns available on either side.
The grid contains a $p\times p$ minor model with the mark of a
different row in each branch.
\end{lemma}
\begin{proof}
Use the part of each marked row spanning the common interval as a branch.
In the order of the rows, divide the branches into $p$ groups of $p$.
Join successive branches of one group by a vertical segment. Join each group to the next in reverse order.
These $p$ nested pairs use $p$ spare columns by the
\hyperref[par:nested-grid-spans]{grid-side construction}.
Alternate sides at successive group boundaries to keep all links
disjoint. Number alternate groups backwards to obtain the square grid. This is the routing of
Demaine, Fomin, Hajiaghayi and Thilikos~\cite[Lemma~3.1]{DFHT04}.
\end{proof}

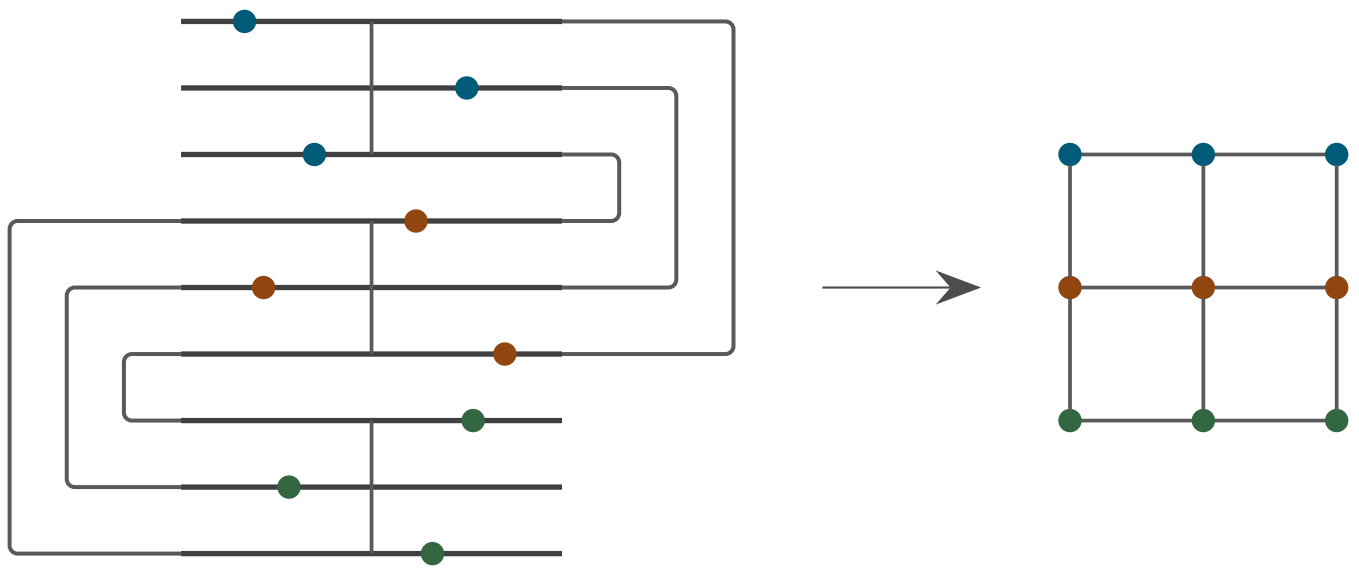
\begin{figure}[htbp]
\centering
\begin{tikzpicture}[x=8.4mm,y=4.4mm,
  branch/.style={line width=1pt,black!75},
  link/.style={line width=.7pt,black!65},
  lane/.style={line width=.75pt,black!65,rounded corners=1.5pt}]
\definecolor{markA}{RGB}{0,91,120}
\definecolor{markB}{RGB}{145,70,15}
\definecolor{markC}{RGB}{51,103,66}
\foreach \y in {0,...,8} {\draw[branch] (0,\y)--(3,\y);}
\foreach \y in {0,3,6} {\draw[link] (1.5,\y)--(1.5,{\y+2});}
\foreach \i in {0,1,2} {
  \draw[lane] (3,{8-\i})--({4.35-.45*\i},{8-\i})
    --({4.35-.45*\i},{3+\i})--(3,{3+\i});
  \draw[lane] (0,{5-\i})--({-1.35+.45*\i},{5-\i})
    --({-1.35+.45*\i},{\i})--(0,{\i});}
\foreach \x/\y/\shade in
 {0.5/8/markA,2.25/7/markA,1.05/6/markA,
  1.85/5/markB,0.65/4/markB,2.55/3/markB,
  2.3/2/markC,0.85/1/markC,1.98/0/markC}
  {\fill[\shade] (\x,\y) circle (2.2pt);}
\draw[-{Stealth[length=3mm]},black!70] (5.05,4)--(6.3,4);
\foreach \y/\shade in {6/markA,4/markB,2/markC} {
  \draw[link] (7,\y)--(9.1,\y);
  \foreach \x in {7,8.05,9.1} {\fill[\shade] (\x,\y) circle (2.2pt);}}
\foreach \x in {7,8.05,9.1} {\draw[link] (\x,2.16)--(\x,3.84);
                              \draw[link] (\x,4.16)--(\x,5.84);}
\end{tikzpicture}
\caption{The nine marked horizontal segments give the nine branches of
a $3\times3$ grid. Neighbouring groups use opposite sides for their
three nested links.}
\label{fig:marked-rows}
\end{figure}
\subsection{A grid perimeter and a safe centre}\label{sec:centre-query}

We search for a planar square separated from the unexposed connected set.
Its surrounding cycles let us delete a centre vertex while preserving
every permitted pair.

Let $U$ be the connected nonempty unexposed set maintained by
Lemma~\ref{par:suffix-quotient}. Let $Q$ be the simple graph obtained
from $F$ by contracting $U$, and let $y$ be the vertex representing
that set. Define the grid order by $h=8p^2+2p+5$; this choice
reserves $p$ outer layers, $4p^2$ candidate perimeters, and a central
square of side three. Seek an $h$-square grid model in $Q$.
\emph{Read a cycle in the original graph} by choosing a joining edge for each
consecutive pair of branches around a grid square and a simple path
inside each branch between its two ends, possibly a single vertex.
These paths and joins form a simple cycle.
Let $L$ be such a perimeter of the whole model and $B$ the component
of $Q-V(L)$ containing the centre branch. Require $Q[B\cup V(L)]$
planar and free of $y$. Report any centre-branch vertex $x$.
This is a fixed monadic second-order (MSO$_2$) query, with vertex, edge,
and set variables as in \cite[Section~2.6]{Meta16}. It selects disjoint
connected branch sets and the perimeter paths and joins, and excludes
the two Kuratowski minors
from the induced graph on $B\cup V(L)$. Its connected sets have grid
joins or belong to the connected component $B$, so omitted isolates
play no role. All strictly inner
branches lie in $B$, which lifts with its edges to $F$ since it
has no neighbour at $y$. Use any surviving copy of each adjacency
within this induced graph.

\paragraph{Reading square perimeters.}\phantomsection\label{par:r6-square-rims}
Read each concentric square down to side three in the same way. They
use disjoint branches. On an intermediate cycle, join its north and
south midpoints through the preceding grid perimeter, and its east
and west midpoints through the inner grid. End these links at their
first visits to the cycle in their four distinct branches. Alternating
ends force the links to opposite sides in every plane drawing.
For a strictly inner preceding perimeter, an outward grid route from
it reaches $L$ without using the intermediate cycle. Stop at its first
visit to $L$ to stay in this induced graph. Thus $L$ and the centre lie on
opposite sides of every such intermediate cycle.

\begin{lemma}[Deleting a grid centre]\label{lem:r5c-clearing}
If $F$ is nonplanar, deleting a reported $x$ preserves nonplanarity
and exactly the permitted pairs with their original identifiers.
\end{lemma}
\begin{proof}
Consider a cycle and a component off it whose union induces a planar
subgraph. In a drawing of this subgraph let a cycle inside the component
bound a disk away from the boundary. Deleting any vertices in its
open disk preserves planarity of the full graph in both directions.
Each component left by removing the separating cycle from the chosen
component has a neighbour on that cycle. Thus the vertices outside the
open disk form a connected set touching every attachment. In a drawing after
deletion, discard the surviving vertices from that open disk and
contract the connected part to a star on the attachments. Between a small hub circle and the
boundary cycle the disjoint spokes reach the attachments in cyclic order.
Thicken the star to a disk with its attachments in that boundary order. In the
local drawing the connected component and its incident edges
lie on one side of the boundary cycle. Insert just these in the disk,
keeping every edge with both ends on the boundary in the star drawing.
A single attachment takes a free sector, and none a free disk.

Take the $4p^2$ concentric perimeters with indices $p+1$ through
$p+4p^2$, counting $L$ as $0$. The side-three cycle has the next index.
For any such perimeter $K$, its centre component $A$ in $F-V(K)$
is separated from $L$ in this planar subgraph. The observation applied at $L$
shows that $F-A$, and hence $F-x$, is nonplanar.

For a permitted pair in either graph let $W$ denote the vertex set
of its inside graph $H$. Some such $K$
misses $W$. Otherwise mark one visited vertex of each perimeter.
At least $p^2$ marks lie on the same side of their squares, assigning
corners to either side. Rotate this to the north side. The marks
occupy distinct rows above the centre, in columns $p+2,\ldots,h-p-1$.
Within columns $2,\ldots,h-1$ there are $p$ spare columns at each
end. Lemma~\ref{lem:guard-strip} gives a $W$-rooted $p$-grid in
these rows and their intervening rows, wholly in $B$ and clear of $x$.
This contradicts Lemma~\ref{lem:r5c-annotation} in either graph.

For this clean $K$, connected $W$ cannot lie in $A$ because its planar
exterior would contain $F-A$, also when $x$ was already deleted.
It therefore misses $A\cup V(K)$, which contains $x$ and every neighbour of $x$ because
$A$ is a component off $K$. Intactness,
edge permissions and depth agree. In either exterior the induced graph on
$A\cup V(K)$ is intact apart from the possible deletion of $x$.
Its side-three cycle separates $x$ from $K$. The same observation
reinstalls $x$, preserving exterior planarity and the selected copies.
\end{proof}
\subsection{Why high treewidth supplies a square}\label{sec:collar-wall}

High treewidth gives a large grid. We choose one of three disjoint
regions that misses both the unknown inside and the suffix marker,
making it a valid candidate for the preceding search.

Suppose $F$ has a permitted pair with inside vertices $W$.
Its image $W'$ in $Q$ is connected. Delete loops and retain one copy
of each edge in $F/W$. The resulting simple graph is planar
because it is obtained from the planar exterior by contracting its inner
hub and boundary cycle. Further contraction of the image of $U$ gives a plane drawing
of $Q/W'$, with $W'$ at $w$. A $W'$-rooted grid in $Q$ would lift to
a $W$-rooted grid in $F$. Indeed the branch containing $y$, if used,
expands through the connected $U$, and $U$ meets $W$ when $y\in W'$.
Lemma~\ref{lem:r5c-annotation} therefore excludes order $p$.

Define $l=h+2$; the extra two rows and columns provide one outer
layer around the square sought by the query.
Above $b_{\rm pl}((2pl)^2)$, Section~\ref{sec:r5n-numerical}
forces a square grid of side $2pl$ in $Q$. In each of three quadrants,
partition the grid into a $p$-by-$p$ array of $l$-squares. If every square
in an array met $W'$, its \hyperref[par:grid-blocks]{block unions} would give a $W'$-rooted $p$-grid. Choose one square missing $W'$ in each
of the three arrays.

In the plane $Q/W'$ each chosen square retains its branches. Read the
cycle in the original graph $L$ of its middle $h$-square. Its inner grid and its
outer frame lie on opposite sides by Section~\ref{par:r6-square-rims}.
The grid outside each chosen square connects the other two to its frame
without meeting $L$. Its image still does so after contracting $W'$, since
$W'$ misses the whole square. Hence the three closed inner disks are
disjoint. One misses both $w$ and the image of $y$.
The inner grid of this disk belongs to one component off $L$. It lifts
unchanged to a component $B$ of $Q-V(L)$ because its disk misses $w$.
The induced graph on $B\cup V(L)$ is planar and misses $y$. The middle
$h$-square is already a model in $Q$ with cycle in the original graph $L$.

Thus on every negative outcome the quotient width is bounded by the stated forcing
bound. The original permitted pair of Lemma~\ref{lem:r5s-cycle}
continues to exist by Lemma~\ref{lem:r5c-clearing}.
\begin{proof}[Proof of Theorem~\ref{thm:r5c-dynamic}]
\label{par:read-certificate}
The iterative decompression has preserved a pair on original identifiers, so the final
query need only read vertex and edge sets. On the residual bags mark
vertices with all original neighbours intact, and keep each surviving
labelled edge copy. Add a fresh hub $z$ adjacent to every original
vertex and insert $z$ into every residual bag, which raises each bag
order by one. Pass the result to \textsc{BagQuery}
(Section~\ref{sec:bag-programs}).

Select intact original vertices $W$ and sets of copies $E_C,E_H$.
Require every $E_C$ edge to have two distinct ends, and $E_C$ to be
connected of degree two at each of at least four endpoints, using only
original or auxiliary boundary copies. Check the
vertex and edge containments in the theorem. Every nontrivial interval
of $C$ has exactly two $E_C$ edges to its complement, and conversely.
Require for every such interval a cut of at most $d$ vertices to its
complement in $(W,E_H)$. This tests precisely the depth by
Lemma~\ref{lem:r9s-depth-separators}.

To test the exterior exclude the two Kuratowski minors on surviving
vertices outside $W-V(C)$ together with $z$, using the edge set of all
surviving copies outside $E_H$ together with the fresh-hub spokes
incident to $V(C)$.
These are fixed MSO$_2$ tests. Read the three sets by
\textsc{BagQuery} (Section~\ref{sec:bag-programs}). Follow the chosen copies to order the
cycle. Lemma~\ref{lem:r5c-clearing} certifies this same pair on $F_0$.
The iterative decompression takes the claimed time by Lemma~\ref{par:suffix-quotient}
and the width bound after a negative outcome of Section~\ref{sec:collar-wall}. The final read
is linear in the residual bag representation.
\end{proof}

\section{Constructing a surface around a wall}
\label{sec:r5g-global}

Consider a family of disjoint paths whose ends lie on specified intervals
of a disk boundary. To specify its end order, label the paths and write
$A$ for the list of labels on one
interval; write $A^R$ for the reversed list. Repeated occurrences of a
label denote the two ends of the same path. A planar family has the
cyclic order $AA^R$, whereas a crosscap has the order $AA$. A handle
uses two families, denoted by the lists $A$ and $B$, in the order
$ABA^RB^R$. A rectangular band joins two intervals; a crosscap
attachment uses one such band, and a handle attachment uses two.
The thickness is the number of paths in each family.
A word of handles and crosscaps records a sequence of these
attachments; its length is the number of attachments.

The construction maintains one disk containing every edge that has
not yet been assigned to the surface rendition. A handle or crosscap
can be drawn using a bounded number of deletions and leaves one smaller
disk. We save complete paths in each newly drawn band. These paths
serve two purposes: they record the added genus, and they keep that
record connected to the original wall throughout the construction.
If neither kind of band is present, the remaining disk can be filled
with boundedly many vortices of bounded depth.

We first fix the terminology for the cycles surrounding a vortex.
A cycle is \emph{grounded} if it uses edges in at least two cells and
uses no edge of a vortex cell. Its \emph{trace} replaces each maximal
passage through a cell by an arc along the cell boundary. In a cell
with three attachment vertices, the arc avoids the third attachment;
in a cell with two attachment vertices, fix one of the two arcs.
Perturb these arcs off the open cells so that distinct arcs meet only
at common ends. A \emph{nest}
is a sequence of disjoint grounded cycles whose traces bound nested disks
around the distinguished cell~\cite[Definitions~22--23]{TW24}.
This is also the curve of \cite[Definition~2.14]{KTW};
\cite[p.~38, footnote~27]{GSW} explains the convention and terminology.

There is one further geometric convention that the algorithm uses throughout.
In each current cylinder, write $\Omega$ for its society order and
let $s$ be the number of cycles in its nest. Number these cycles
from inside out and denote them by $C_1,\ldots,C_s$. Each cycle
has an auxiliary closed curve through all boundary nodes visited by
the cycle. We call it the chosen curve of the cycle; its construction
below distinguishes it from the standard trace used in the cited papers.
For an index $i$ in this list, let $I_i$ be the edge graph formed by the cells on the disk side of the
chosen curve of $C_i$, and let $O_i$ be the edge graph on the other side.
Give the nodes of the chosen curve to both graphs. We also write $I(C_i)$ and
$O(C_i)$ for these graphs. The closed inner graph is $I_i\cup C_i$;
the union includes the original edges of the cycle, with their edge
identifiers. A radial path runs from a society vertex to $I_1$ and has
no internal society vertex. It is orthogonal to the cycles if its
intersection with each cycle is a nonempty connected subpath.
A linkage agrees with selected radial paths outside
$C_i$ if their unions meet $O_i$ in exactly the same vertices and
edges. This is the agreement of vertices and edges required in
\cite[Definitions~2.16--2.17]{KTW}, used directly with the explicitly
chosen curve above. The distinction between an
entire radial prefix and a single boundary contact matters when two
successive constructions are composed. Section~\ref{sec:surface-hooks}
proves the separation and extension properties of this convention.

\begin{lemma}[Construction of a surface rendition]\label{lem:r5g-local}
For a fixed nonplanar simple graph $H$, compute positive integers $\sigma$
and $Q$ with
\[
  \sigma\ge10,\qquad Q\ge3\sigma+5.
\]
The first bound leaves enough cycles for the local constructions, and
the second reserves more wall rows than the final exceptional sets
can occupy; the choices in the proof satisfy both conditions.
Given an $H$-minor-free graph $G$ and a labelled height-$Q$ wall $W$,
construct in $O_H((\|G\|+2)^{1+o(1)})$ time an apex set $A$ and a
surface rendition of $G-A$. Its breadth, depth, Euler genus, and
$|A|$ are each at most $\sigma$. Its closed vortex disks are pairwise
disjoint and its surface excludes $H$. More than $3\sigma+3$ full
rows of the supplied wall meet nodes of retained non-vortex cells.
All bounds are computable.
\end{lemma}
\begin{proof}
The invariant is that all previously saved paths lie outside the
current disk and can still be read on the original wall. We search
for a new band only inside that disk. Drawing the band saves its
middle paths and leaves a fresh interval of radial paths for the
next stage. Consequently, all successful stages give disjoint
attachments on one common wall, rather than unrelated witnesses in
successive graphs.

\emph{Sizes.} Write $p$ for the number of vertices of $H$ and $h$ for
$\binom p2$. Thus $h$ bounds the number of edges in the simple target
graph. Take the grid order $M$ from Lemma~\ref{lem:surface-constants};
at this order, the saved paths and the outer nest contain $H$ whenever
their surface admits $H$. Take the drawing constant $D$ from
Lemma~\ref{lem:band-step}; it bounds both the path supply per retained
path and the number of deletions in one drawing step.
For a proposed thickness $r$, write $B_p(r)$ for the computed number
of disjoint crossing pairs that forces a clique minor or a band of
that thickness, as specified in Lemma~\ref{lem:crossing-budget}.
For a crossing-pair bound $B$, write $T(p,B)$ for the cylinder size
sufficient for the filling operation of Lemma~\ref{lem:classify-disk}.
For each stage index $j$ from zero through $h$, let $s_j$ be the
number of cycles and radial paths reserved for its disk. Choose
$s_h=\max\{M,10\}$, so that the last possible disk has both the grid
order required for the minor argument and the minimum size required
for drawing a band. Define the earlier sizes backwards. At a stage
$j$ before $h$, let $n$ be the next disk size, $r$ the tested band
thickness, $B$ the crossing-pair threshold, and $T$ the size needed
to fill the disk. Set
\[
 n=s_{j+1},\qquad r=Dn,\qquad B=B_p(r),\qquad T=T(p,B),\qquad
 s_j=T+4p^2+(10D+1)n+20 .
\]
The first equality assigns the next disk size. The second reserves
the paths needed by the drawing lemma. The third uses the threshold
from Lemma~\ref{lem:crossing-budget}, and the fourth uses the disk
size from Lemma~\ref{lem:classify-disk}. The last equality reserves
the $T$ cycles for filling, the extra cycles for the crossing-pair
argument, and the cycles and radial paths needed to draw a band and
continue inside it. Choose
$\sigma=s_0+M+h(D+3)+10$, which combines the initial disk size, the
saved grid order, and the cumulative deletion and genus allowances.
Use
Lemma~\ref{lem:wall-state} at $(p,\sigma)$, taking $Q$ at least
its height and $3\sigma+5$. Order $s_0$ wall radial paths from a chosen
start. Reserve the extra outer cycles for the minor argument.

\begin{procedure}{Local surface construction: $\textsc{Surface}(G,W)$}
\label{alg:surface-internal}\label{par:surface-state}
\textbf{Input:} the graph and labelled wall of Lemma~\ref{lem:r5g-local}.
Use the stage parameters defined above.
\begin{enumerate}[label=\arabic*.,leftmargin=1.8em,itemsep=2pt]
\item Apply Lemma~\ref{lem:wall-state}. Retain the apex deletions and
      vortex-free exterior of its working disk.
\item At stage $j$, use the first $T$ available radial paths and set
      $c=T+8r+8$, placing the restriction beyond the cycles needed to move
      the tested ends. In the graph restricted at $C_c$ as in
      Section~\ref{par:surface-crop}, test the crosscap pairing on the
      first $2r$ paths and the handle pairing on the first $4r$ paths.
\item If neither pairing exists, apply \textsc{Fill} using the first
      $T$ paths and $T$ cycles. Paste the returned rendition into the
      surface and return.
\item Otherwise use the next disk size $n$ specified in the stage
      schedule and apply Lemma~\ref{lem:band-step} to draw the
      returned handle or crosscap. Use the next $n$ available
      paths in the unused boundary interval for the new disk.
      Preserve $M$ complete middle paths from each family, and continue
      at stage $j+1$ in the remaining disk.
\end{enumerate}
\end{procedure}

\emph{A negative outcome permits the fill.}
If the chosen $T$ radial paths supported $B$ disjoint crossing pairs by
$C_T$, the next $4p^2+1$ cycles and Lemma~\ref{lem:crossing-budget}
would give a thickness-$r$ handle or crosscap by $C_{T+1}$, since $K_p$ contains $H$.
Read the ends starting at the first test radial path.
Let $k$ be the number of paths in the returned attachment. Then
$k\le2r$, because a thickness-$r$ crosscap has one family and a
thickness-$r$ handle has two. Also $T\ge8r$, because the filling
threshold is at least $B$ and the definition of $B_p(r)$ exceeds
this linear bound. Move the matching
to the first $2k$ of them by the endpoint rotation in
Section~\ref{par:rotate-ends}, using $C_{T+1}$ as its first cycle.
The $(4k+2)$nd cycle of this nest is $C_{T+4k+2}$.
Because $k\le2r$, this index is at most $T+8r+2$, which is at most
$c-2$, so the moved paths agree with their radial paths on $O_{c-2}$
and lie in the graph restricted at $C_c$ by
Section~\ref{par:surface-crop}.
They would have given a positive outcome.
Thus Lemma~\ref{lem:classify-disk} applies in step~3.

\emph{A successful query preserves a handle or crosscap on the original wall.}
Call a family supported at a cycle if it lies in the closed inner graph
and the complete radial prefixes through first contact with that cycle in the original graph, and contains those prefixes. A family of $\Omega$-paths agreeing with
its radial paths on $O_i$ has this support at each later cycle $C_k$.
Indeed the prefix through first contact lies in $O_i$ by
Lemma~\ref{lem:ring-contacts}; from first contact through the last
node of the chosen curve the radial path stays on the original cycle, then stays on its
disk side. The same reasoning shows that support at one cycle
implies support at every later cycle.

At each stage earlier handles and crosscaps have disjoint width-$M$ paths on
the original wall society. Fixed legs extend any family on the
remaining radial paths supported at $C_{s_j-1}$ back to the wall, disjointly
from those earlier attachments. Together old and extended paths agree with
their selected original radial paths on the original $O_{s_0}$. Their ends
are consecutive blocks for the attachments followed by the remaining radial paths, when unused
ends are skipped. Initially the legs are empty: the original
closed inside of $C_{s_0-1}$ misses $O_{s_0}$.

On a positive outcome the restriction leaves $Dn$ cycles for the drawing. Its
one opening takes every outstanding edge. Around it
Lemma~\ref{lem:band-step} returns $3n$ cycles, $n$ chosen gap radial
paths, and $n$ complete middle paths per family. There are enough
middle paths to save the desired grid, since $n\ge M$ by the terminal
choice of $s_h$ and the backwards increasing stage sizes.
A future family supported at its $(n-1)$st cycle has the
required support at its $3n$th cycle. The returned legs extend it
jointly past the saved middle paths. Let $g$ be the cycle index returned
by the drawing lemma. In the parent the extensions agree with their
radial paths on $O_{g+3n+3}$ and the middle paths already do so on
$O_c$. Then
\[
  g+3n+3\le c+Dn<s_j-1.
\]
The first inequality is the enclosure guarantee of
Lemma~\ref{lem:band-step}. For the second, substitute the restriction
index and the definitions of $r$ and $s_j$: the available slack is
$4p^2+(D+1)n+11$, which is positive. Thus the combined family has
parent support at $C_{s_j-1}$. The old fixed legs therefore extend it, including
the saved paths of this attachment. Its ends used the test interval; the $n$
new remaining radial paths used the following interval. Choose the orientation
of its disk to retain that linear order. This proves the assertion
for the next stage.

\emph{Stop before the surface admits $H$.}
If a positive outcome first made such a surface, take just the saved paths, now
forming a word on the original wall in their order of installation.
They agree with the original radial paths on $O_{s_0}$. The extra $M+2$ cycles
supply the grid in Lemma~\ref{lem:surface-constants} by
Lemma~\ref{lem:matching-grid}, so $H$ would be a minor of $G$.
Every length-$h$ word admits $H$, hence a negative outcome must occur earlier.
The cumulative Euler genus is at most $2h$, deletions at most
$h+hD+s_0$, and the fill has breadth and depth at most $s_0$.
All are bounded by $\sigma$. Every opening has at least four boundary nodes by
Lemma~\ref{lem:wall-state} and Lemma~\ref{lem:band-step}, since
$\sigma\ge10$ and $n\ge10$. To paste a disk or a band into an
opening, add a rim cycle of chords through its opening nodes on both
sides so that each side bounds a simple face, and identify matching
arcs of those two faces while keeping the rim edges in the map. Only the final fill
creates permanent vortices and it gives disjoint closed disks.
The untouched exterior meets the promised wall rows. Fewer than $h+1$
stages on graphs of size $O_H(\|G\|+2)$ give the claimed time.
\end{proof}
\subsection{Fill the remaining disk}\label{par:negative-disk}

The fill returns a disk on exactly the old boundary, with all surviving
edges assigned. It asks whether a large crooked transaction exists.
A negative answer permits one cylinder. A positive answer supplies
the paths along which to cut the disk into two smaller cylinders.

\begin{lemma}[Fill a disk with few disjoint crossing pairs]\label{lem:classify-disk}
Let $p$ and $B$ be integers, with $p$ at least five and $B$ at least
two. Compute a disk size $T$, depending only on $p$ and $B$, such that
$T\ge\max\{p,B,10\}$. This lower bound supplies the minimum sizes
required by the clique exclusion, the crossing-pair argument, and
the drawing lemmas; the proof chooses one common value.
Supply a $K_p$-minor-free society $(G,\Omega)$ in a cylinder with $T$ cycles and
$T$ disjoint orthogonal radial paths. Suppose no transaction following selected radial paths outside cycle $T$
contains $B$ crossing pairs with no repeated path. Let $s$ be the
represented size of this input. In $O_{p,B}(s^{1+o(1)})$ time,
return at most $T$ vertices outside the society boundary and a disk rendition
of the remaining graph on the original boundary. Its breadth and depth are at most $T$, and its closed vortex disks are
pairwise disjoint.
\end{lemma}
\begin{proof}
The recursion has two kinds of progress. A call either returns one
cylinder, or splits into two smaller disks and leaves a witness
outside each possible continuing child. That witness is a cross or
a connected set with disjoint paths to the opposite boundary
interval. Repeated crosses immediately violate the assumed
crossing-pair bound. Repeated connected sets also do so, after one
simultaneous rerouting argument. This bounds the depth of the
recursion tree and hence its number of terminal vortices.

\emph{What a call needs.}
Let $k$ be the integer $2B-1$; this is the number of tails in a fan.
Lemma~\ref{lem:disk-split} gives one integer $m$ serving as both the
minimum child size and the shrink factor. Set $t_0=m^{k+B-1}$ and choose $T=2t_0$. The value $t_0$ reserves one
factor of $m$ for every possible level and two factors at the deepest
positive query, and the factor two covers the terminal depth bound
below. The branch argument below proves that this reserve is
sufficient. At the root, use the inner $t_0$ cycles and the first $t_0$
radial paths, and divide these radial paths equally between consecutive
red and blue boundary intervals. They satisfy the crossing-pair
exclusion outside cycle $t_0$, because $O_T$ is contained in $O_{t_0}$.
Each call reads its own number $t$ of cycles and radial paths, starting
with $t=t_0$. A split divides this number by the same factor $m$.

\begin{procedure}{Disk decomposition: $\textsc{Fill}(G,\Omega)$}
\label{alg:fill}
\textbf{Input:} a cylindrical rendition with $t$ cycles, $t$ radial
paths in two ordered boundary intervals, and the crossing-pair exclusion
of Lemma~\ref{lem:classify-disk}.
\begin{enumerate}[label=\arabic*.,leftmargin=1.8em,itemsep=2pt]
\item Set $x=t/m$, defining the size of each child, and set
      $u=t/32$, defining the order of the transaction query.
      In each boundary interval skip $x$
      radial paths and choose the next $u$.
\item Apply Lemma~\ref{lem:root-crooked} to search for a crooked
      $u$-transaction on the selected paths.
\item If no such transaction exists, return
      $\textsc{Cylinder}(G,\Omega,2u-2)$.
\item Otherwise apply Lemma~\ref{lem:disk-split} to the returned
      transaction. Recurse in both child disks, paste their renditions,
      and return the union of the vertex deletions.
\end{enumerate}
\end{procedure}

The query in the restricted graph returns the paths required for a
split, or certifies that $(G,\Omega)$ has no crooked $u$-transaction. In
the latter case, trimming internal visits to $\Omega$ as in the proof of
Lemma~\ref{lem:r5s-selector}, using Lemma~\ref{lem:two-vertex-crop},
excludes crooked transactions of order $2u-2$, even one whose paths may have internal vertices in $\Omega$.
This is the exclusion required by \textsc{Cylinder} at order $2u-2$,
which is at least four since $u$ is at least four. Both children inherit
the crossing-pair exclusion: agreement outside their last cycle supplies
the complete prefixes by Section~\ref{sec:surface-hooks}. The radial paths keep
their cyclic order and the paths lift together by Lemma~\ref{lem:disk-split}.

\emph{Bound a branch.}
Consider a route of completed splits leading to the next query.
At each split use the witness for the child on this route.
The opposite crosses lift jointly to the root: each misses its continuing
child and its continuations by Lemma~\ref{lem:disk-split}. They cannot
number $B$, by the exclusion on the original red and blue boundary intervals.

For the other witness in Lemma~\ref{lem:disk-split}, contraction of
the connected set turns its attached disjoint tails into a fan. We
use ``fan'' for this witness, retaining the connected set and its
attachment edges in the original graph. Suppose $k$ splits give
fans. Lift their planar paths, connected sets and tails
to the root through the intervening children. The sets are disjoint,
every planar path misses them all, and a fan's tails can meet the planar paths only from
later fans, since
earlier planar paths and sets avoid the continuing child and its extensions.

For each fan keep its tail starts fixed and minimize the number of
edges outside the later planar paths in its $k$ disjoint tails, using their old union with
all later planar paths. Allow the old red targets and the red ends of those
planar paths as targets, so the old family remains feasible. If a touched
planar path's red end is unused, follow it from there to the first tail and
replace that tail's red suffix. This misses every other tail. The
removed suffix has an edge outside the planar paths, since the disjoint planar paths alone cannot
reach its different red end. This contradicts minimality. Distinct
planar paths have distinct red ends, so at most $k$ later planar paths meet one fan's
tails, and at most $k^2$ meet any tails. A planar path can meet an attachment
edge only at its tail start: the other end is in a source set, which
every planar path avoids. These contacts are already counted.

Index the fans by $i$ in their order along this route. At each fan read both boundary intervals from the discarded gap towards the continuing
gap. Its planar paths have the same ranks on both boundary intervals. Put a break
between the two middle ends of these paths on each boundary interval, off all vertices.
Label a vertex by the first fan putting it on the discarded side, or by
$\infty$ if none does. Fan $i$'s blue source has label $i$. Its red
targets have larger labels because they lie on the continuing side.
This includes replacements on later planar paths, which lift through the continuing gap.
Starting with $\infty$ unselected, visit the fans backwards and select
$i$ if at least $B$ of its targets have unselected labels.
An unselected source has at most $B-1$ unselected targets and hence at
least $k-(B-1)=B$ selected targets, by substituting the chosen value
of $k$ and cancelling the two copies of $B-1$. Among the $k$ sources,
at least $B$ have the same status: otherwise each status would occur
at most $B-1$ times. Each of these sources has $B$ tails to targets
of the other status.

A cut of size below $B$ misses one of these disjoint connected source
sets and one of its $B$ disjoint tails. In their union with the
attachment edges, Menger's theorem gives $B$ disjoint paths from the
chosen blue society vertices to red targets of the opposite status.
Before rerouting, the full union of the lifted witnesses agrees with
its radial paths on $O_{t_0-1}$ by Lemma~\ref{lem:disk-split}. Every
new path lies in that union, so it agrees with its own two radial
paths on $O_{t_0}$ by Lemma~\ref{lem:ring-contacts}. Each path's ends lie on different sides
of the breaks of the smaller label. Its blue source lies outside that
fan's entire interval containing the blue ends of its planar paths. For an earlier fan or its own fan, the
source lies in a gap. Every later fan lies in the continuing gap
of the source's split, opposite the source. Every planar path on the blue
source's half strictly separates the two ends, even if the red target
is an end of a planar path.
If this fan supplies $x$ planar paths, at most $k^2$ of them meet any of the
rerouted tails. The number of available planar paths on the blue source's
half is therefore at least
\[
  x/2-k^2\ge B.
\]
This inequality uses the minimum child size from
Lemma~\ref{lem:disk-split}: $x$ is at least $m$, and $m$ is at least
twice the sum of $k^2$ and $B$.
Choose a different one for each path to obtain the forbidden transaction.

\emph{Finish the recursion.}
A positive outcome itself supplies one more red--blue cross: without a crossing
the boundary orders reverse, making the extreme mates consecutive.
Its two paths keep their own prefixes through the last cycle by Lemma~\ref{lem:ring-contacts}
and lift beside every preceding opposite cross by Lemma~\ref{lem:disk-split}. Thus a positive outcome
has at most $B-2$ preceding opposite crosses and $k-1$ preceding fans.
At its depth of at most $k+B-3$ the size is still at least $m^2$.
Every split therefore gives an even child size $x$ with $x\ge m$:
the current size is at least $m^2$, division by $m$ gives the bound,
and every resulting size is a positive power of the multiple $m$
of $32$. Even at size $m$, the next query has
\[
  u=m/32\ge4.
\]
The equality is the query-size rule, and the inequality uses the
lower bound of $128$ on $m$ in Lemma~\ref{lem:disk-split}.
A terminal call deletes nothing. By induction each child deletes at
most $x$ vertices. The split deletes at most $m\le x$ more, using
the child-size bound just established. Thus the total deletion count
is at most $3x\le t$, because the current size is $mx$ and $m$ is
at least three. At the root this is at most $t_0\le T$. The terminal
depth is at most
\[
  18(2u-2)+4=36u-32\le 36(t_0/32)-32<2t_0=T.
\]
Lemma~\ref{lem:promised-cylinder} at order $2u-2$ gives the first
expression. The inequalities follow from $u=t/32\le t_0/32$.

\phantomsection\label{par:separate-terminal-disks}The branch bound
gives at most $2^{k+B-2}\le 2^{k+B-1}\le T$ leaves, because a binary
tree of height at most $k+B-2$ has at most $2^{k+B-2}$ leaves,
whereas $T=2m^{k+B-1}$ and $m$ is at least two. Each terminal cylinder has
at most one vortex. Any two terminals lie in disjoint closed child
disks at the first split separating them. Pasting therefore preserves
disjoint closed vortex disks and gives breadth at most $T$.
All edge copies return by the split and cylinder contracts. There
are fewer than $2^{k+B}$ calls, each on a subgraph with boundedly
many path and cycle lists. Their total represented size is
$O_{p,B}(s)$, giving the stated time.
\end{proof}
\subsection{Preserve the outer radial paths}\label{sec:surface-hooks}

Nested curves locate the part of the graph a path may change. We keep
the complete outer prefixes, so paths found in a smaller disk can be
joined to the paths already saved outside it.

\paragraph{Trace a cycle through non-vortex cells.}\label{par:trace-cycle}
We need to retain every visited boundary node when recording original
graph edges. For that purpose use the auxiliary chosen curve defined
at the start of the section. Split every passage of a cycle at all
boundary nodes that it visits. For consecutive visited nodes $x$ and
$y$, replace their portion within one cell by the
boundary arc avoiding the third attachment vertex, or choose either arc for two
attachment vertices. A passage $x,z,y$ uses consecutive arcs $xz,zy$. Two disjoint
passages through a cell would require four attachment vertices. Thus a cycle gives a
simple closed curve through its actual nodes in order, and disjoint
cycles have disjoint curves. Shrink each incident cell slightly from
the chosen arcs. A separating curve assigns each cell, including its edge
copies, to one side; only listed nodes are shared. The standard trace
can differ by bypassing an internal third attachment vertex of a
maximal passage. All three attachment vertices then belong to this
cycle, so changing to that trace preserves its side relative to every
disjoint layer. These operations are scans of incidence lists.

Recall that $I_i$ and $O_i$ use our chosen curve and that the closed
inner graph includes the original cycle $C_i$. For an orthogonal radial path take
its prefix from the society through its first vertex of the original graph of $C_i$.
This prefix lies in $O_i$: before that contact it has crossed no
node of the chosen curve. Its entire contact is a subpath of $C_i$, and after the
contact it stays in $I_i$, since a return from the outer side would
meet another node of the chosen curve of $C_i$. Thus agreement on $O_i$ includes each
such prefix in full and accounts for every vertex and edge outside
$I_i\cup C_i$.

\begin{lemma}[Read cycles and path pairs]\label{lem:ring-contacts}\label{lem:matching-grid}
In a cylindrical rendition, let $s$ be the nest size and let
$C_1,\ldots,C_s$ be its cycles, with the inner and outer graphs
defined above. For an inner index $i$ and a later index $j$,
\[
  (V(I_i)\cup V(C_i))\;\cap\;(V(O_j)\cup V(C_j))=\varnothing .
\]
The equality expresses strict separation of the closed inner graph
at the earlier cycle from the closed outer graph at the later cycle;
the proof uses nested curves and the three-attachment bound to
include the actual cycle vertices in this separation.
For disjoint orthogonal radial paths, the prefix from the society through its
last contact with $C_j$ lies in $O_i$. The
contact intervals on each cycle have the cyclic order of the radial
ends on the society, with consistent orientations.

If a subgraph agrees with selected radial paths in vertices and edges on
$O_i$, every simple path in it between two selected society ends agrees
with its own two radial paths on $O_j$ for every later index $j$.
For a cycle index $t$, suppose disjoint $\Omega$-paths agree with their
selected radial paths outside $C_t$. Let $h$ be the number of
additional cycles to be used. Those
$h$ cycles give a cylindrical grid minor with those
ends as columns and their matching on the first cycle. Its branch
intervals and edge paths can be read on the original graph.
\end{lemma}
\begin{proof}
The chosen cycle curves separate the drawing. Truncating a radial at a curve
therefore gives an arc with a prescribed side and order.

Nesting puts
the closed inner disk of $C_i$ strictly inside that of $C_j$.
This separates $I_i$ from $O_j$.

A cell traversed by $C_i$ has its two transition nodes on the
inner curve. Its connected open disk lies on the inner side of
the outer curve. Its closure can meet that outer curve at an
unused third attachment vertex, but that attachment vertex then belongs to $C_j$ and cannot
be an actual vertex of $C_i$. The same argument with the sides
reversed puts all actual vertices of $C_j$ outside $I_i$. This
also treats a cycle passage that visits a third attachment vertex internally
while the standard trace bypasses it. For the prefix assertion, a visit
to $I_i$ before the last contact with $C_j$ would force two visits
to $C_i$ separated by a vertex of $C_j$. Its radial contact
interval is connected.

For the order assertion add a thin empty collar outside the
society circle and extend each radial end across it. This puts
even a cycle touching the original boundary strictly inside the
new outer circle. Truncate each extended radial at its first
boundary node on the chosen cycle curve. Such a node exists since the curve
separates its outer and inner ends. Draw each passage of a truncated prefix in a
non-vortex cell as an arc between its attachment vertices. Disjoint prefixes cannot
both traverse a cell with at most three boundary nodes. These arcs thus form disjoint
connections across the annulus, whose ends have the same cyclic
order on its two circles. Each terminal node lies in its radial's
connected contact with the actual cycle. Along that cycle the
transition nodes occur in curve order.

In the stated subgraph each prefix up to its first contact with the original cycle $C_i$ is pendant: before contact every incident edge is in $O_i$,
where only the disjoint radial paths occur. All of its radial path's $O_j$ contacts
lie on this prefix, since the rest is in $I_i\cup C_i$. A simple
path between tips traverses both their prefixes and cannot enter a third.

Contract every connected cycle--radial contact on the next $h$ cycles.
Their remaining arcs and column segments have disjoint interiors by the
order and separation just proved. At the first working cycle truncate each
leg at its last contact going inward from the society. The entire prefix
lies in $O_t$, where its edges belong to the given linkage. It must be
traversed by the path at its unique society end. Hence the remaining
middles avoid every working cycle and column except at their joins: these
lie in $O_t$ where the linkage has already used all of its edges on the
designated prefixes. Read all records by scanning those paths and cycles.
\end{proof}

\paragraph{Rotate specified ends.}\phantomsection\label{par:rotate-ends}
Kawarabayashi, Thomas and Wollan \cite[v2, Lemma~4.6]{KTW} prove
the following. Let $k$ be a positive integer denoting the number of
paths to be moved. In a cylinder with at least $4k+2$ cycles and $4k$
orthogonal radial paths, suppose a linkage of $k$ $\Omega$-paths
agrees outside the first cycle with selected radial paths. Given any $2k$
distinct radial ends in cyclic order, there is a linkage realizing
the same cyclically indexed pairing at those ends, agreeing with its
selected radial paths outside the $(4k+2)$nd cycle. This is an existence statement.
The test in the restricted graph below searches directly for the paths.

\begin{lemma}[Find crooked paths on prescribed radial paths]\label{lem:root-crooked}
Let $r$ be an integer at least four. In a cylinder with $4r$ orthogonal radial paths and
$6r+13$ cycles, prescribe $2r$ of their ends in cyclic order, with
a first end. The first $r$ and last $r$ are the two boundary intervals.
Return a crooked $r$-transaction between them with its true
outer prefixes fixed at $C_{6r+13}$, or certify that the
whole society has no crooked $r$-transaction. The time on size
$s$ is $O_r(s^{1+o(1)})$.
\end{lemma}
\begin{proof}
The algorithm tests one fixed list of pairings in the restricted graph. To prove
that it finds a family whenever one exists, first move arbitrary ends
onto some of the given radial paths, then slide them into the prescribed positions.

Kawarabayashi, Thomas and Wollan \cite[v2, Lemma~4.5]{KTW} prove the
following existence statement, which we use directly in the chosen-curve
convention. Given a cylinder, a nest of at least $2r+7$ cycles, and a
radial linkage of size $2r+6$ orthogonal to the nest, a crooked
transaction of order $r\ge4$ implies one of exact order $r$ agreeing
outside $C_{2r+7}$ with selected paths of that radial linkage. There
are enough supplied radial paths, since $2r+6\le4r$ follows from the
assumed lower bound of four on $r$. Use any $2r+6$ of them on the nest
$C_1,\ldots,C_{2r+7}$ to obtain a crooked $r$-transaction agreeing
with $2r$ of those radial paths outside $C_{2r+7}$.

\phantomsection\label{sec:ring-slides}\label{lem:ring-slides}
Start a second nest at $C_{2r+7}$ and apply the endpoint rotation
above to all $4r$ radial paths, matching the first old end of the
boundary interval with the prescribed first end. The $(4r+2)$nd cycle
of this nest is $C_{6r+8}$. The rotated family therefore realizes the
required crooked pairing and agrees with the prescribed radial paths
outside $C_{6r+8}$, hence also outside $C_{6r+11}$.

Apply the test in the restricted graph below at $C_{6r+13}$ with these radial paths and the
\hyperref[par:crooked-fixed-banks]{list of crooked pairings between the boundary intervals}.
The construction just proved sufficiency, and the test on a positive outcome
returns original $\Omega$-paths with the stated prefixes.
\end{proof}

\paragraph{Test path pairings at a cycle.}\label{par:surface-crop}
Let $c$ be the restriction index, an integer at least three. To restrict at
$C_c$, take the edge union $J$ of $I_{c-2}$
and all available original radial paths. Name their society ends $X$ and delete
the other society vertices. Apply the
\hyperref[par:crooked-fixed-banks]{test for paths on allowed pairs}
to the listed pairings on subsets of $X$. A linkage of $\Omega$-paths following its
radial paths on $O_{c-2}$ lies in $J$, since $I_{c-2}$ and $O_{c-2}$
together cover the original graph. Conversely, $I_{c-2}$ misses
$O_{c-1}$ by Lemma~\ref{lem:ring-contacts}. Thus $J$ agrees on
$O_{c-1}$ with the available radial paths. By the same lemma each returned
path agrees with its two original radial paths on $O_c$.
Writing $s$ for the represented size of the current graph, the call
takes $O_{|X|}(s^{1+o(1)})$ time.
\subsection{How many crossing pairs can coexist?}
\label{sec:wire-clique}

In this subsection the paths all run between the same two disjoint boundary
intervals. Two paths cross if their ends alternate on the
boundary. A crossing pair uses two paths. A collection of such pairs is
disjoint if no path occurs twice.

\begin{lemma}[Disjoint crossing pairs on a cycle]\label{lem:crossing-budget}
Fix integers $p$ at least five and $r$ at least four. Let $L$ be the
number of mutually consistent crossing pairs we will retain, and
define
\[
  L=\max\{4r,2p^2\},\qquad B_p(r)=37^{36L}.
\]
The first equality reserves either two groups of $2r$ pairs for a
handle or $2p^2$ pairs for a clique minor. The second defines the
initial supply for the finite selection argument in the proof.
Let $t$ be an index in the supplied nest. Suppose a transaction
follows orthogonal radial paths outside $C_t$, and there are
$4p^2+1$ more cycles. If it contains $B_p(r)$ disjoint crossing
pairs, then the graph contains $K_p$ as a minor or a subfamily forms a
thickness-$r$ handle or crosscap, following its own radial paths outside
$C_{t+1}$. Given any first vertex on the circle, the selected pairing reads
$AA$ or $ABA^RB^R$ from that vertex after unused ends are skipped.
\end{lemma}
\begin{proof}
Keep crossing pairs which all see one another in the same order.
Then just four endpoint comparisons determine the outcome.

Choose $B_p(r)$ pairs and index them. Read both boundary intervals clockwise.
Write the paths of pair $i$ as $a_i,b_i$ in the order of their ends on
the first boundary interval. They have this order on the second boundary interval as well.
For each pair of indices $i,j$, with $i$ preceding $j$, record the
interleaving of these two ordered pairs of ends on each boundary
interval. There are at most $\binom42^2=36$ records, because each
interval admits six choices of the positions occupied by the two
ends of pair $i$, and the two interval choices are independent.
Take the least remaining index and retain a largest class of later
indices with the same record to it. Repeat $36L$ times. Each step
has the following reserve. For a positive integer $h$, a set of at
least $37^h$ indices leaves at least $37^{h-1}$ in its largest
record class after the chosen index is removed: there are at most
36 classes, and the removed index uses at most the difference
between $37^h$ and $36\cdot37^{h-1}$.
Some $L$ chosen indices have the same retained record, hence every
two of these indices have that record.

If $a_i$ and $a_j$ cross for one earlier--later pair in this list, all the $a$'s
cross and $2r$ give a crosscap. The same holds for the $b$'s.
Otherwise each family reverses order between boundary intervals. If a path of one
name from an earlier pair crosses the other name from a later pair,
take that first name from the first $2r$ pairs and the other name from
the last $2r$. Their interleaving record puts all ends of one family
before all ends of the other on both boundary intervals, in the same family order.
They give a handle.

In the remaining case only mates cross. Keep $2p^2$ pairs and their
$8p^2$ radial ends. The endpoint pattern of their $4p^2$ paths is
the one specified in \cite[v2, Definition~5.5]{KTW}.
Corollary~8.2 there implies that this pattern gives a $K_p$ minor
in a cylindrical rendition if the paths agree, outside the first
cycle of a nest of at least $4p^2$ cycles, with selected paths of an
orthogonal radial linkage of order at least $8p^2$.
Start this nest at $C_{t+1}$. The selected $4p^2$ paths agree there
with their $8p^2$ chosen radial paths by Lemma~\ref{lem:ring-contacts}.
Thus the corollary applies directly in the chosen-curve convention.

For either a handle or a crosscap the specified first vertex cuts at most one end
block. Of its $2r$ ends, keep $r$ on the longer side, together with
their mates. Keep any $r$ paths of the other family in a handle.
Reading the surviving blocks now starts between blocks. A cyclic shift
by whole blocks of $AA$ or $ABA^RB^R$ gives the same form after
relabelling. Lemma~\ref{lem:matching-grid} fixes the selected paths on
their own radial paths by $C_{t+1}$.
\end{proof}
\subsection{Select rural strips on the supplied paths}
\label{sec:strip-search}

Each family considered in this subsection joins two disjoint boundary intervals in equal or
reverse order. Its strip has those intervals as opposite sides,
read in path order. We first flatten one long strip per family.
Shorter strips inside it let us avoid all the other deletions and
any additional paths that the caller requires us to preserve.

Here is the precise strip convention of \cite[\S3.2, v1]{GSW}.
Let $t$ be the size of such a family and let
$P_1,\ldots,P_t$ be its paths in their common boundary order,
and let $X,Y$ be the minimal boundary intervals containing their ends.
Let $F$ consist of the paths together with all society vertices, and
let $F'$ consist of the paths together with the two endpoint intervals.
In symbols,
\[
  F=\bigcup_i P_i\cup\Omega,\qquad
  F'=\bigcup_i P_i\cup X\cup Y.
\]
The first equality includes unused society vertices as isolated
vertices; the second restricts those extra vertices to the two
intervals that bound the strip.
An $F$-bridge is either an unused edge with both ends in $F$, or a
component off $V(F)$ together with all its edges to $F$ and their ends.
The strip consists of $F'$ and every bridge meeting
$V(F')-V(P_1\cup P_t)$, with its attachment vertices outside $F'$ removed.
Its boundary order reads $X$ from the end of $P_1$ to that of $P_t$,
then $Y$ in reverse path order. It is \emph{isolated} if every edge
from its vertices to the rest of the graph has its strip end on
$P_1\cup P_t$. Thus isolation does not make interior vertices of
these two extreme paths boundary nodes of a strip rendition.

\begin{lemma}[Disjoint rural strips]\label{lem:strip-cuts}
For an integer $p$ at least five, compute positive integers $a$ and
$L$. The constant $a$ controls both the required number of paths
and the deletion allowance, and $L$ is the required number of cycles.
In a $K_p$-minor-free cylinder of a graph $G$,
take either one path family in one of these two orders or two
disjoint path families in reverse order,
on pairwise disjoint pairs of boundary intervals. On $L$ consecutive cycles
each path follows its two orthogonal radial prefixes and its middle lies
strictly inward of those cycles.
For an integer $n$ at least two, given $an$ paths per family, find $n$ original paths
in each and draw their pairwise disjoint isolated strips after at most
$a$ vertex deletions outside the society boundary. All deletions miss the penultimate cycle and
its exterior. For a single family the returned strip can be required to
avoid given pairwise disjoint $\Omega$-paths, disjoint from the
family, with both ends outside its two boundary intervals. Time is linear at fixed parameters.
\end{lemma}

\begin{proof}
Flatten each family independently, pool its deletions, and keep
a small unaffected rectangle in each resulting disk.

\emph{Flatten.} We use the flattening method of Gorsky, Seweryn and
Wiederrecht \cite[full version, Lemma~7.1]{GSW}, arXiv:2504.02532v1,
applied directly to the first cycle. Define the deletion allowance
$b=8p^3$. For an integer $w$ at least two, consider a cylinder with at
least $p+16$ nested cycles, numbered from inside out, and a transaction
in one of these two orders with at least $97p^3(w+40)$ paths orthogonal
to these cycles. Here orthogonality means two disjoint connected
contacts of each path with each cycle. Split the first cycle into one
arc per contact. In linear time for fixed $p$, the method returns a
$K_p$-model, or a set of fewer than $b$ vertices in the closed inner
graph of the first cycle and $w$ consecutive original paths avoiding
them. In the latter case the strip of those paths is isolated and has a
vortex-free disk rendition after deletion.

Take $L=p+19$, leaving the $p+16$ cycles used by the flattening step and
spare outer cycles. All deletions lie in the closed inner graph of the
first cycle, so they miss the penultimate cycle and its exterior by
Lemma~\ref{lem:ring-contacts}.

Let $f$ be the number of supplied families, either one or two. Let
$z$ be the combined deletion allowance and let $w$ be the number
of paths requested from each flattening call. Set
\[
  z=fb,\qquad w=(z+1)n+z.
\]
The first equality sums the deletion allowances of the $f$ calls.
The second reserves $z+1$ groups of $n$ paths and $z$ additional
paths that may meet deletions from other calls. To make the initial
path requirement independent of $f$, define $z_{\max}=2b$, the
allowance for two families, and choose
$a=97p^3(2z_{\max}+42)+1$, which supplies the input required for
the largest possible call. More explicitly, the assumptions on
$z$ and $n$ give
\[
  w+40\le (2z_{\max}+42)n.
\]
This inequality follows by substituting the definition of $w$,
using $z$ at most $z_{\max}$, and absorbing the nonnegative
constant term $z+40$ into the displayed multiple of $n$; already
the weaker lower bound of one on $n$ suffices. Hence the $an$
supplied paths are at least the $97p^3(w+40)$ required by each
flattening call.
Call the strip algorithm on that many consecutive paths from each.
The clique outcome is impossible. Pool the returned vertex sets as $Z$,
so $|Z|\le z$ by summing the at most $b$ deletions from each of the
$f$ calls. Each returned family has at least $(z+1)n$ paths
avoiding $Z$, since its paths are disjoint.

\emph{Take substrips.} In one flat strip $S$ choose two surviving paths
as bounds and take the boundary intervals between their ends. No path from a
vertex in the interior of a boundary interval to an outside society vertex can avoid the two bounds in
$G-Z$. Otherwise stop it at the first old boundary path if it reaches one,
and continue on that path to an old end of the boundary interval. An old boundary path met this
way is distinct from both new bounds. Isolation of $S$ keeps the resulting
walk in $S$ until a vertex of its old boundary intervals outside the new intervals is reached.
Its last internal vertex and first outside vertex give a subpath in $S$ with ends on its boundary and no internal boundary vertex
crossing one new bound: on the old strip circle the two parallel bounds
separate the middle boundary intervals from both outer intervals. This
contradicts rurality of $S$.

Search from the vertices in the interiors of the boundary intervals in $(G-Z)$ minus the bounding paths.
Restore those paths with their own edges and every edge from the reached
part to them. This gives exactly the substrip: all internal paths are
reached from their ends, as are the bridges attached to internal paths or
vertices of the boundary intervals. Bridges attached only at the bounding paths supply no edges.
The reached part misses the old boundary paths unless they are themselves
the new bounds, by the same extension to an old end of the boundary interval. Thus the new
strip lies in $S$ and contains no other old society vertex. Its boundary order
is the restriction of the old strip order, so any cross in it would be
a cross in $S$. Call \textsc{Disk} to draw it.

Group surviving paths of each family in $z+1$ consecutive disjoint blocks
of $n$. The strips of any two blocks are vertex-disjoint, also across
families. Each bounding path leads to an outside society vertex of the other
block avoiding its bounds, so cannot meet the other's reached part. An
intersection of reached parts would join their vertices in the interiors of the boundary intervals off the
bounds, again a contradiction.

If no additional paths are prescribed, choose the first block of
each family. Otherwise each component of a prescribed path minus
$Z$ that meets a block misses
the block's two bounding paths. It stays in that strip and contains
neither end of the prescribed path, since both ends are outside its
boundary intervals. Each such component meets at most one block.
If a prescribed path contains $h$ deleted vertices, it has at
most $\max\{0,h-1\}$ components containing neither end. The prescribed paths
are disjoint, so the number of spoiled blocks is at most $|Z|$.
In turn, $|Z|\le z$ by the combined deletion allowance. Therefore
scanning the $z+1$ blocks finds one missing all vertices of the
original prescribed paths.
All path counts and the number of scans depend only on the parameters.
\end{proof}
\subsection{Draw the strips and read the remaining disks}
\label{sec:rail-faces}\label{sec:r6n-gluing-source}

A planar family leaves two openings. A handle or crosscap leaves one.
In each case the same boundary scan returns the next cycles and the
legs leading back to the old boundary.

\begin{lemma}[Draw strips on a cylinder]\label{lem:band-step}\label{lem:patch}\label{lem:face-lift}
For an integer $p$ at least five, compute a positive integer $D$
that bounds the deletion cost and the required supply per retained path.
In a $K_p$-minor-free cylinder take either one planar family ($AA^R$)
or a single handle or crosscap, with its specified end blocks.
Let $c$ be the cycle index at which the linkage is restricted.
Supply its linkage on fixed radial prefixes in the graph restricted at $C_c$
(Section~\ref{sec:surface-hooks}). Choose gap radial paths unused by the band families.
For the planar family one may supply additional disjoint $\Omega$-paths in
the same linkage in the restricted graph, with both ends outside its two boundary intervals.

Choose an integer $n$ at least ten. Supply at least $Dn$ paths per family
and $Dn$ cycles outside $C_c$. After at most $D$ vertex deletions outside the society boundary, return the vortex-free
part of the indicated surface, missing the specified additional paths
in its rectangles.
A handle or crosscap leaves one opening for all outstanding edges and isolates.
A planar family leaves two. List every opening node, outstanding edge
copy and isolate, with contact only at those nodes.

Return a cycle index $g$ satisfying
\[
  g>c,\qquad g+3n+3\le c+Dn.
\]
The first inequality places the boundary used for the drawing farther
out than $C_c$. The
second guarantees room for all new layers and a further separating
cycle; both follow from the explicit choice of $g$ in the proof.
Around each opening return nested face cycles in the original graph,
denoted by $D_1,\ldots,D_{3n+2}$. At a level $i$ from one through
$3n+2$, its gap arcs lie on $C_{g+i}$.
Before assigning the outstanding graph, it and each closed level-$i$
inside, including its cycle in the original graph, lie in $I(C_{g+i+1})$ for
each level through $3n$. Different faces have disjoint closed disks at the same level. A chosen
gap radial path meets its cycles in its original contacts, in gap order, and
reaches its opening at $C_g$. Return $n$ complete old paths per family
with their original pairing and radial prefixes. These middle paths
belong to the retained vortex-free part and avoid every outstanding vertex
and edge. They also miss the closed $D_{3n+2}$ disks and the chosen gap legs.

For any integer $m$ with $0\le m<3n$, define the \emph{level-$m$
inner region} as the outstanding graph when $m=0$, and as the
outstanding graph together with the closed level-$m$ insides of all
openings when $m\ge1$. Define each opening's \emph{level-$m$ rim}
as its opening nodes when $m=0$, and as its cycle $D_m$ when
$m\ge1$. Only the level-$m$ rims join this region to the rest of
the surviving graph. The caller may delete a vertex set inside the
level-$m$ inner region, off every level-$m$ rim, and assign each
remaining vertex of the region to one opening or to none so that
each opening's rim is assigned to that opening and both ends of
every surviving edge of the region receive the same assignment.
Unassigned vertices go into non-vortex cells with no boundary nodes.
Each opening then carries a cylinder on $D_{3n+2}$ with the $3n-m$
cycles $D_{m+1},\ldots,D_{3n}$ and the specified gap radial paths
trimmed to their first vertex on its level-$m$ rim, and the closed
disks of different openings remain disjoint. The closed inner graph
of $D_{3n}$ lies in the closed level-$3n$ inside together with the
level-$m$ inner region. Take disjoint child subgraphs supported on
the closed inner graph $I(D_{3n})\cup D_{3n}$ and selected radial
prefixes from their society vertices on $D_{3n+2}$ through first
contact with $D_{3n}$.
Every exterior vertex and edge must belong to these prefixes, and each
selected prefix must occur in full. Appending the original legs extends them jointly to the
parent society, meeting it only at their pendant radial path ends. Their
continuations miss the middle paths and preserve the end order on
each gap up to face orientation. Their intersection with
$O_{g+3n+3}$ equals that of the selected original radial paths, in vertices
and edge copies. The time is linear at fixed parameters.
\end{lemma}
\begin{proof}
The strip lemma supplies a rectangle whose interior has no edge
leading to an unassigned part of the graph. The old cycles then tell
us exactly where the new disk boundaries lie: each boundary
alternates between a side of a rectangle and a gap arc on an old
cycle. Moving the selected sides inward through the rectangles while
moving the gap arcs outward through the old cycles creates disjoint
nested boundaries. This leaves complete middle paths outside all
child disks and complete radial legs leading into them.
Figure~\ref{fig:surface-two-disks} shows the planar case.

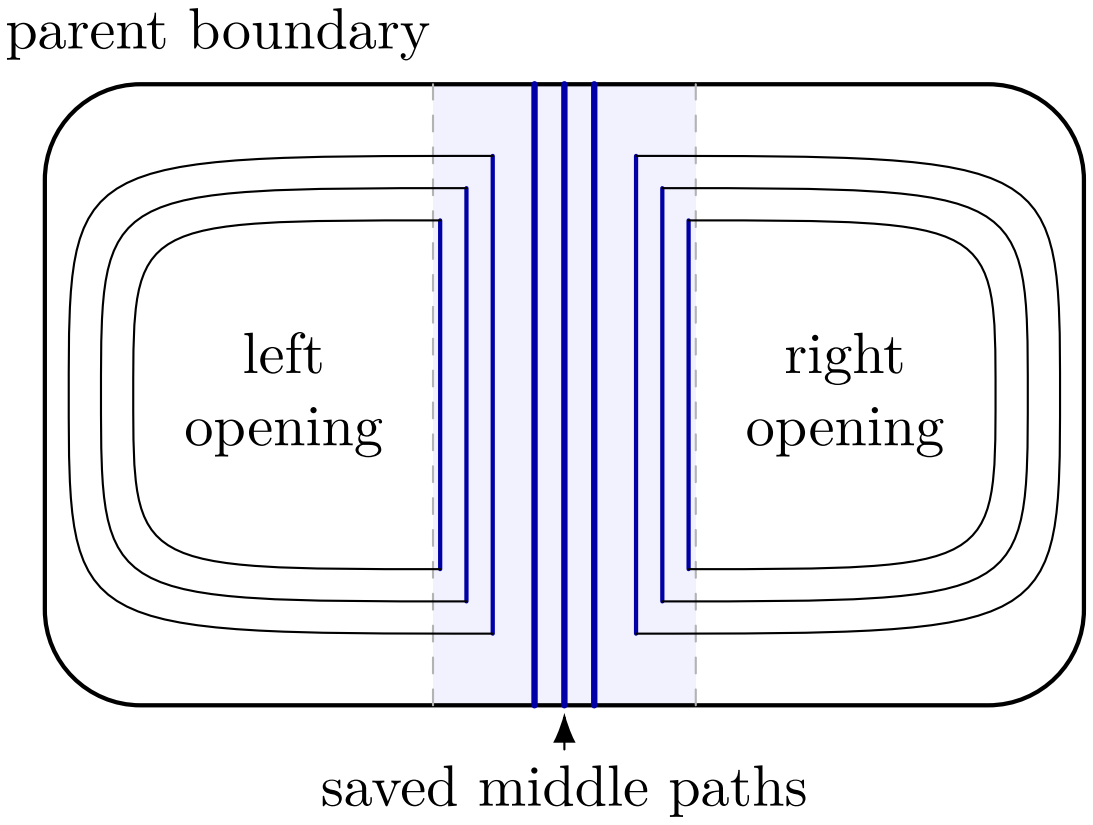
\begin{figure}[tbp]
\centering
\begin{tikzpicture}[x=0.79cm,y=0.79cm,line cap=round,line join=round]
  \fill[blue!5] (-1.1,-2.6) rectangle (1.1,2.6);
  \draw[thick,rounded corners=18pt] (-4.35,-2.6) rectangle (4.35,2.6);
  \draw[gray!60,dashed] (-1.1,-2.6)--(-1.1,2.6);
  \draw[gray!60,dashed] (1.1,-2.6)--(1.1,2.6);
  \foreach \side in {-1,1}{
    \begin{scope}[xscale=\side]
      \draw[blue!65!black,thick] (0.60,-2.00)--(0.60,2.00);
      \draw (0.60,2.00) .. controls (4.15,2.00) and (4.15,2.00) .. (4.15,0)
        .. controls (4.15,-2.00) and (4.15,-2.00) .. (0.60,-2.00);
      \draw[blue!65!black,thick] (0.82,-1.73)--(0.82,1.73);
      \draw (0.82,1.73) .. controls (3.88,1.73) and (3.88,1.73) .. (3.88,0)
        .. controls (3.88,-1.73) and (3.88,-1.73) .. (0.82,-1.73);
      \draw[blue!65!black,thick] (1.04,-1.46)--(1.04,1.46);
      \draw (1.04,1.46) .. controls (3.61,1.46) and (3.61,1.46) .. (3.61,0)
        .. controls (3.61,-1.46) and (3.61,-1.46) .. (1.04,-1.46);
    \end{scope}
  }
  \draw[blue!65!black,very thick] (-0.25,-2.6)--(-0.25,2.6);
  \draw[blue!65!black,very thick] (0,-2.6)--(0,2.6);
  \draw[blue!65!black,very thick] (0.25,-2.6)--(0.25,2.6);
  \node[align=center] at (-2.35,0) {left\\opening};
  \node[align=center] at (2.35,0) {right\\opening};
  \node at (-2.9,3.02) {parent boundary};
  \node at (0,-3.32) {saved middle paths};
  \draw[-{Latex[length=2mm]}] (0,-2.97)--(0,-2.66);
\end{tikzpicture}
\caption{The planar case of the strip construction, drawn schematically.
The shaded rectangle contains the selected transaction paths. Each
new cycle uses a different path along one side of the rectangle
(blue) and a gap arc from a cycle of the old nest (black). The two
nests are disjoint, and the complete middle paths lie outside both.
The general proof accounts for original vertices and edges at every
contact; the drawing only depicts their topological arrangement.}
\label{fig:surface-two-disks}
\end{figure}

Let $a$ and $L$ be the two constants supplied by
Lemma~\ref{lem:strip-cuts}. Take $D=L+8a+8$, reserving the strip
cycles, the paths needed for eight times the desired width, and spare
cycles at the ends.
The one or two families have the $8an$ paths required for
$8n$ surviving paths. The lemma spends at most $a\le D$ deletions,
because the definition of $D$ contains $8a$ and positive further
summands. Moreover,
\[
  L+3n+6\le Dn.
\]
After substituting the definition of $D$, the difference of the
right side and the left side is $(n-1)L+8an+5n-6$, which is
nonnegative for the assumed positive constants and $n$ at least ten.
Put $g=c+L+1$, placing the inner boundary just after the $L$ cycles
used by the strip lemma. Restrict the paths at the
last nodes of the chosen curve of $C_g$ to its inner society. The preceding $L$ cycles
have their full radial contacts by the fixed-prefix guarantee. The strip lemma gives $8n$ paths per
family with disjoint isolated rural strips, avoiding the restricted
portions of all prescribed additional paths. A saved prefix of such
a path survives the deletion since it is
outside the penultimate strip cycle. Even if that prefix re-enters the disk bounded by $C_g$,
an excursion into a strip would reach its outside gap vertex off the
two boundary paths, violating isolation. Thus the rectangles also
miss the original prescribed paths.

\paragraph{Install the rectangles.}
Draw the two endpoint intervals on opposite rectangle sides in strip
order, reflecting a boundary interval if required. Keep the closed region between
the chosen curves of the second and next-to-last paths. This leaves out the boundary paths,
whose interior vertices could have outside edges. An unused edge
at an interior attachment belongs to a bridge of the strip and isolation
puts that bridge inside the strip. In its drawing, cells on opposite
sides of such a curve meet only at its boundary nodes. Thus the retained
rectangle meets the unassigned graph only at boundary nodes. Distinct strips are disjoint by Lemma~\ref{lem:strip-cuts}.

Glue a disk to each circuit alternating between a long side and the
next gap of the old boundary. Keep every old node in each gap.
\[
\begin{array}{c|c|c|c}
\text{use}&\text{linear word}&\text{face circuits}&\text{filled patch}\\ \hline
\text{split}&AA^R&2&\text{disk}\\
\text{crosscap}&AA&1&\text{projective plane minus an open disk}\\
\text{handle}&ABA^RB^R&1&\text{torus minus an open disk}
\end{array}
\]
Following sides and gaps closes each path separately in the first row,
uses both paths in the second, and uses all four in the third. The
transverse sides and gaps give one outer circle. Each rectangle is
glued along two intervals, so the Euler characteristic is the number
of face disks minus the number of rectangles. Both handle attachments
preserve orientation.

Keep all outside cells of $C_g$. Mark each original edge copy assigned to a retained rectangle. Return every unmarked inner edge, including those with both ends on
paths, and every unassigned isolate. Keep the same original vertex identifiers on both sides
of a boundary. Noncontact interiors of retained sides have no unassigned
edges by isolation and the cell partition. The remaining contact
nodes are on the openings. List every opening node, including a tip
with no outstanding incident edge. A single face takes the whole outstanding list. For two
faces the caller separates the list by a cut.

\paragraph{Read the layers.}
For each level $i$ from one through $3n+2$, select paths $2+i$ and $8n-1-i$ in each
family. On $C_{g+i}$ mark their contact intervals at both blocks.
Keep the middle portions of the selected paths between contacts, and on that cycle
keep the gap from the last mark of each block to the first of the next.
After contracting contact intervals, each mark has one incident path
and one incident gap. Trace these circuits. Restore each contact by
the subpath joining its incoming and outgoing edges. This returns
the actual graph cycles, including edge-copy identifiers.

An interior path prefix may revisit the closed inside of $C_g$ before
its last node on the chosen curve. Such a visit belongs to its own strip: it comes
from the path's internal boundary interval without meeting a bounding path,
so isolation places the visited part on the strip side. The part between
the selected paths inside each rectangle, extended
along the same two sectors of the old annulus to $C_{g+i}$, is a rectangle.
Its complementary faces in the subpatch are disks with exactly the
traced boundary circuits. Tracing in the non-vortex
cells preserves their sides by Section~\ref{sec:surface-hooks},
including a passage through all three attachment vertices.

The chosen paths move strictly inward on successive cycles.
The old middles stop at the old cycle and
the new paths meet it inside the old blocks, away from the old
gaps. Hence the cycles are vertex-disjoint, and the corresponding
face disks are nested, growing outwards. Two different faces at one
layer have disjoint closed disks, separated by distinct paths.
Use each chosen gap radial path only down to its first opening node on $C_g$.
This outer portion misses the middle subpaths and meets its face cycle
only in its old connected contact with $C_{g+i}$.
For a level-$m$ assignment, cut the opening disk at $D_{3n+2}$ and,
when $m\ge1$, replace the inside of $D_m$ by the vortex cell holding
the part of the level-$m$ inner region assigned to that opening,
keeping the $3n-m$ cycles $D_{m+1},\ldots,D_{3n}$ and putting
unassigned parts into non-vortex cells with no boundary nodes. The
segment of each gap radial path from its last node of $D_{3n+2}$ to
its first vertex on that opening's level-$m$ rim is its child radial.
Their order along one gap is unchanged. Read the cells by scanning
the listed sides of these cycles.

\paragraph{Extend the paths.}
The outstanding graph is contained in the closed inner graph at
$C_g$. Each closed level-$i$ inside adds
only rectangle parts and old annular sectors through $C_{g+i}$.
Even a cell owning an edge of $C_{g+i}$ lies in $I(C_{g+i+1})$ by
Lemma~\ref{lem:ring-contacts}. Apply this enclosure at the last
child level, namely $i=3n$, which selects the layer containing all
allowed child interiors. A saved original prefix ending at its last $D_{3n+2}$-node
on $C_{g+3n+2}$ misses $I(C_{g+3n+1})$: a visit before this outer
contact would force two visits to $C_{g+3n+1}$ separated by that
contact, contrary to orthogonality (Lemma~\ref{lem:ring-contacts}). Elsewhere it meets the selected child
prefixes only at its own join, since the full radial paths are simple and
disjoint. Their contacts on $C_{g+3n+3}$ precede those joins by the
same lemma. After its join each radial path stays in the closed inner graph
at $C_{g+3n+2}$, disjoint from $O_{g+3n+3}$. Thus all original
outer contacts are on the appended legs. The closed child support
misses the parent society inside the next parent cycle. The extensions therefore meet the old society
only at the pendant ends of their selected radial paths.

At the last layer the two selected paths leave $2n-8$ paths between
them. There are enough to return the required middle paths, since
$2n-8\ge n$ follows by subtracting $n$ and using the assumed lower
bound of ten on $n$. Return any $n$. Each meets $C_{g+3n+2}$ away from the gap arcs
and avoids every bounding path, hence misses each $D_{3n+2}$ and
its closed disk by its outside end. Outside $C_c$, it and every
chosen gap prefix use distinct original radial paths.
\end{proof}
\subsection{Cut a disk carrying a crooked transaction}
\label{sec:side-split}

A crooked transaction supplies a flat rectangle that splits the disk.
We protect paths across both gaps, so repeatedly choosing a child would
eventually produce too many disjoint crossings.

Here the red and blue ends are two consecutive intervals of the society.
The two gaps of a planar family are what remains of the society circle after
removing its two minimal boundary intervals. Boundary order pairs the red vertices
of each gap with its blue vertices.

\begin{lemma}[Two child cylinders]\label{lem:disk-split}
Let $p$ and $B$ be integers, with $p$ at least five and $B$ at least
two. Define the number of tails by $k=2B-1$, so that among $k$
objects one of two classes always contains at least $B$ objects.
Compute a multiple $m$ of $32$ satisfying
\[
  m\ge\max\{128,p,2(k^2+B)\}.
\]
The three lower bounds ensure a transaction order of at least four
at the smallest query, the required clique parameter, and enough
planar paths to avoid the tails in the branch argument of
Lemma~\ref{lem:classify-disk}; the proof gives an explicit choice.
For an even integer $x$ at least $m$, let $t$ denote the parent size
and $u$ the order of the supplied transaction. Set
\[
  t=mx,\qquad u=t/32.
\]
The first equality defines the factor by which the disk size
decreases. The second reserves a fixed fraction of the parent size
for the transaction, leaving the remaining cycles and radial paths
for the two children. Supply a $K_p$-minor-free cylinder of a graph $G$ with $t$ cycles. List
$16u$ red orthogonal
radial paths followed by $16u$ blue ones in boundary order. Suppose no
transaction following its radial paths outside the last cycle has $B$ crossing pairs with no repeated path. Supply a crooked $u$-transaction with the
two blocks on the specified radial paths (skip $x$ radial paths at the start of each
colour, then take $u$). Its paths have the radial contacts given by a
restriction at $C_{6u+13}$.

After at most $m$ vertex deletions outside the society boundary, construct the vortex-free part
of a disk with two disjoint closed holes. Each hole carries its remaining
graph in a cylinder with $x$ cycles and $x/2$ radial paths per colour. Both
boundary intervals continue into their matching colours of one parent gap in its
induced order up to a common reversal.

Take disjoint child subgraphs supported on the closed inner graph of
their $x$th cycle and selected radial prefixes from their society ends
through first contact with the specified cycle in the original graph. Their exterior must consist of
those complete prefixes, vertices and edges. The original legs extend
the subgraphs jointly, preserving ends and disjointness.

For either continuing child the parent input contains a red--blue cross
in the opposite gap missing the child and its continuations, or $x$
planar red--blue paths separating the gaps and a connected set
containing an opposite blue end. The set misses the continuing child
and its continuations. Original attachment edges join the set to the
distinct starts of $k$ disjoint tails outside it, ending at red vertices
on the continuing side. These planar paths miss both children, their
continuations, the set, the attachment edges and the tails.

Every extension and every witness, including its attachment edges,
meets the parent society only at its pendant radial path ends. Its intersection
with $O_{t-1}$ equals that of its selected original radial paths, in vertices and
edge copies. The running time on size $s$ is $O_{p,B,x}(s)$.
\end{lemma}
\begin{proof}
First draw a wide planar subfamily as a rectangle. Its two sides
define the prospective child boundaries, while its middle paths
remain outside both children. A small cut separates the unassigned
graph between these boundaries. The four extreme ends of the
original crooked transaction then supply a witness for either choice
of continuing child. If their paths already avoid that child, we
keep a cross. Otherwise a bounded sequence of minimum cuts replaces
the contact by a connected set with $k$ disjoint tails.

\emph{Choose the rectangle.}
Let $D$ be the constant in Lemma~\ref{lem:band-step}, increased if
necessary so that $D\ge p$; this ensures that its drawing allowance
also dominates the clique parameter. Choose
$m=512(D+k^2+B)$, a multiple of $32$ that satisfies all three lower
bounds in the statement and leaves the slack needed below. Then
\[
  u=mx/32\ge16Dx.
\]
The equality substitutes the parent size into the definition of
$u$. The inequality substitutes the choice of $m$ and drops the
positive contributions of $k^2$ and $B$.

Mark every path incident with an extreme end on either boundary interval.
Greedily take a maximal collection of disjoint crossing pairs from
the transaction. It has fewer than $B$ pairs by exclusion. The
remaining paths are planar by maximality, and number more than $u-2B$.
There are nine consecutive groups of $Dx$ paths, since
\[
  u-2B\ge16Dx-2B\ge9Dx.
\]
The first inequality subtracts $2B$ from the lower bound just
proved for $u$. The second uses the fact that $x$ is at least $m$
and hence at least $B$, while $D$ is a positive integer; the
discarded $7Dx$ therefore covers $2B$. Their closed intervals on either boundary interval are
disjoint by planarity, so one group misses all eight marked ends on
both boundary intervals.

We next choose a collection $\mathcal Q$ of marked paths to supply
the eventual witnesses. A marked path between the two gaps crosses
every retained path. In this case put just that path in $\mathcal Q$.
Otherwise the extreme red and
blue ends in each gap belong to different marked paths, by crookedness.
These two paths cross: their other ends lie strictly between the
extremes on their respective boundary intervals. Put the two paths
of this cross from each gap in $\mathcal Q$.
The $x$ unused radial paths at each end of each colour supply $x$ red and
$x$ blue legs per gap. We only use their outer parts, which are disjoint
from the middle subpaths.

Restrict the subfamily consisting of this planar family and $\mathcal Q$
to $C_{6u+14}$. Moving one cycle farther out than $C_{6u+13}$ ensures
by Lemma~\ref{lem:ring-contacts} that this subfamily agrees with its
own radial paths on $O_{6u+14}$.
Draw this planar family with size $x$ by Lemma~\ref{lem:band-step} at
restriction cycle $C_{6u+14}$, requiring its rectangles to avoid $\mathcal Q$.
Designate the gap legs and the radial paths carrying the ends of
$\mathcal Q$ as its chosen gap radial paths. The required size
conditions hold: $x\ge m\ge10$, where the first inequality is the
child-size assumption and the second follows from the lower bound
of $128$ on $m$. There are also enough cycles outside $C_{6u+14}$:
\[
  t-(6u+14)=26u-14\ge Dx.
\]
The equality uses the definition of $u$ as one thirty-second of
$t$. For the inequality, the lower bound of $16Dx$ on $u$ leaves
at least $415Dx-14$ after reserving $Dx$, and this is positive
because $D$ is positive and $x$ is at least $128$.
Keep its $x$ complete middle paths, its deletion $Z_1$ and both
stacks of cycles $D_i^L,D_i^R$. Level $i$ uses the returned index
$g$ on cycle $C_{g+i}$. The required layers lie within the parent
nest because
\[
  g+3x+3\le6u+14+Dx\le t.
\]
The first inequality is the layer bound of
Lemma~\ref{lem:band-step}, applied at restriction cycle $C_{6u+14}$. The
second rearranges the available-cycle inequality just proved.

\emph{Separate the two openings.}
Let $J$ contain the outstanding graph and both closed inside graphs
with their entire original boundary cycles $D_x^L,D_x^R$. Adjoin the blue legs from each gap to its
opening. A leg outside $J$ attaches only to its own level-$x$
boundary cycle, since its contact with that cycle is connected and
it stays inside after the last node of the chosen curve.
In this augmented graph find a minimum vertex cut $Z$ between the two
sets of blue ends, allowing terminal deletions and stopping at value $k$.

A flow of value $k$ would follow distinct blue legs outside
$C_{g+x+2}$: $J$ lies in $I(C_{g+x+1})$ by Lemma~\ref{lem:band-step}. Pair its paths with $k$ of the returned saved middle paths,
which avoid both closed $x$-disks and the blue legs. In the parent list the four blocks are the red ends of the planar paths, the first blue gap, the blue ends of the planar paths and the second blue gap.
The ends of every flow path alternate with the ends of every selected
planar path in this list. The first two blocks
and the last two are disjoint boundary intervals. Only the pendant leg ends meet the
parent society, since the closed $x$-disks lie strictly behind another cycle.
This transaction follows the original radial paths beyond the last cycle and has $k$
disjoint crossing pairs, violating the exclusion.
Thus $|Z|<k$, since a cut of order at least $k$ would yield the
forbidden flow by Menger's theorem.

Let $Z_2$ be the part of the cut lying strictly off the two boundary
cycles, and delete only these vertices. Thus
\[
  Z_2=Z\cap(V(J)-(V(D_x^L)\cup V(D_x^R))).
\]
This equality defines the retained part of the cut and explicitly
excludes all vertices of both boundary cycles.
This separates the two boundary cycles in $J$. Otherwise take the
subpath from the last visit to the left boundary cycle to the first
subsequent visit to the right boundary cycle. Its interior
avoids $Z$ and must cross all $k$ inner layers $3,\ldots,k+2$ on
both sides, since the outstanding graph attaches only at the old
openings inside those layers. Fewer than $k$ vertices cannot hit all their
disjoint cycles or all $x$ disjoint blue legs on either side. Each intact
cycle joins the path interior to an intact blue leg. The two legs and
the path between the cycles give a blue--blue walk missing $Z$.

For each side $v$, assign each component of $J-Z_2$ meeting $D_x^v$
the label of side $v$ by a depth-first search, and leave components
meeting neither boundary cycle unassigned. Extend these labels to the
level-$2x$ inner region by giving the annulus between $D_x^v$ and
$D_{2x}^v$ the label of side $v$. The final step passes these labels,
updated by the side cuts below, as one level-$2x$ assignment to
Lemma~\ref{lem:band-step}.

\emph{Expose the witness for either child.}
For side $v$, let $J_v$ be its assigned graph together with its whole
original level-$x$ boundary cycle. Test the original paths of
$\mathcal Q$ for membership in this
surviving set before truncating them at any deletion. If both paths of
an opposite-gap cross miss $J_v$, their cross avoids the child and its
continuations. Indeed their inner parts miss the rectangle, and their
outer parts use the opposite gap. Make no further cut on side $v$.

Otherwise trace a touching path of the opposite cross from its blue
end, or the single path of $\mathcal Q$ from its end in the opposite
gap. Stop at its first vertex $z$ in $J_v$. In the single-path case
such a vertex exists on its side-$v$ leg, which crosses the level-$x$
boundary cycle on the way out. Up to this first hit its opposite leg
stays in the opposite gap. Its middle subpath misses
the installed rectangle, so any surviving contact with the side-$v$
network there belongs to $J_v$. Its own $v$-leg, if present, meets the
level-$x$ boundary cycle before it enters the outer annulus. These facts keep the segment
before $z$ off the child and its saved legs.
Form a connected blue arm to $z$ as the union of one opposite blue
leg through its first vertex on the opposite cycle $D_{x+1}$, that
entire cycle $D_{x+1}$, and the segment of that path from its first
vertex on that cycle to $z$. This arm misses the saved middle paths
because the middle paths avoid both the opposite closed $D_{3x+2}$
disk and the opposite blue leg.

In the part of the level-$2x$ inner region labelled with side $v$
outside $Z_2$, use the component of $z$, and take the first vertex of
each of the $x$ side-$v$ red legs on $D_{2x}^v$ as the $x$ red
targets. This component contains all $x$ red targets because $J_v$
joins $z$ to $D_x^v$ and each red leg runs from $D_x^v$ out to its
target on $D_{2x}^v$.

We now grow a connected set until its minimum separation from the
red targets has order $k$. Let $P$ be the set that the first side of
the separation is required to contain. Initialize $P=\{z\}$,
starting the growth at the first contact of the blue arm. For the
current connected $P$, find a minimum-order separation $(A,F)$
with $P\subseteq A$, the condition that keeps the growing set on
the first side, and with all red targets in $F$. Among these
separations take the largest first side $A$.
For each graph vertex $a$, create an in-vertex $a^-$ and an
out-vertex $a^+$. Use unit vertex gates $a^-a^+$ and
give their reverse arcs and all other arcs capacity $k+1$. Inject flow
at the in-halves of $P$ and drain the red out-halves. In a maximum
flow the network nodes unable to reach the sink in the residual graph
form the largest minimum source side $L$, since no residual arc leaves
any minimum source side. Put $a$ in $A$ if $a^-\in L$ and in $F$ if
$a^+\notin L$. The reverse gate forces $a^+\in L$ to imply $a^-\in L$.
Conversely each admissible separation gives a cut of its order by
putting both halves of $A-F$ and the in-halves of $A\cap F$ on the source side.

Let $S$ denote the separator and $i$ its order. Thus $S=A\cap F$,
by the definition of a separation, and $i=|S|$, by the definition
of its order. Suppose a component of $G[A]$ has vertex set $U$ and
misses $P$. It meets $S$: otherwise it has no edge to $A-U$, by its
definition, and no edge to $F-A$, by the separation, contradicting
connectedness of the side graph. Moving $U$ entirely to $F$ gives
another admissible separation and removes the nonempty set $U\cap S$
from the separator. This contradicts minimum order. Since $P$ is
connected, every component of $G[A]$ cannot meet $P$ unless there is
only one; hence $G[A]$ is connected. If $i<k$, the test that the
target separation order has not yet been reached, some red target
lies outside $A$. Indeed $x>i$, because the number of targets is at
least $m$, whereas the current separator has fewer than $k$ vertices
and the prescribed lower bound on $m$ exceeds $k$. Take any neighbour $w$ outside $A$ and use
$A\cup\{w\}$ as the new $P$. Its order is exactly $i+1$. The separation
$(A\cup\{w\},F)$ gives the upper bound, and an order-$i$ first side
for the new $P$ would strictly contain the old largest side. Recompute the minimum separation for the new $P$ by at most $k+1$
flow augmentations. Each round raises the separation order by one
from at least one, so the search stops at order $k$ in at most $k$
rounds.

Some side cycle strictly between $D_x^v$ and $D_{2x}^v$ misses $S$,
because there are $x-1>k$ such disjoint cycles. An intact red leg
joins this cycle to its target on $D_{2x}^v$ in $F-S$, so the cycle
lies in $F-S$. The connected set $A$ contains $z$ inside the cycle
and therefore lies strictly inside it. In particular no target lies
in $S$. Each of the $k$ disjoint flow paths meets exactly one vertex
of $S$. Keep its original edge from that vertex to its successor,
and extend the remaining path from its target on $D_{2x}^v$ along
that red leg back to the society. These edges attach the distinct
starts of the $k$ red-ended tails to $A$. The tails stay outside
$A$, and their attachment edges belong to the side network inside
$D_{2x}^v$.

Record $S$ for deletion and mark $A$ as unassigned in the level-$2x$
assignment below, which places the detached components of $A-S$ in
non-vortex cells with no boundary nodes outside both child disks. The original blue arm and
$A$ form the required connected set in the parent input. Until $z$ the arm misses the surviving $v$-network by the first-hit
argument. Its switch on the opposite $D_{x+1}$ also misses that network.
As $z\in A$ and the tails lie outside $A$, they miss the set. The side networks, including their red legs, are disjoint.

\emph{Return the children.}
Apply the level-$2x$ assignment clause of Lemma~\ref{lem:band-step}
with deletion set consisting of $Z_2$ together with the recorded
side cuts $S$. Give every remaining vertex of the level-$2x$ inner
region outside the recorded sets $A$ its side label from the
separation step, and leave the sets $A$ and the unassigned
components of $J-Z_2$ unassigned. This yields the vortex-free part
of the two-hole disk and, on each side $v$, a child cylinder with
the $x$ cycles $D_{2x+1}^v,\ldots,D_{3x}^v$ and $x/2$ unused legs
per colour, trimmed from their last $D_{3x+2}^v$-nodes to their
first vertices on $D_{2x}^v$. Lemma~\ref{lem:band-step} extends the
selected complete prefixes of both children jointly by $C_{g+3x+3}$
and leaves all $x$ saved middle paths free. Each
child's two colour lists are sublists on its one parent gap. Tracing
its face preserves the two lists or reverses both together.

The switch and the first contact with a path of $\mathcal Q$ lie
inside $C_{g+2x}$. Farther out than $C_{g+2x+1}$ the path follows
its original prefixes. The arm and each
tail keep one complete society leg, each saved middle path or cross path both.
Let $q$ be the parent-cycle index through which the child extensions
are fixed. Then
\[
  q=g+3x+3\le6u+14+Dx<t-1.
\]
The equality selects the enclosing cycle supplied by the drawing
lemma. The first inequality is its layer bound at restriction cycle
$C_{6u+14}$. For the strict inequality, substitute the query size
and use the lower bound of $16Dx$ on $u$: the difference between
$t-1$ and the preceding expression is at least $415Dx-15$, which is
positive.
The other pieces, including attachment edges, lie inward of $C_q$.
Cycle separation puts them off $O_{t-1}$,
and the legs retain the whole $O_{t-1}$ contact of each selected radial path.
The same holds for child extensions by Lemma~\ref{lem:band-step}.
Only the pendant tips meet the parent society.
The drawing uses at most $D$ deletions, the first cut at most $k-1$,
and each of the two side cuts at most $k$. Their total satisfies
\[
  D+(k-1)+2k<m.
\]
The inequality follows from the choice of $m$ as
$512(D+k^2+B)$, which allocates more than $D+3k-1$ to these
operations for the positive parameters under consideration.
All deleted vertices lie outside the parent society. The drawing, graph scans and
boundedly many flow augmentations and residual searches take the stated time.
\end{proof}
\subsection{A finite bound for the band search}
\label{app:r6-surface-routing}

The paths saved at successive stages specify a graph on the original wall. A sufficiently fine version contains any fixed target that embeds on the surface they describe.

\begin{lemma}[Cylindrical grids with prescribed pairings]\label{lem:surface-constants}
For a fixed nonplanar simple graph $H$, define
$\alpha=\binom{|V(H)|}{2}$, the number of unordered pairs of
vertices and hence an upper bound on its number of edges.
Every word of length $\alpha$ has a surface admitting $H$. Compute
an integer grid order $M$ with $M\ge4$, the starting order of the
finite search in the proof, such that the cylindrical grid of order $M$, augmented by the prescribed edge
pairings of each word of length at most $\alpha$ whose surface
admits $H$, contains $H$ as a minor.
This graph has $M$ cycles, $M$ columns per end block, and the edges of
the displayed path pairing on its first cycle.
\end{lemma}
\begin{proof}
Recognize the admissible surfaces by enumerating bounded closed maps.
For each admissible word, cut-and-paste moves and a two-page book layout
realize the embedding as a minor of a fine enough cylindrical grid.

To decide whether $H$ embeds in a closed surface of Euler
characteristic $\chi\le2$ and given orientability, take a closed
cellular map $\mathcal M$ of such an embedding with the fewest edges.
If $\mathcal M$ has at most one edge, it lies within the bound below.
Otherwise every vertex of $\mathcal M$ represents a vertex of $H$,
since contracting an edge from a represented vertex to an unrepresented
one would keep the surface and the embedding with fewer edges.
Similarly, every edge representing no edge of $H$ has the same face on
both sides, since otherwise deleting it would keep the surface and the
embedding. Thus $\mathcal M$ has at most $|V(H)|$ vertices, and at most
$|E(H)|+1$ faces because only represented edges separate faces. By
Euler's formula $\mathcal M$ has at most $|V(H)|+|E(H)|+1-\chi$ edges.
Enumerating all closed maps with at most $|V(H)|+|E(H)|+3-\chi$ edges
therefore decides admissibility for each surface word.

Since $H$ is simple and nonplanar, it has an edge, so adding at most
$|V(H)|-2$ edges makes it connected. An untwisted rotation system of
this connected graph gives an orientable closed map with at least one
face, so by Euler's formula its Euler genus is at most $|E(H)|-1$.
Moreover $|E(H)|\le\alpha$, because
$H$ is simple and therefore has at most one edge on each unordered
pair of distinct vertices. We therefore obtain an orientable embedding
with Euler genus less than $\alpha$, and a nonorientable embedding with
Euler genus at most $\alpha$ after adding one crosscap if needed.
A word of length $\alpha$ has Euler genus at least $\alpha$, because
each handle contributes two and each crosscap contributes one. Of the
two host types, the type specified by the word thus has enough genus
to admit $H$.

Enumerate the finitely many words of length at most $\alpha$ and save
those whose surfaces admit $H$. For each saved word $W$, take a
closed map $\mathcal{M}$ embedding $H$ with the same Euler
characteristic and orientability as $W$. Cutting along a spanning
tree of the dual of $\mathcal{M}$ produces a slit sphere map whose
outer face carries a paired polygonal boundary word. Elementary
cut-and-paste moves on this paired word, realized on the map by
subdividing edges and inserting chords without losing $\mathcal{M}$
as a minor, normalize the boundary word to the canonical paired word
of $W$. Delete one outer-face edge of the slit sphere map and extend
the remaining boundary path to a spanning tree. Its contour gives a
two-page book layout of the slit map, which embeds as a minor in a
rectangular grid with all boundary vertices routed to the top row.
In a sufficiently fine cylindrical grid for $W$, place this
rectangular grid in the inner rows, partition the first cycle into
contiguous intervals aligned with the prescribed edge pairings of
$W$, connect the boundary vertices to their intervals by disjoint
L-shaped grid paths, and use the prescribed pairing edges on the
first cycle to restore the boundary identifications. This yields $H$
as a minor for every sufficiently large common grid order.

Try grid orders $4,5,\ldots$ until the resulting graph for every saved word
contains $H$. Test a minor by enumerating disjoint connected
nonempty vertex sets and checking their joins. The preceding
embedding argument ensures termination.
\end{proof}

\section{Operations on cuts, bags and paths}\label{app:elementary}
Interval cuts give one bag per boundary vertex of a vortex. Scans of a
bag tree place cliques, expand indices to their vertices and recover
witnesses. These routines are shared by the centre construction and the
minor and boundary-cycle searches. The path operations at the end keep the cyclic
order of specified vertices.
\subsection{Ordered bags by dividing the boundary in half}
\label{sec:ordered-cuts}

An interval of society vertices is split by a minimum cut between its two halves. Passing that cut to both children constructs the adjacent bag overlaps without solving a full graph flow separately for every position.

\begin{lemma}[Ordered bags under a depth bound]\label{lem:ordered-cuts}
Let $(F,\Omega)$ be a society whose graph $F$ has $n$ vertices and $m$ edges. Let $d$
be a nonnegative integer bounding its depth, and let $y_1,\ldots,y_t$
be its nonempty boundary order. One can construct a path decomposition
$B_1,\ldots,B_t$ with $y_i\in B_i$ at each index and
$|B_i\cap B_{i+1}|\le d$, because each consecutive intersection is a
minimum cut between two boundary intervals and the depth bounds such cuts.
The running time is $O((d+1)(n+m+(d+1)t)\log(t+1))$ for a simple graph.

The retained set $D$ consists of the society vertices and all consecutive
bag intersections. For each index $i$, let $D_i$ be the retained vertices in $B_i$, and
interpret an intersection beyond either end as empty. Then
\[
 D_i=D\cap B_i
    =\{y_i\}\cup(B_{i-1}\cap B_i)\cup(B_i\cap B_{i+1}).
\]
The first equality is the definition of the retained part of the bag.
The second follows from connected occurrence: every other retained vertex
occurs at another index and therefore crosses an adjacent bag intersection.
Consequently $|D_i|\le2d+1$, by adding the one designated boundary vertex
and the two intersections, each of size at most $d$.
Let $P_i$ be the vertices of $B_i$ outside $D_i$. Every vertex of $P_i$
occurs only at index $i$, and $N_F(P_i)\subseteq D_i$, because every edge
at such a vertex must be covered by its unique bag.
\end{lemma}
\begin{proof}
Bisect the boundary with a minimum vertex cut and pass the cut to
both halves, as in \cite[Lemma~9.6]{GSW}. One adjacency per nonloop
pair suffices because any bag covering its ends covers every copy.
A loop needs only its vertex. A call takes a graph,
a boundary interval and end sets $L,R$, initially empty. For a singleton
return the whole graph as its bag. Otherwise halve the interval into $I,J$
and take a minimum vertex cut from $L\cup I$ to $J\cup R$ by unit flow,
allowing terminal cuts and trivial paths at shared terminals. Write
$(A,B)$ for the sides and $S=A\cap B$, the separator passed to the
two children.
Recurse on $(A,I,L,S)$ and $(B,J,S,R)$, omitting edges wholly in $S$
from both children. Concatenate their bag lists.
By induction the end bags contain their end sets. The join intersects
exactly in $S$, covers its omitted edges, and preserves interval occurrence.

Label the two exclusive sides of a cut 0 and 2 and the separator 1.
Neighbouring labels differ by at most one. Sources have label at most
1, targets at least 1. Pointwise minimum and maximum preserve the
edge rule and together preserve the total number of ones.

For each finer split its optimum in the child is at most its optimum
in the parent. For a split on
the left, let $z$ be an optimal labelling for that split in the parent
and $\mu$ the saved midpoint labelling. The minimum of $z,\mu$ is feasible
at the midpoint, so their maximum costs at most $z$. This maximum is 2
outside $A$ and at least 1 on $S$. It restricts to a feasible left-child
cut of the same cost. The right case reverses the labels.
Induction now bounds every cut by
$d$, since each original prefix and suffix are opposite boundary intervals
(Lemma~\ref{lem:r9s-depth-separators}).

Each edge goes to at most one child. Fewer than $t$ splits copy
at most $d$ vertices apiece, giving at most $n+dt$ vertex and $m$
edge occurrences per level. Each call uses $O(d+1)$ scans, and
there are $O(\log(t+1))$ levels.

A retained vertex in $B_i$ other than $y_i$ appears at another index,
either in its defining adhesion or at its own vertex. Its occurrence interval
therefore meets an adjacent adhesion at $i$. Conversely every vertex
in the displayed union belongs to $D$. Any edge at a vertex occurring
only at $i$ has its other end in $B_i$, proving the neighbourhood bound.
\end{proof}
\subsection{Locate cliques and expand indexed bags}

A clique added at an adhesion needs a bag that contains all its ends. The same tree also lets one replace index vertices by the lists they represent while keeping each occurrence connected.

\begin{lemma}[Bag ownership]\label{lem:bag-owners}
In a rooted tree decomposition, a clique is contained in the
deepest of its vertices' highest bags. An empty clique can use the
root. Assign each original edge to any one bag containing its ends.
The exact torso at a bag consists of its assigned edges and the
cliques on its incident adhesions. For a simple input, list every
torso pair with its original edge identifier if present. This costs
linear time in the input, bags and lists of adhesion pairs.
\end{lemma}
\begin{proof}
The occurrence subtrees of clique vertices meet pairwise and hence
have a common node. Their highest nodes all lie on its path to the
root. The deepest lies in every occurrence subtree. For any edge
whose ends occur together away from its assigned bag, both ends
belong to the first adhesion towards that bag. This proves the
edge rule. One traversal finds all highest nodes. Locating each
clique then takes time proportional to its list size plus one.
Make one record per assigned edge and per pair at each incident adhesion.
Counting-sort by bag and ends to remove duplicates, then by ends with
the input edge list to mark original pairs. 
\end{proof}

\begin{lemma}[Expanding indexed bags]\label{lem:r6g-fibre-expansion}
Let a tree decomposition of an index graph $J$ be given, and assign
each index vertex $x$ a set $\phi(x)$ of vertices of a graph $G$. The indices containing
each vertex of $G$ must induce a nonempty connected subgraph of $J$.
For every edge of $G$, its ends must occur at equal or adjacent indices.
Replacing each bag $B$ by $\bigcup_{x\in B}\phi(x)$ gives a decomposition
of $G$ with bag sizes at most $|B|\max_x|\phi(x)|$.
\end{lemma}
\begin{proof}
Adjacent indices have intersecting occurrence subtrees, so their union
over a connected support is connected. Each edge witness lies in one
bag. \end{proof}

One can also attach interior graphs with disjoint interiors and no
edges between them. Each attachment needs a local decomposition
with its entire boundary in one bag, and one expanded bag
containing that boundary. Join those two bags. The boundary
vertices have connected occurrence subtrees across the join, and
every other vertex and edge stays in its own decomposition.
\subsection{Reading a witness on bounded-width graphs}\label{sec:bag-programs}
A static query recovers all the vertices and edge copies used by a solution.
During a sequence of edge edits we need only one reported vertex per query.

\paragraph{BagQuery.}\phantomsection\label{par:static-bag-witness}
Given bounded-width bags and a fixed MSO$_2$ formula, return the
original vertex and edge sets of a satisfying assignment, or report a negative outcome.
Korhonen, Pilipczuk and Stamoulis \cite[Theorem~4.3]{KPS} give this
operation in deterministic linear time with computable dependence on
width and formula. All queries here use undirected incidence and finite
labels on vertices and edge copies. Represent each vertex by a coloured
vertex and each edge copy $e$ with ends $u,v$ by one coloured vertex adjacent
to those ends.
A loop has one neighbour; distinct copies have distinct vertices. Vertex
and edge sets become sets of their respective vertex colours, and incidence
is adjacency. This translation preserves assignments in both directions.
A leaf bag $\{u,v,e\}$ at any bag containing the ends covers the
new edges, so the encoded width is at most the old width or two.
If an uncoloured input is required, distinguish the finitely many colour
patterns by attaching different numbers of leaves, at least two, to each
vertex. The original vertices and their colours are then definable by their
degree-one neighbours. Returning their identifiers decodes the assignment.

\begin{lemma}[Exposing vertices under a width bound]\label{par:suffix-quotient}
Let $G$ be a graph with a named vertex set $X$, and suppose the graph
obtained by deleting $X$ is connected and nonempty. Fix an MSO$_2$
predicate $\psi$ and a nonnegative integer width bound $k$.
Let $s$ denote the input size $\|G\|+2$. Choose an original vertex $y$
outside $X$; it remains unexposed and its identifier also denotes the
contraction vertex. Maintain the graph $F$ induced by the surviving
vertices. Contract the connected set $U$ of unexposed vertices outside
$X$ to this vertex $y$. Let $Q$ be the graph obtained
from this contraction by deleting loops and retaining one copy of each edge.
Query the subgraph induced by $X$, $y$ and all endpoints of edges of $Q$.
A fixed MSO$_2$ predicate on this graph may select $y$ to stop or a
vertex outside $X$ other than $y$ to delete. Suppose that, whenever
more than one vertex remains in $U$, a negative query outcome implies
$\tw(Q)\le k$; this is the width guarantee required of the predicate
before another vertex is exposed. In deterministic almost-linear time,
with parameters $k$, $|X|$, and $\psi$, the loop below returns
$U$ and bounded-width bags on $Q$ at a stop, or $F$ and bounded-width
bags on $F$ at completion.
\end{lemma}
\begin{proof}
Root a spanning tree of $G-X$ at $y$ and use reverse discovery order.
Every unexposed vertex retains its tree path to $y$. Initialize $F$ as
the whole input graph and $U$ as all vertices outside $X$.
\begin{procedure}{Exposing vertices under a width bound}
\label{alg:iterative-decompression}
\textbf{Input:} The graph, roots, predicate, and width guarantee of
Lemma~\ref{par:suffix-quotient}.\par
\textbf{State:} The surviving graph $F$, the connected unexposed set $U$,
its contracted vertex $y$, and the current simple graph $Q$.\par
\begin{enumerate}[leftmargin=*,label=\arabic*.]
\item While $U$ has more than one vertex, perform the following operations.
\begin{enumerate}[leftmargin=*,label=(\alph*)]
\item Query the subgraph on the roots, $y$, and all edge endpoints of $Q$.
\item If the query selects $y$, return $U$ and a bounded-width
decomposition of $Q$.
\item If it selects another vertex, delete that exposed vertex from $F$
and $Q$.
\item If there is no selected vertex, expose the next vertex in reverse
discovery order by removing it from $U$ and updating $Q$.
\end{enumerate}
\item When only $y$ remains unexposed, return $F$ and its bounded-width
decomposition; deleting loops and parallel copies does not change valid bags.
\end{enumerate}
\end{procedure}
Use the resulting simple graph for the updates and keep the original edge copies
for the final read. Precompute for each vertex its last nonroot neighbour
in the exposure order, if any. A surviving exposed vertex has a marker
edge exactly while that neighbour is unexposed, since unexposed vertices are
never deleted. On exposing $v$, scan its surviving exposed neighbours $x$,
add $xv$, and erase $xy$ if $v$ was $x$'s last unexposed neighbour.
Add $vy$ if $v$ has a later neighbour. Deleting a vertex erases its
current edges. Each original adjacency takes constant work and
each exposed vertex's marker edge is inserted and erased at most once.

Maintain those edges on the fixed original vertex list, with unused
vertices isolated. The query domain consists of the endpoints and $X\cup\{y\}$. Initially at most $|X|+1$
vertices carry edges. Deletions cannot raise width. On a negative outcome there exist width-$k$ bags
on the quotient. Adding the exposed vertex to these bags covers all intermediate
edge edits. Define $b=\max(k,|X|)+1$, allowing one additional vertex
beyond both the negative-query width and the initial root bound. The
width therefore stays at most $b$. Other isolated
vertices may have singleton bags.

Use \cite[Theorem~4.4]{KPS} on the incidence graph just defined.
On an initially edgeless graph it supports edge edits, colour changes
and a query for a satisfying vertex of a fixed formula. It answers in
constant time or reports that the treewidth exceeds its supplied bound.
Reserve the original vertices and one edge vertex per possible original or
marker adjacency, sharing a vertex for equal pairs. Set their colours once,
including the root and contraction-vertex labels. Insert or remove the two incidence
edges with their adjacency. An active edge vertex has its two distinct
end neighbours; unused edge vertices are isolated. Query only between complete
updates, quantifying over active edge vertices and the prescribed vertex domain.
Every intermediate graph is a subgraph of a fully encoded state before or
after one edit, so its width is at most $\max(b,2)$. Use this bound.
At a stop or completion run \textsc{WidthTest} at $b$ once on the actual
quotient, including all its surviving isolated vertices.

There are $O(s)$ vertices, edits and queries, including the initial colour
updates. The edgeless, colourless structure initializes in linear time.
The amortized edit bound in \cite[Theorem~4.4 and Section~B]{KPS}
uses \cite[Theorem~1.1]{Dyn2023}. Let $c$ be its positive computable
parameter constant and let $\ell$ denote $\log_2(2s)$. Its per-edit cost is
at most $c\,2^{c\sqrt{\ell}\log_2(2+\ell)}$.
For any real $z$ at least one,
\[
 \log_2(2+z)\le2+\log_2 z\le5z^{1/4}.
\]
The first inequality uses that $2+z$ is at most four times $z$.
For the second, the maximum of $\log_2 z/z^{1/4}$ is
$4/(e\ln 2)$, attained at $e^4$ by differentiation and smaller than
three; also $z^{1/4}$ is at least one.
Fix a positive $\varepsilon$, and restrict first to values of $\ell$
at least both one and $(10c/\varepsilon)^4$. Then
\[
 c\,2^{c\sqrt{\ell}\log_2(2+\ell)}
 \le c\,2^{5c\ell^{3/4}}
 \le c\,2^{\varepsilon\ell/2}
 =c(2s)^{\varepsilon/2}.
\]
The first inequality applies the logarithm estimate. The second uses the
chosen lower bound on $\ell$, after dividing the exponents by the
positive quantity $\ell^{3/4}$. The equality substitutes the definition
of $\ell$. This is bounded by a computable constant times $s^\varepsilon$.
The remaining finitely many input sizes are absorbed into that constant.
Multiplying by the linear number of edits and queries proves the claimed time.
\end{proof}
\subsection{Disjoint paths with ordered ends}\label{sec:shared-cyclic-ends}

The searches in Section~\ref{sec:r5g-global} and
Section~\ref{app:arbitrary-society} use disjoint paths on a cyclic
boundary. A terminal partition chooses admissible pairs. Taking subpaths at two new ends
keeps a crooked family on the original society.

\paragraph{Paths on allowed pairs.}\phantomsection\label{par:crooked-fixed-banks}
Given roots $X$ and a list of partial matchings on them, seek
disjoint paths for any listed matching, with no internal vertex in $X$.
Pad unused vertices of each matching by singleton blocks. Ask
\textsc{RootedMinor} (Lemma~\ref{par:read-path-folio}) for these
distinct partitions. Trim the pair trees to their terminal paths.
They avoid all other vertices by disjointness. Conversely, the paths of
a permitted matching and the unused singletons realize its partition.
Writing $s$ for the input size plus two, a single request takes
$O_{|X|}(s^{1+o(1)})$ time.

For an integer $u$ at least two, take two consecutive ordered boundary
intervals $a_1,\ldots,a_u,b_1,\ldots,b_u$. Let $\pi$ range over
permutations of their indices. List those bijections $a_i\mapsto b_{\pi(i)}$
which avoid pairing the first vertex of either interval with the last
vertex of the other. These are exactly the crooked bijections: a
consecutive pair across the intervals can occur only at one of the
two intervening gaps.

\begin{lemma}[Changing the ends of paths]\label{lem:two-vertex-crop}
Let $m$ be an integer at least four. Suppose $m$ disjoint paths have
ends on two disjoint boundary intervals, one
on each interval per path, with no pair of mates consecutive among the ends. Mark an
interior vertex on one path and assign it a fresh cyclic position,
where a new arm or a society visit supplies its new end. Keeping
either end piece is allowed. If both choices lose crookedness,
this path crosses every other path. With two distinct marks and
fresh positions one can retain a crooked family of order $m$ by a
single such restriction, or by taking the two disjoint end pieces of the
same path and discarding one path from the resulting family.
\end{lemma}
\begin{proof}
This is the endpoint argument of~\cite[Lemmas~3.4--3.5]{KTW}, with
the two permitted subpaths stated explicitly. Only the two gaps between
endpoint blocks can acquire a peripheral pair. We check them after changing one end.
Write the old blocks as $a_1,\ldots,a_m$ and $b_1,\ldots,b_m$.
A block split is crooked when neither pair across its gaps consists
of mates. Let the new position $x$ lie inside the first block on
the path $a_i b_j$. Keeping $xb_j$ can fail only at a lost extreme,
say $a_1$ by reversal. Then $a_2b_m$ is present and $x$ lies past
$a_2$. Try $a_1x$, moving $a_1$ after $b_m$ into the second block.
The new gap at $a_1,a_2$ is safe. Failure can therefore occur only at
the other gap, between $a_m$ and the first surviving vertex of the
second block. This requires $j$ to be one and the old path $a_m b_2$.
The obstructed path $a_1b_1$ crosses every
other, whereas $a_2b_m$ crosses only it. The second block is
symmetric. For $x$ in the gap $a_m,b_1$, failure of $xb_j$ requires
one of its old ends to be first in its block. Failure of $a_ix$ requires
one of its old ends to be last in its block.
Both would force an old peripheral pair or identify the two distinct extremes. The other gap follows
by reversal.

Thus two obstructed marks are on this unique path, at positions
strictly between $a_2,a_m$ or $b_2,b_m$. Keep the piece from each
old end to its nearer mark along the path. Put $a_1$ after $b_m$
in the second block if its new mate lies in the first, and likewise
put $b_1$ after $a_m$ if its mate lies in the second. Each gap
adjoins a retained end whose new mate lies strictly inside its block.
Among the $m+1$ paths one avoids all four block extremes.
Discarding it preserves both gaps.
\end{proof}
\section{Finding crooked paths in an arbitrary society}
\label{app:arbitrary-society}

Attach a rectangular grid to the society and search for paths between
fixed row ends. Trimming their excursions into the rectangle and their
internal visits to the society returns paths whose interiors avoid the original society vertices.

\begin{lemma}[Select paths in the original society]\label{lem:r5s-selector}
Let $(G,\Omega)$ be a society, let $q$ be an integer at least four,
and let $s$ denote $\|G\|+2$. One can return a crooked transaction of
order $q$ or certify that there is no crooked transaction of order
$u=2q-2$, even one whose paths may have internal vertices in $\Omega$. This larger order is used to retain $q$
paths after changing the ends. The running time is $O_q(s^{1+o(1)})$.
\end{lemma}
\begin{proof}
\phantomsection\label{sec:r5s-selector}\label{lem:annular-root-query}
A rectangular grid can reach any ordered choice of ends. Its disjoint arms let us read their original cyclic order after the query.
Let $m$ denote twice $u$, the number of required path ends, and let $n$
be the number of society vertices. If $n<m$, there are too few distinct
society vertices for an order-$u$ transaction, so return the exclusion. Otherwise linearize $\Omega$ and take a grid of
$m$ rows and $n$ columns. Attach a fresh terminal at the left end of
each row and join the bottom of column $j$ to the $j$th society vertex.
Draw the grid inside a rectangle, with only the row terminals on its
left side and society vertices along its bottom. Each has one grid attachment.

List the columns of the original ends from left to right as
$e_1,\ldots,e_m$. For each index $i$, follow column $e_i$ up to row $i$
from the bottom, then turn left to its terminal. These arms are disjoint:
for two indices in increasing order, the later column lies beyond the
earlier horizontal arm and the later row lies above the earlier
vertical arm. The original boundary intervals may straddle the start of the
linearization. In bottom-to-top row order list every cyclic rotation
of the \hyperref[par:crooked-fixed-banks]{allowed two-pairings between the boundary intervals}.
Give the list to \textsc{RootedMinor}. Every eligible original
family extends, even with internal society visits, since the added arms
meet $G$ only at their own ends. A negative outcome therefore excludes
crooked transactions of order $u$, even one whose paths may have internal vertices in $\Omega$. On a positive outcome
trim the trees to paths in the augmented graph of size $O_u(s)$.

\paragraph{Retain paths in the original society.}
A path missing $G$ would cut off a disk along the left side of the
rectangle away from the bottom. Every path with an end in that
left interval stays in the disk. An innermost such path, or the
cutting path if the interval is empty, would have consecutive mates.
Thus all paths reach $G$. Their initial and final arms run from the
left to the bottom and preserve the linear order there by disjointness.
Trim at their first and last original vertices. These tips are distinct,
since each vertex has only one grid attachment, and the resulting
family has the same crooked matching.

Each remaining excursion in the rectangle cuts off the bottom
interval between its ends. An arm to any tip inside this interval
would cross the excursion. The intervals are nested or disjoint.
Process them by their left endpoints, skipping discarded excursions.
At a surviving excursion $xy$ no earlier endpoint lies strictly
between $x,y$. Every current end is an arm tip or an earlier endpoint,
so $x,y$ occupy the same gap among the current ends. On the path
$a,\ldots,x,y,\ldots,b$ try keeping $ax$ or $yb$. In endpoint order
these have the same tests as $ay$ or $xb$, respectively. If both
fail, both marks are obstructed and Lemma~\ref{lem:two-vertex-crop}
keeps both actual end pieces and drops one other path. Each step
removes the excursion and retains a crooked family of order $u$.

The family now lies in $G$. Apply Lemma~\ref{lem:two-vertex-crop} at any two internal society
visits until at most one remains. At a last visit try retaining either end subpath.
If neither works,
the number of other paths is $u-1=2q-3$, by subtracting one from
the definition of $u$. Each of their endpoint pairs crosses the old path, hence
exactly one of its two halves in the cyclic endpoint order. Keep a
half and $q-1$ chords crossing it. Gaps just before the half's ends
give the two boundary intervals, and every path crosses another.
After a successful last restriction, or when no internal visit remains, keep
the paths at all four block extremes. Add arbitrary other paths to reach
$q$. The gap pairs stay nonperipheral since their four extremes survive.

Split the paths at society visits and at the ends of excursions into
the rectangle. Store each retained path as a contiguous sequence of these
segments, and bucket the excursions by their first boundary vertex. Each
excursion is inspected once, and each later step removes a segment. Testing the two single-end choices and, if both fail, up to $u-1$ choices of
one path to discard by their endpoint orders takes parameter time per step. Expand the final
segments with their original edge identifiers.
\end{proof}
\begin{proof}[Proof of Theorem~\ref{thm:r5s-main}]
Search for paths in the original society before constructing a cylinder.
Set $u=2q-2$, the exclusion order in Lemma~\ref{lem:r5s-selector}.
That lemma returns the requested paths or certifies the exclusion at $u$.
On a negative outcome apply Lemma~\ref{lem:promised-cylinder}. Its depth
bound is $18(2q-2)+4=36q-32$, by distributing the factor eighteen and
combining the constant terms.
Both calls take deterministic almost-linear time with parameter $q$.
\end{proof}
\section{Starting the surface construction from a wall}
\label{app:r6-kkr-default}

One flat wall compass supplies the whole construction. Its outer
layers form the working cylinder. Its own boundary has nodes of non-vortex cells on enough full wall rows to certify balance.

\paragraph{The supplied-wall theorem.}\label{par:supplied-flat-wall}
Let $p$ and $h$ be integers at least two and three, respectively. Write
$f_2$ for the wall-height function in Theorem~3.1 of
\cite[\S3]{KKR}. For a wall-height integer $q$, our $E_q$ has $q-1$ strips,
each with $q$ vertical edges
bounding $q-1$ bricks. Its height in their brick convention is $q-1$.
Define $F(p,h)=1+f_2(p,h-1)$, converting between the two conventions
for wall height. Thus a labelled wall of height $F(p,h)$ yields, in time
linear in the number of edges, a $K_p$ minor or at most $\binom p2$ deletions and $p^2$ disjoint
proper height-$h$ subwalls. They are dividing and flat after the common
deletion, with supplied flat embeddings. Properness retains consecutive
input rows and bricks. Section~3 of the same paper gives two facts
about any wall $W$ that is flat in the sense of that theorem. Every proper subwall has a compass that misses the rest of $W$, and every
proper subwall disjoint from the perimeter of $W$ is flat in the same sense. A path with ends in $W$ and interior off $W$ has both
ends on the perimeter or both on one brick. Increase $F$ to an odd threshold greater than $h$
and take running maxima in $h$.
For the theorem's flatness test, search from the interior after removing
the perimeter. Restore the perimeter and induce on these vertices to get
the compass. Lemma~\ref{lem:r5s-rural} tests its opposite-corner paths in
linear time and gives its non-vortex cells with their original edge copies.
Isolated vertices cost one additional scan.

\begin{lemma}[A wall cylinder with marked rows]\label{lem:wall-state}
For integers $p$ at least five and $\sigma$ at least ten, one can
compute a height $Q(p,\sigma)$.
Given a $K_p$-minor-free graph with a labelled wall of at least this height,
delete at most $\binom p2$ vertices and construct a rendition on the sphere
in parameter-linear time. One working disk contains a cylinder with
$\sigma$ nested rings and $\sigma$ disjoint radial paths from its boundary to
its exceptional cell. Return the paths in boundary order. Each has only
its first vertex on the working boundary and meets the rings in connected
nonempty intervals in their order. Outside the working disk all cells are non-vortex cells. Their nodes on its boundary meet at least $3\sigma+4$ distinct
full rows of the supplied wall.
\end{lemma}
\begin{proof}
Use the outer layers of one flat subwall for the cylinder and
keep the drawing on its other side. Keep one of the returned flat
subwalls $B$ with its original coordinates and compass rendition.

\paragraph{Trace the chosen layers.}
Number rectangular layers directly in $B$. The algorithm traces
only the designated layers through their actual nodes as in
Section~\ref{sec:surface-hooks}. To check their order, consider
the consecutive subwall one layer inside $B$.
A cycle there has distinct highest and lowest rows. Both
contain a horizontal edge of the cycle, since each elementary
vertex has at most one edge toward the other rows. From the two
extreme contacts on each of those rows follow the row left and
right to the sides of $B$, then go up to its top corners or down
to its bottom corners, respectively. These four disjoint paths
exclude a cycle contained in a single non-vortex cell with at most
three contacts. Subdividing edges preserves the argument.

The subwall edges in any cell thus form a forest whose leaves
are contacts because an interior wall vertex has all its incident edges
in the cell and has degree at least two. At most three leaves
allow a single path or a three-leaf tree. Either draws with its
contacts fixed, including a third contact internal to a path.
This gives a simultaneous drawing of the layers. Along a long
side of each layer the connected inner and outer strips attach
alternately at four places, so they lie on opposite sides.
Shifting a passage to the cell boundary preserves the side of
every disjoint layer (Section~\ref{par:trace-cycle}). The outside
strip reaches the perimeter without meeting the layer. The connected
perimeter contains the four outer corners and misses the separating
layer nodes, hence lies outside. By the induced compass definition
every edge remaining after the common deletion set, denoted by $Z$,
that enters the compass from outside meets that
perimeter, so all noncompass edges belong to the exterior cell.

\paragraph{Read one working cylinder.}
Set $h=6\sigma+21$, reserving enough rows for the nested cycles,
radial paths, and balance witnesses. Set $Q(p,\sigma)=F(p,h)$, the
input height required by the supplied-wall theorem for that choice of $h$.
This obtains the flat proper wall. Number its rectangular layers inwards. Layer $3$ bounds a cell $e$.
Layers $5,\ldots,\sigma+4$ give $C_1,\ldots,C_\sigma$, and layer
$\sigma+6$ gives the working boundary.
On the sphere give the exterior of the first curve to $e$,
including all noncompass edges. The exterior of the working
boundary now has a cylinder with exceptional cell $e$ and the
listed rings. Their edges, even inside non-vortex cells, belong to
this cylinder because an intervening spare layer cannot traverse the same cell as a disjoint ring. Keep the vortex-free rendition on the other side of the working boundary.

For a layer index $i$, the layer uses rows $i$ and $h-i+1$. Removing
the outermost $\sigma+7$ rows at both ends leaves
\[
 h-2(\sigma+7)=4\sigma+7>3\sigma+3.
\]
The equality substitutes the chosen wall height. The strict inequality
holds because the difference is $\sigma+4$, a positive number.
Every remaining horizontal row passes from strictly behind layer
$\sigma+7$ to the perimeter. Each passes between the two edge graphs of
the working boundary at a boundary node with an incident edge in a non-vortex cell
on its untouched side. These are distinct full input rows by properness.
Their existence proves the balance condition without choosing their nodes.

Use the leftward portions of $\sigma$ of these horizontal rows for the
working radial paths. Trim each from its last node on layer $\sigma+6$
to its first node on $e$. A horizontal row meets the left vertical part of each layer in one
vertex or one horizontal edge, in layer
order, with the same connected contacts after subdividing edges.
The trimmed paths are therefore orthogonal radial paths, proper at the
working boundary. Read their linear order along its left side.

Follow the designated layers using their original directed edge
incidences. The curves through all visited boundary nodes for $e$ and
the working boundary are disjoint simple closed curves. In the map
split along these two curves, flood the faces on each side to obtain the
two disks and the annulus between them. Each cell interior belongs to one
region, which therefore receives all its edge identifiers, including edges
with both ends on a separating curve. The labelled intermediate rings and
radial paths were already read. These scans take parameter-linear time.
\end{proof}
\section{Rooted minor models}\label{app:lean-folio}

All our minor and prescribed-path searches are applications of the
rooted-minor algorithm of Korhonen, Pilipczuk and Stamoulis~\cite{KPS}.
We state the precise form needed here, including the replacement graphs
used in Section~\ref{sec:r5s-compact}.

Let $G$ be a graph, let $X$ be a set of its vertices called roots,
and let $d$ be a nonnegative integer. An \emph{$X$-rooted graph} is a
simple graph $P$ together with a labelling $\lambda$ assigning disjoint
subsets of $X$ to its vertices. For each vertex $v$ of $P$, a rooted
minor model assigns a disjoint nonempty connected branch set $B_v$, with
$B_v\cap X=\lambda(v)$; this exact intersection is the root-label
requirement. The model also supplies a joining edge for every edge of $P$. The \emph{detail} is the number of vertices of
$P$ with empty labels. Thus a pattern of detail at most $d$ has at most
$|X|+d$ vertices. The \emph{$(X,d)$-folio} consists of all such rooted
graphs realized in $G$, up to isomorphism preserving the labels. We also
record a witnessing model for each member of the folio.
These are the conventions of~\cite[Definitions~3.3--3.7]{KPS}.

\begin{lemma}[Rooted minor subroutine]
\label{par:read-path-folio}\label{lem:lean-folio}\label{lem:lean-folio-clique}
Given $G,X,d$, one can compute its $(X,d)$-folio, together with a witnessing
model for each member using original branch trees and joining edges, in deterministic time
$O_{|X|,d}((\|G\|+2)^{1+o(1)})$. In the same bound, one can return a model
of any member of a supplied list of allowed patterns, or certify that
none occurs. When the detail is zero, one can also construct a graph of computably
bounded order that has the same adjacency relation on $X$ and realizes
the same disjoint terminal partitions on $X$.
\end{lemma}
\begin{proof}
The folio computation with its witnesses is exactly~\cite[Theorem~3.8]{KPS}.
The exact root-label condition enforces every prescribed label and
excludes all other roots from its branch set. A scan of each returned
model chooses a spanning tree in each branch set and one original
joining edge for each pattern edge. There are only parameter-many
patterns, so these scans preserve the running-time bound.

An unrooted $H$-minor request uses an empty root set and detail equal
to the number of vertices of $H$.
A terminal partition is an edgeless rooted graph of detail zero with
one vertex for each nonempty block. Unused terminals are included as
singleton blocks. A block with two terminals gives a path after its
branch tree is trimmed to the unique path between them. This enforces
properness with respect to every other named terminal.

For the graph request,~\cite[Lemma~6.13]{KPS} gives a computably bounded
graph $J$ preserving the folio, with $J[X]=G[X]$, the induced-root-graph condition
included in that lemma. Enumerate simple graphs containing
the labelled set $X$ in increasing order of size and compare their
detail-zero folios and induced graphs on $X$ with those of $G$.
For a candidate of bounded size, enumerate all assignments of its
vertices to branch sets and an unused class to compute its folio.
The existence bound ensures termination after parameter-only work.
Equality of the detail-zero folios preserves all terminal partitions.
\end{proof}

The computability in this use of~\cite{KPS} invokes the constructive
structure results cited there; we use the explicit bounds supplied
by~\cite{KTW,GSW}. No decomposition algorithm from the present paper is
used in this subroutine. This makes the dependency on earlier results
independent of Theorem~\ref{thm:r5-general}.

\begin{lemma}[Replacement along an attachment set]
\label{par:folio-replacement}
Let subgraphs be joined to a common graph along specified attachment
sets, with disjoint interiors. Replacing each subgraph by one that
realizes the same disjoint terminal partitions on its attachment set
preserves every family of disjoint connected sets such that each connected set contains at least one prescribed terminal
and every prescribed terminal lies in the common graph. Given the local realizations, such
a family lifts in linear time at fixed attachment size.
\end{lemma}
\begin{proof}
Choose a tree in each connected set and assign each used edge to one
subgraph or to the common graph. Restrict these trees to a replaced
subgraph. Every resulting component that is needed by the family
meets its attachment set; a component that misses it has no required
terminal and can be discarded. The intersections of the remaining
components with the attachment set form a disjoint terminal partition.
Pad unused attachment vertices by singleton blocks, so that no local
connected set can use an attachment vertex assigned to another set.
Realize this partition in the other subgraph, discard the padding, and
glue equal attachment vertices. The connected sets remain disjoint and retain their required
terminals. The reverse argument proves equivalence. Grouping edge lists
by their assigned subgraph and trimming the resulting trees takes
linear time outside the local realization calls.
\end{proof}

\section{Setting the parameters}\label{sec:r5n-numerical}

All parameter choices precede the processing of the input graph. They
depend only on the excluded graph $H$, or on the requested transaction
order $q$ for the society algorithm. None depends on the exponent
$\varepsilon$ used to express the almost-linear running time. We verify
the conditions in the order in which the parameters are chosen.

\subsection{The global decomposition}

For a positive integer $v$, define the planar-minor forcing bound by
\[
 b_{\rm pl}(v)=2^{15v}v^{8v}.
\]
This is the bound of Leaf and Seymour~\cite[Theorem~1.2]{LeafSeymour15}:
every graph of larger treewidth contains each prescribed simple planar
graph on $v$ vertices as a minor. In particular, an $a\times a$ grid has
$a^2$ vertices, so excluding this grid bounds treewidth by
$b_{\rm pl}(a^2)$. For a planar target $H$, the initial negative minor
test therefore allows \textsc{WidthTest} at $b_{\rm pl}(|V(H)|)$.

Suppose henceforth that $H$ is nonplanar. Lemma~\ref{lem:r5g-local}
supplies a surface bound $\sigma$ and a wall height $Q$; increase the
latter to at least $3\sigma+5$. We recall the roles of the remaining
parameters. The number $\rho$ bounds a local attachment set, $g$ is the
grid order used to obtain the wall, and $a_0$ is the rooted-grid threshold.
The number $h$ is the parameter of the linkage condition, $R$ bounds an attachment after
the balance repair, $w$ bounds a retained vortex bag, and $a_*$ bounds
the initial apex set together with the incoming boundary. Choose
\[
 \rho=3\sigma+3,\qquad g=2Q,\qquad a_0=6144g^4.
\]
The first equality sets the attachment bound supplied by the local
rendition. The second provides enough grid columns to extract a wall of
height $Q$. The third is the rooted-grid parameter in
Section~\ref{sec:lean-order}. Next choose
\[
 h=\max\{\rho+1,30b_{\rm pl}(a_0^2)+3\},\qquad
 R=3h,\qquad w=2\sigma+1.
\]
The first equality makes the parameter of the linkage condition large enough for both
the attachment cuts and the rooted-grid theorem. The second defines the
attachment allowance for the balanced split. The third counts one
designated vortex-boundary vertex and two consecutive bag intersections.
Finally set
\[
 a_*=\sigma+\rho+6R.
\]
This equality adds the original apex allowance, the balance-repair
allowance, and the largest incoming boundary.

In Section~\ref{sec:lean-order}, the planar-minor forcing bound applied
to the $a_0\times a_0$ grid bounds the negative-outcome bag order in
the rooted-grid test by $30b_{\rm pl}(a_0^2)+2$. The choice of $h$
gives
\[
 h>30b_{\rm pl}(a_0^2)+2,
\]
by the second term in the maximum defining $h$ and the additional unit
of slack. Thus the negative outcome in the rooted-grid test is
impossible. Also
\[
 h>\rho,\qquad g-2>2\rho,\qquad R>2\rho.
\]
The first inequality follows from the first term in the maximum defining
$h$. The second uses the doubled wall height and the choice of $Q$,
which exceeds $\rho$ by at least two. The third follows by tripling an
integer larger than $\rho$. These are precisely the strict inequalities
needed to retain enough columns after a cut and to add the vertices of
the heavy component lying in the chosen bag.

For the boundary induction, let $b$ and $b'$ be the parent and child
boundary sizes, respectively, and suppose that $b$ is at most $6R$.
The weighted split gives
\[
 b'\le3R+b/2\le6R.
\]
The first inequality drops the nonnegative interior-weight term from the
split inequality. The second substitutes the assumed bound on $b$.
The initial boundary is empty, so the induction applies to every call.

The apex set before normalization has size at most $a_*$, by the three
allowances in its definition. Lemma~\ref{lem:r5g-linear-output} therefore
gives at most $a_*+(a_*+3\sigma)w$ apices, at most $\sigma$ vortex disks,
and vortex bags of size at most $(a_*+1)w$. A bounded central bag has size at most $7R$, because it contains at
most $R$ vertices of the centroid bag and at most $6R$ incoming
boundary vertices. For a planar target $H$, the call to
\textsc{WidthTest} at $b_{\rm pl}(|V(H)|)$ returns bags and adhesions
of size at most $3(b_{\rm pl}(|V(H)|)+1)$, by
Lemma~\ref{lem:shrink-wall}.

Words of $O(\log(N+2))$ bits address memory polynomial in $N$. The
tables of \textsc{RootedMinor}, \textsc{WidthTest}, and \textsc{Split}
depend only on $H$, so they fit once $N$ reaches a computable threshold
$\theta(H)$. Below $\theta(H)$, the algorithm decides by exhaustive
search whether $G$ has an $H$ minor, in time depending only on $H$. If
it has none, the algorithm returns the single bag $V(G)$, which has at
most $\theta(H)$ vertices. Taking the
maximum of $a_*+(a_*+3\sigma)w$, $(a_*+1)w$, $7R$, $6R$, $\sigma$,
$3(b_{\rm pl}(|V(H)|)+1)$, and $\theta(H)$ gives one computable
structural bound for Theorem~\ref{thm:r5-general}, using only
$3(b_{\rm pl}(|V(H)|)+1)$ and $\theta(H)$ when $H$ is planar.

\subsection{The surface construction}

Let $p$ be the number of vertices of $H$, and let $\alpha$ denote
$\binom p2$, the maximum number of surface attachments considered by
the construction. Lemma~\ref{lem:surface-constants} first gives the
grid order $M$. Lemma~\ref{lem:strip-cuts} gives the deletion
and strip constants, and Lemma~\ref{lem:band-step} then gives $D$.
All these choices depend only on the fixed graph $H$. For a positive integer $r$, set
\[
 B_p(r)=37^{36\max\{4r,2p^2\}}.
\]
This equality defines the crossing-pair bound of
Lemma~\ref{lem:crossing-budget}, with its handle and crosscap parameters.
For a disk whose crossing-pair bound is an integer $B$ at least two, set
\[
 k=2B-1,\qquad m=512(D+k^2+B),\qquad T(p,B)=2m^{k+B-1}.
\]
The first equality chooses the transaction order used to force too many
crossing pairs from the accumulated paths. The second gives a common
integer scale for all disk subdivisions and deletions. The third sets
$T(p,B)$ to twice the initial recursion size $t_0=m^{k+B-1}$. This power
reserves one factor of $m$ for every possible level of a recursion
branch, and the factor two covers the terminal-disk depth bound below.

The integer $m$ is a multiple of $32$, is at least $128$, and is at least
twice $k^2+B$, directly from its definition. It is also at least $p$:
the strip construction reserves $p+19$ cycles, $D$ includes this allowance,
and $m$ includes $512D$. Thus every recursive
transaction order is an integer at least four, and the child radial-path
counts have the required even parity. For any subdivision parameter $x$
at least $m$,
\[
 x/2-k^2\ge m/2-k^2\ge B.
\]
The first inequality uses the lower bound on $x$. The second uses that
$m$ is at least twice $k^2+B$. Hence the paths surviving the exceptional
groups still supply the required crossing pairs. At a terminal disk with parameter $t$ between $m$ and $t_0$,
\textsc{Cylinder} is called at order $2u-2$ with $u=t/32$, as in the
proof of Lemma~\ref{lem:classify-disk}. Lemma~\ref{lem:promised-cylinder}
then gives depth at most
\[
 18(2u-2)+4=9t/8-32\le 2t_0=T(p,B).
\]
The equality substitutes $u=t/32$. The inequality holds because $t$ is at
most $t_0$. This is the depth condition needed when terminal disks are
joined to the surrounding rendition.

Define the sequence of nest sizes $s_0,\ldots,s_\alpha$ backward, starting
with
\[
 s_\alpha=\max\{M,10\}.
\]
This equality supplies the final grid order and the minimum ten cycles
needed by the path construction. At each stage $j$, from the predecessor
of $\alpha$ down to zero, use local names $n,r,B,T$ defined by
\[
 n=s_{j+1},\qquad r=Dn,\qquad B=B_p(r),\qquad T=T(p,B).
\]
The first equality names the next stage's nest size. The second sets the
transaction thickness required by the band construction. The third
selects the corresponding crossing-pair bound. The fourth selects the
initial disk scale for that bound. Now set
\[
 s_j=T+4p^2+(10D+1)n+20.
\]
This equality reserves the cycles needed for the disk test, the endpoint
changes, and the next surface attachment. Finally set
\[
 \sigma=s_0+M+\alpha(D+3)+10.
\]
This equality includes the initial nest, the grid allowance, and the
deletions and surface data accumulated over all stages. Obtain $Q$ from
Lemma~\ref{lem:wall-state}, increasing it to at least $3\sigma+5$.

We verify the remaining separation margins. The definition of $B_p(r)$
gives
\[
 B_p(r)\ge37^{144r}\ge1+5184r>8r.
\]
The first inequality retains the first entry of the maximum in its
exponent. The second retains the constant and linear terms in the
binomial expansion of $(1+36)^{144r}$. The third compares the two linear
expressions for positive $r$. Moreover,
\[
 T(p,B)\ge m\ge B.
\]
The first inequality uses that the positive integer exponent defining
$T(p,B)$ is at least one. The second follows from the summand $512B$ in
$m$. Taking $B$ to be $B_p(r)$ therefore leaves more than $8r$ initial
cycles, as required by the crossing-pair test.

At a stage with the local names above, let $c$ be the cycle index used
by the band step and set $c=T+8Dn+8$, its prescribed value. The number
of unused cycles satisfies
\[
 s_j-1-(c+Dn)=4p^2+(D+1)n+11>0.
\]
The equality substitutes the definitions of $s_j$ and $c$ and collects
terms. The strict inequality uses positivity of $p$, $D$, and $n$.
The same definition gives $s_j>T+4p^2+1$, because the remaining
positive terms exceed one, and $s_j>T+n$, because the term $(10D+1)n$
already includes $n$ and the other summands are positive. These are the
margins used by the crossing-pair test and the next boundary interval.
Every parameter depends only on earlier choices, so all bounds are
computable.

\subsection{The society algorithm}

Let the requested order $q$ be an integer at least four. On a negative
outcome, Lemma~\ref{lem:r5s-selector} certifies that $(G,\Omega)$ has
no crooked transaction of order $u=2q-2$ even when paths may visit
$\Omega$ internally. Choose the depth and connectivity parameters by
\[
 d=3u+7,\qquad k=2d+2.
\]
The first equality is the depth parameter in the cylinder theorem.
The second sets the connectivity threshold for the first replacement.
The two applications of the lifting lemma give total depth at most
\[
 d+\bigl(2\lfloor3/2\rfloor+6\bigr)
   +\bigl(2\lfloor(2d+1)/2\rfloor+6\bigr)
 =3d+14=9u+35\le18u+4.
\]
The first equality evaluates the two floors, using that $d$ is an integer,
and combines the depth increases. The second substitutes the chosen depth
parameter and collects terms. The inequality holds because $u$ is at
least four, so nine times $u$ is at least thirty-six, exceeding the
constant difference of thirty-one. Finally,
\[
 18u+4=36q-32.
\]
This equality substitutes the selector's exclusion order and collects
terms. All replacement sizes and the width used by \textsc{FindRim} depend
only on $q$. As for Theorem~\ref{thm:r5-general}, the tables of the
society algorithm fit in memory once $N$ reaches a computable threshold depending only on $q$.
Below this threshold, the algorithm finds a crooked transaction of order
$q$ or a cylindrical rendition of depth at most $36q-32$ by exhaustive
search, in time depending only on $q$. One of the two exists by
Lemma~\ref{lem:r5s-selector} and Lemma~\ref{lem:promised-cylinder}.
Above the threshold, the searches and restoration take
$O_q((N+2)^{1+o(1)})$ time, proving the stated society bound.

\Needspace{11\baselineskip}
\section*{AI Use Statement}
This work resulted from extensive interaction between the authors and OpenAI
Astra, with the authors providing suggestions and critically checking Astra's
responses through iterative exchanges. OpenAI Astra was also used in writing
and revising the manuscript through detailed prompts from the authors, with
Gemini Argon assisting in some parts. The authors directed the process and
evaluated the proposed ideas and arguments. Lean files formalizing
Theorems~\ref{thm:r5-general} and~\ref{thm:r5s-main} are available on GitHub at
\url{https://github.com/mahdi-jfri/GraphMinorDecompAlmostLinear}.

\begingroup\small\raggedright
\bibliographystyle{alpha}
\bibliography{references}
\endgroup
\end{document}